\PassOptionsToPackage{unicode}{hyperref}
\PassOptionsToPackage{hyphens}{url}
\PassOptionsToPackage{dvipsnames,svgnames,x11names}{xcolor}
\documentclass[12pt]{article}

\usepackage{amsmath,amssymb}
\usepackage{iftex}
\ifPDFTeX
  \usepackage[T1]{fontenc}
  \usepackage[utf8]{inputenc}
  \usepackage{textcomp} 
\else 
  \usepackage{unicode-math}
  \defaultfontfeatures{Scale=MatchLowercase}
  \defaultfontfeatures[\rmfamily]{Ligatures=TeX,Scale=1}
\fi
\usepackage{lmodern}
\ifPDFTeX\else  
\fi
\IfFileExists{upquote.sty}{\usepackage{upquote}}{}
\IfFileExists{microtype.sty}{
  \usepackage[]{microtype}
  \UseMicrotypeSet[protrusion]{basicmath} 
}{}
\makeatletter
\@ifundefined{KOMAClassName}{
  \IfFileExists{parskip.sty}{%
    \usepackage{parskip}
  }{
    \setlength{\parindent}{0pt}
    \setlength{\parskip}{6pt plus 2pt minus 1pt}}
}{
  \KOMAoptions{parskip=half}}
\makeatother
\usepackage{xcolor}
\makeatletter
\ifx\paragraph\undefined\else
  \let\oldparagraph\paragraph
  \renewcommand{\paragraph}{
    \@ifstar
      \xxxParagraphStar
      \xxxParagraphNoStar
  }
  \newcommand{\xxxParagraphStar}[1]{\oldparagraph*{#1}\mbox{}}
  \newcommand{\xxxParagraphNoStar}[1]{\oldparagraph{#1}\mbox{}}
\fi
\ifx\subparagraph\undefined\else
  \let\oldsubparagraph\subparagraph
  \renewcommand{\subparagraph}{
    \@ifstar
      \xxxSubParagraphStar
      \xxxSubParagraphNoStar
  }
  \newcommand{\xxxSubParagraphStar}[1]{\oldsubparagraph*{#1}\mbox{}}
  \newcommand{\xxxSubParagraphNoStar}[1]{\oldsubparagraph{#1}\mbox{}}
\fi
\makeatother

\usepackage{longtable,booktabs,array}
\usepackage{calc} 
\usepackage{etoolbox}
\makeatletter
\patchcmd\longtable{\par}{\if@noskipsec\mbox{}\fi\par}{}{}
\makeatother
\IfFileExists{footnotehyper.sty}{\usepackage{footnotehyper}}{\usepackage{footnote}}
\makesavenoteenv{longtable}
\usepackage{graphicx}
\makeatletter
\def\maxwidth{\ifdim\Gin@nat@width>\linewidth\linewidth\else\Gin@nat@width\fi}
\def\maxheight{\ifdim\Gin@nat@height>\textheight\textheight\else\Gin@nat@height\fi}
\makeatother
\setkeys{Gin}{width=\maxwidth,height=\maxheight,keepaspectratio}
\makeatletter
\def\fps@figure{htbp}
\makeatother

\makeatletter
\@ifpackageloaded{caption}{}{\usepackage{caption}}
\AtBeginDocument{%
\ifdefined\contentsname
  \renewcommand*\contentsname{Table of contents}
\else
  \newcommand\contentsname{Table of contents}
\fi
\ifdefined\listfigurename
  \renewcommand*\listfigurename{List of Figures}
\else
  \newcommand\listfigurename{List of Figures}
\fi
\ifdefined\listtablename
  \renewcommand*\listtablename{List of Tables}
\else
  \newcommand\listtablename{List of Tables}
\fi
\ifdefined\figurename
  \renewcommand*\figurename{Figure}
\else
  \newcommand\figurename{Figure}
\fi
\ifdefined\tablename
  \renewcommand*\tablename{Table}
\else
  \newcommand\tablename{Table}
\fi
}
\@ifpackageloaded{float}{}{\usepackage{float}}
\floatstyle{ruled}
\@ifundefined{c@chapter}{\newfloat{codelisting}{h}{lop}}{\newfloat{codelisting}{h}{lop}[chapter]}
\floatname{codelisting}{Listing}

\makeatother
\makeatletter
\@ifpackageloaded{caption}{}{\usepackage{caption}}
\@ifpackageloaded{subcaption}{}{\usepackage{subcaption}}
\makeatother

\ifLuaTeX
  \usepackage{selnolig}  
\fi
\usepackage[]{natbib}
\usepackage{bookmark}

\IfFileExists{xurl.sty}{\usepackage{xurl}}{} 
\hypersetup{
  pdftitle={Title},
  pdfauthor={Author 1; Author 2},
  pdfkeywords={3 to 6 keywords, that do not appear in the title},
  colorlinks=true,
  linkcolor={blue},
  filecolor={Maroon},
  citecolor={Blue},
  urlcolor={Blue},
  pdfcreator={LaTeX via pandoc}}

\newcommand{\anon}{1}

\usepackage{amsfonts,amsthm,booktabs,epsfig,graphicx,bm}
\usepackage[inline,shortlabels]{enumitem}
\usepackage{mathtools}

\usepackage{todonotes}

\theoremstyle{plain}

\newtheorem{proposition}{Proposition}

\newtheorem{corollary}{Corollary}
\theoremstyle{definition}

\newtheorem{remark}{Remark}

\usepackage[symbol]{footmisc}

\def\b0{\bm{0}}
\def\b1{\bm{1}}
\def\ba{\bm{a}}

\def\bB{\bm{B}}

\def\bx{\bm{x}}
\def\bX{\bm{X}}

\def\bw{\bm{w}}

\def\bu{\bm{u}}

\def\bV{\bm{V}}

\def\bZ{\bm{Z}}

\def\bmu{\bm{\mu}}

\def\btheta{\bm{\theta}}

\def\bpi{\bm{\pi}}

\def\bSigma{\bm{\Sigma}}
\def\bDelta{\bm{\Delta}}
\def\bGamma{\bm{\Gamma}}

\def\bLambda{\bm{\Lambda}}

\def\bPi{\bm{\Pi}}

\def\bzero{\bm{0}}
\def\bone{\bm{1}}
\def\bI{\bm{I}}

\DeclareMathOperator*{\tr}{tr}
\DeclareMathOperator*{\E}{E}

\DeclareMathOperator*{\Cov}{Cov}
\DeclareMathOperator*{\vect}{vec}
\DeclareMathOperator*{\Kurt}{Kurt}

\def\real{\mathbb{R}}

\begin{document}

\def\spacingset#1{\renewcommand{\baselinestretch}%
{#1}\small\normalsize} \spacingset{1}


\if1\anon
{
  \title{\bf Gaussian Mixture Models with Distinct Mean and Covariance Prototypes}
  \author{Salvatore D.~Tomarchio
	\hspace{.2cm}
	\\
    Department of Economics and Business, University of Catania\\
    and \\
    Luca Scaffidi Domianello \\
    Department of Economics and Business, University of Catania\\
		    and \\
    Antonio Punzo \\
    Department of Economics and Business, University of Catania}
  \maketitle
} \fi

\if0\anon
{
  \bigskip
  \bigskip
  \bigskip
  \begin{center}
    {\LARGE\bf Title}
\end{center}
  \medskip
} \fi

\bigskip
\begin{abstract}
We introduce a framework for finite mixture modeling in which separate latent
categorical mechanisms govern distinct distributional aspects.
For multivariate Gaussian mixtures, one latent variable selects among $r$ location prototypes (mean vectors), while another selects among $c$ covariance prototypes encoding marginal variability and cross-variable dependence.
Combining them yields $rc$ Gaussian components from $r$ mean vectors and $c$ covariance matrices, with fewer parameters than an unrestricted $rc$-component Gaussian mixture.
We consider an unconstrained formulation, allowing arbitrary association between the mechanisms, and a separable formulation, imposing their independence.
Clusters are defined by the location prototypes, with each represented by a $c$-component Gaussian mixture sharing its mean but allowing distinct covariance matrices.
For $c>1$, these within-cluster distributions are centrally symmetric but may be non-elliptical, and exhibit positive excess kurtosis.
We establish identifiability and derive an expectation--conditional maximization algorithm with closed-form updates.
Simulations show reliable parameter estimation, good location-cluster recovery, and effective BIC-based discrimination.
Two real-data analyses illustrate the complementary roles of the formulations and show improved fit and clustering relative to standard Gaussian mixtures.
\end{abstract}



\noindent%
{\it Keywords:} Central symmetry,
Expectation--conditional maximization algorithm,
Gaussian mixture models,
Kurtosis,
Model-based clustering
\vfill

\newpage
\spacingset{1.8} 

\section{Introduction}
\label{sec:Introduction}

Model-based clustering uses finite mixture models to represent heterogeneous
populations \citep[see, e.g.,][]{mclachlanpeel2000,mcnicholas16}. 
Each observation is assumed to arise from one of a finite collection of
probability distributions, with an unobserved categorical variable indicating
the associated mixture component. 
Multivariate Gaussian mixtures are particularly important in this context because they combine analytical tractability, interpretable component parameters, and well-established procedures for estimation, classification, and density
estimation \citep{fraley2002,Scrucca23:mclust}.

The classical Gaussian mixture formulation, however, raises three related issues.
\begin{enumerate}[label=(\roman*), ref=(\roman*)]
\item\label{item:issue_separability}
Each Gaussian component is associated with a complete set of distributional parameters, so component membership simultaneously determines both a mean vector and a covariance matrix. 
This parameterization is natural when the same latent mechanism governs all aspects of distributional heterogeneity. 
It may nevertheless be restrictive when location and covariance structure are governed by distinct sources of heterogeneity.
For example, different subpopulations may differ in location while sharing similar covariance structures, or may have similar locations but exhibit
different patterns of variability and dependence. 
A single component label does not distinguish between these possibilities: it selects the entire mean--covariance pair at once.
\item\label{item:issue_parsimony}
Parsimony is a central concern in multivariate Gaussian mixture modelling.
When every component has its own unrestricted covariance matrix, the number of parameters increases rapidly with both the number of components and the dimension of the observations. 
In particular, an unrestricted $p\times p$ covariance matrix contributes
$p(p+1)/2$ free parameters to every component. 
This quadratic dependence on $p$ can make unrestricted Gaussian mixtures
difficult to estimate and interpret, especially in moderate or high
dimensions.
\item\label{item:issue_merging}
A further issue concerns the distinction between a Gaussian mixture component
and a substantive cluster. 
In the usual formulation, these two notions are identified: the number of
Gaussian components is also interpreted as the number of clusters. 
This correspondence can be inappropriate when a meaningful cluster has a
non-Gaussian distribution---for example, a centrally symmetric distribution
with non-elliptical contours---that cannot be adequately represented by a
single Gaussian density. 
In such cases, several Gaussian components may be needed to represent the
within-cluster distribution, even though they correspond to a single
substantive cluster.
\end{enumerate}
Several important contributions address issue~\ref{item:issue_parsimony} through structured decompositions of the component-specific covariance matrices. 
The general strategy is to decompose each covariance matrix into interpretable parts and to impose restrictions on selected parts, either within individual
components or across mixture components. 
For example, the parsimonious Gaussian mixture models of \citet{banfield1993} and \citet{Cele:Gova:Gaus:1995} decompose each covariance matrix through its eigendecomposition into volume, shape, and orientation terms, and impose equality constraints on selected terms across mixture components. 
Mixtures of factor analyzers instead use a low-rank-plus-diagonal factor-analytic decomposition, thereby reducing the number of covariance parameters and, in high-dimensional settings, allowing it to grow linearly rather than quadratically with $p$ \citep{mcnicholas2008}. 
\citet{biernacki2014stable}, instead, consider a variance--correlation decomposition, in which covariance matrices are represented through standard deviations and correlations and restrictions are imposed on these statistically interpretable quantities. 

Issue~\ref{item:issue_merging} has motivated approaches that distinguish the number of Gaussian terms used to represent a density from the number of substantive clusters. 
\citet{baudry2010}, for example, propose combining fitted Gaussian components after estimation in order to obtain a smaller number of clusters than components. 
Other approaches incorporate this distinction directly into the model.
\citet{li2005} develops a multi-layer mixture model in which each top-level
cluster is represented by a mixture of Gaussian components, whereas
\citet{dizio2007} consider a mixture-of-mixtures model in which higher-level
groups are themselves described by Gaussian mixtures. 
These contributions show that a meaningful cluster need not correspond to a single Gaussian component.

The framework proposed in this paper provides a unified response to the three issues discussed above. 
Rather than assigning each Gaussian component its own mean vector and covariance matrix, we introduce two latent categorical mechanisms. 
The first latent variable selects among $r$ location prototypes, represented in the Gaussian case by mean vectors. 
The second latent variable selects among $c$ covariance prototypes, which encode both marginal variability and cross-variable dependence. 
Their joint realization generates a Gaussian distribution whose mean and covariance are obtained from the selected prototypes. 
The resulting model therefore contains $rc$ Gaussian components, but these terms are generated from only $r$ mean vectors and $c$ covariance matrices.

The parsimony of the proposed framework is conceptually different from that of the covariance parameterizations described above. 
The covariance prototypes may remain unrestricted positive-definite matrices.
Parameter reduction is instead achieved by reusing the same covariance prototype across several Gaussian components, in combination with different location prototypes. 
Thus, the model does not impose a parsimonious covariance structure within each Gaussian components; it shares complete covariance structures across components.
This combinatorial parameter sharing yields parsimony relative to an unrestricted Gaussian mixture with $rc$ components.

The proposed construction also incorporates the distinction between Gaussian components and substantive clusters directly into the model specification.
The $r$ location prototypes define the location clusters, whereas the covariance prototypes, which encode both marginal variability and cross-variable dependence, may be shared across these clusters. 
For a fixed location prototype, the associated cluster distribution can therefore be a finite mixture of Gaussian distributions sharing the same mean but having different covariance matrices. 
Consequently, the $rc$ Gaussian components used to represent the overall density need not be interpreted as $rc$ substantive clusters. 
Unlike post-estimation component-merging approaches, this distinction is imposed during estimation: all Gaussian components associated with the same location prototype share exactly the same mean vector.

We consider two formulations of the proposed framework. 
In the unconstrained formulation, the two latent mechanisms are allowed to be associated through a general joint probability matrix. 
Consequently, different location clusters may combine the same covariance prototypes with different probabilities. 
In the separable formulation, the two latent mechanisms are independent, so that the joint probability matrix factorizes into the product of a vector of location probabilities and a vector of covariance probabilities. 
This restriction provides additional parsimony and implies that all location clusters share the same mixture of covariance prototypes, differing only through their location prototypes.

The remainder of the paper is organized as follows.
To keep the main text focused and facilitate reading, additional technical details and results are provided in the Appendix.
In Section~\ref{sec:Model proposal}, we introduce the unconstrained (Section~\ref{subsec:Unconstrained version}) and separable
(Section~\ref{subsec:Constrained version}) formulations of our framework.
We clarify the distinct roles of Gaussian components, location clusters, and covariance prototypes in Section~\ref{subsec:Location clusters dependence prototypes}, while the parsimony induced by combinatorial parameter sharing is
analyzed in Section~\ref{subsec:Parsimony} of the Appendix.
At the within-cluster level, we study the distributional consequences of the covariance-mixture construction, including central symmetry, the distinction between the within-cluster covariance matrix and the full within-cluster distribution, and the resulting multivariate kurtosis
(Sections~\ref{subsec:Flexible within-cluster distributions}, \ref{subsec:Dependence prototypes}, and \ref{subsec:within-cluster kurtosis}).
In particular, the model can generate centrally symmetric but non-elliptical within-cluster distributions with positive excess kurtosis.
We position the proposed framework with respect to several related strands of the literature, including mixture-of-mixtures models, flexible centrally
symmetric distributions, and prototype-based clustering approaches. 
These connections, together with the differences between the proposed framework
and existing models, are discussed in Section~\ref{sec:Relation with existing literature} of the Appendix.
Finally, we establish identifiability up to independent permutations of the location- and covariance-prototype labels (Section~\ref{sec:Identifiability}) and derive an
expectation--conditional maximization algorithm for maximum likelihood estimation
(Section~\ref{sec:ML estimation}). 
The practical performance of the proposed formulations is assessed through a simulation study, reported in Section~\ref{sec: sim} of the Appendix, and two real-data analyses presented in Section~\ref{sec:Real data analyses}.
Section~\ref{sec:Conclusion} concludes the paper and discusses possible extensions.

\section{Model Proposal}
\label{sec:Model proposal}

Let $\bX$ be a $p$-dimensional random vector taking values in $\real^p$. 
The proposed framework is based on the idea that different aspects of the distribution of $\bX$ may be governed by distinct latent mechanisms. 
In the Gaussian setting considered throughout this paper, we distinguish between a location mechanism, which governs the mean vector, and a covariance mechanism, which jointly governs marginal variability and cross-variable dependence.

Let $\bmu_1,\ldots,\bmu_r$ and $\bSigma_1,\ldots,\bSigma_c$ denote, respectively, the $r$ location prototypes, represented by mean vectors in $\real^p$, and the $c$ covariance prototypes, represented by $p\times p$ positive-definite matrices.
The terminology ``prototype'' emphasizes that the same mean or covariance structure can be shared by several Gaussian components in the resulting mixture representation.
We impose throughout the natural nonredundancy condition that the location prototypes are pairwise distinct,
\begin{equation}
\bmu_j\neq\bmu_h,
\qquad
\text{for all } j\neq h,
\label{eq:distinct means}
\end{equation}
and that the covariance prototypes are pairwise distinct,
\begin{equation}
\bSigma_k\neq\bSigma_l,
\qquad
\text{for all } k\neq l.
\label{eq:distinct covariances}
\end{equation}
Conditions \eqref{eq:distinct means} and \eqref{eq:distinct covariances} ensure that each prototype represents a genuinely different location or covariance structure, rather than a redundant copy of another prototype. 
Accordingly, we consider two latent categorical mechanisms, one taking values in $\{1,\ldots,r\}$ and determining the location prototype, and the other taking values in $\{1,\ldots,c\}$ and determining the covariance prototype. 
Their joint realization $(j,k)$ identifies the Gaussian distribution $f_{\text{N}}\left(\bx;\bmu_j,\bSigma_k\right)$.
Thus, unlike a classical Gaussian mixture, where a single latent component simultaneously determines both the mean vector and the covariance matrix, the proposed formulation allows the two distributional features to be governed separately.

We first introduce the general, unconstrained formulation (Section~\ref{subsec:Unconstrained version}), in which the two latent mechanisms may be associated. 
We then obtain a more parsimonious constrained formulation by imposing their independence (Section~\ref{subsec:Constrained version}).

\subsection{Unconstrained version}
\label{subsec:Unconstrained version}

Let 
\begin{equation}
\pi_{jk}>0,\qquad j=1,\ldots,r,\quad k=1,\ldots,c,
\label{eq:positive weights}
\end{equation}
denote the joint prior probability associated with the pair formed by the $j$th location prototype and the $k$th covariance prototype, with $\displaystyle\sum_{j=1}^{r}\sum_{k=1}^{c}\pi_{jk}=1$.
The density of $\bX$ is then
\begin{equation}
f\left(\bx;\btheta\right)
=
\sum_{j=1}^{r}\sum_{k=1}^{c}
\pi_{jk}
f_{\text{N}}\left(\bx;\bmu_j,\bSigma_k\right),
\label{eq:unconstrained version}
\end{equation}
where $\btheta$ denotes the collection of all model parameters.


Although \eqref{eq:unconstrained version} can formally be viewed as a $p$-variate Gaussian mixture with $rc$ components, its parameterization has a specific structure. 
The $rc$ Gaussian terms are obtained from all possible combinations of only $r$ distinct mean vectors and $c$ distinct covariance matrices. 
Hence, the indices $j$ and $k$ have separate meanings: the former identifies a location prototype, whereas the latter identifies a covariance prototype.
It is convenient to arrange the joint prior probabilities $\pi_{jk}$ in an $r\times c$ probability table, augmented with the corresponding row and column marginal probabilities:
\begin{equation}
\renewcommand{\arraystretch}{0.60}
\begin{array}{c|ccccc|c}
& \bSigma_1 & \cdots & \bSigma_k & \cdots & \bSigma_c & \\
\hline
\bmu_1
& \pi_{11} & \cdots & \pi_{1k} & \cdots & \pi_{1c}
& \pi_{1\bullet} \\
\vdots
& \vdots & \ddots & \vdots & & \vdots
& \vdots \\
\bmu_j
& \pi_{j1} & \cdots & \pi_{jk} & \cdots & \pi_{jc}
& \pi_{j\bullet} \\
\vdots
& \vdots & & \vdots & \ddots & \vdots
& \vdots \\
\bmu_r
& \pi_{r1} & \cdots & \pi_{rk} & \cdots & \pi_{rc}
& \pi_{r\bullet} \\
\hline
& \pi_{\bullet 1} & \cdots & \pi_{\bullet k} & \cdots
& \pi_{\bullet c} & 1
\end{array},
\label{eq:priors unconstrained}
\end{equation}
where $\pi_{j\bullet} = \displaystyle\sum_{k=1}^{c}\pi_{jk}$, $j=1,\ldots,r$, and $\pi_{\bullet k}=
\displaystyle\sum_{j=1}^{r}\pi_{jk}$, $k=1,\ldots,c$.
The quantity $\pi_{j\bullet}$ is therefore the marginal prior probability associated with the $j$th location prototype, whereas $\pi_{\bullet k}$ is the marginal prior probability associated with the $k$th covariance prototype.
The representation in \eqref{eq:priors unconstrained} also naturally provides two sets of conditional probabilities. 
In particular,
\begin{equation}
\pi_{k\mid j}
=
\frac{\pi_{jk}}{\pi_{j\bullet}},
\qquad
j=1,\ldots,r,\quad k=1,\ldots,c,
\label{eq:conditional dependence prior}
\end{equation}
is the conditional prior probability of the $k$th covariance prototype given the $j$th location prototype. 
For a fixed $j$,
$
\displaystyle\sum_{k=1}^{c}\pi_{k\mid j}=1
$, so that
$
\left(
\pi_{1\mid j},
\ldots,
\pi_{k\mid j},
\ldots,
\pi_{c\mid j}
\right)
$
describes the relative contribution of the $c$ covariance prototypes to the $j$th location cluster.
Conversely,
\begin{equation}
\pi_{j\mid k}
=
\frac{\pi_{jk}}{\pi_{\bullet k}},
\qquad
j=1,\ldots,r,\quad k=1,\ldots,c,
\label{eq:conditional location prior}
\end{equation}
is the conditional prior probability of the $j$th location prototype given the $k$th covariance prototype, with
$
\displaystyle\sum_{j=1}^{r}\pi_{j\mid k}=1
$.
It is convenient to collect these conditional probabilities into the $r\times c$ matrices
\[
\bPi_{\mathrm{C}\mid\mathrm{R}}
=
\left(\pi_{k\mid j}\right)_{
\substack{j=1,\ldots,r\\ k=1,\ldots,c}}
\quad\text{and}\quad 
\bPi_{\mathrm{R}\mid\mathrm{C}}
=
\left(\pi_{j\mid k}\right)_{
\substack{j=1,\ldots,r\\ k=1,\ldots,c}}.
\]
In both matrices, rows correspond to location prototypes and columns to covariance prototypes.
Thus, the rows of $\bPi_{\mathrm{C}\mid\mathrm{R}}$ and the columns of $\bPi_{\mathrm{R}\mid\mathrm{C}}$ sum to one.

The probability-table representation in \eqref{eq:priors unconstrained} is useful because it makes explicit the association between the two latent dimensions. 
The marginal probabilities $\pi_{j\bullet}$ and $\pi_{\bullet k}$ describe the prevalence of the location and covariance prototypes, respectively, whereas the conditional probabilities in \eqref{eq:conditional dependence prior} and \eqref{eq:conditional location prior} describe how the two latent mechanisms are related.
In particular, conditional on the $j$th location prototype, the density of $\bX$ is
\begin{equation}
f\left(\bx\mid j; \btheta_j\right)
=
\sum_{k=1}^{c}
\pi_{k\mid j}
f_{\text{N}}\left(\bx;\bmu_j,\bSigma_k\right),
\qquad
j=1,\ldots,r,
\label{eq:cond dens}
\end{equation}
where $\btheta_j$ contains the conditional mixing probabilities $\pi_{1\mid j},\ldots,\pi_{c\mid j}$, the location prototype $\bmu_j$, and the covariance prototypes $\bSigma_1,\ldots,\bSigma_c$.
Thus, a location cluster is represented by a mixture of $c$ Gaussian distributions having the same mean vector $\bmu_j$ but different covariance matrices selected from the common set $\bSigma_1,\ldots,\bSigma_c$.
The conditional probabilities $\pi_{k\mid j}$ determine the contribution of each covariance prototype to the $j$th location cluster.

Using \eqref{eq:cond dens}, the density in \eqref{eq:unconstrained version} can equivalently be written in the two-level form
\begin{equation}
f\left(\bx;\btheta\right)
=
\sum_{j=1}^{r}
\pi_{j\bullet}
\left\{
\sum_{k=1}^{c}
\pi_{k\mid j}
f_{\text{N}}\left(\bx;\bmu_j,\bSigma_k\right)
\right\}.
\label{eq:unconstrained version 2}
\end{equation}
This representation highlights the distinction between the clustering structure induced by the location prototypes and the within-cluster distributional structure induced by the covariance prototypes. 
In the unconstrained model, the vectors of conditional probabilities
$\left(\pi_{1\mid j},\ldots,\pi_{c\mid j}\right)$, $j=1,\ldots,r$, are allowed to vary across location clusters. 
Consequently, different location clusters may use the same collection of covariance prototypes but combine them in different proportions.

\subsection{Constrained version under separability}
\label{subsec:Constrained version}

A particularly relevant special case of model~\eqref{eq:unconstrained version} is obtained by assuming that the latent mechanisms governing location and covariance are independent. 
We refer to this condition as separability. 
Under separability, the joint prior probabilities factorize as
\begin{equation}
\pi_{jk}
=
\pi_{j\bullet}\pi_{\bullet k},
\qquad
j=1,\ldots,r,\quad k=1,\ldots,c.
\label{eq:separability}
\end{equation}
Equivalently,
\begin{equation*}
\pi_{k\mid j}
=
\pi_{\bullet k}
\quad
\text{for all }j=1,\ldots,r,
\end{equation*}
and, symmetrically,
\begin{equation}
\pi_{j\mid k}
=
\pi_{j\bullet}
\quad
\text{for all }k=1,\ldots,c.
\label{eq:conditional separability 2}
\end{equation}

Under \eqref{eq:separability}, the density in \eqref{eq:unconstrained version} becomes
\begin{equation}
f\left(\bx;\btheta\right)
=
\sum_{j=1}^{r}\sum_{k=1}^{c}
\pi_{j\bullet}\pi_{\bullet k}
f_{\text{N}}\left(\bx;\bmu_j,\bSigma_k\right),
\label{eq:constrained version}
\end{equation}
or, equivalently, starting from \eqref{eq:unconstrained version 2}
\begin{equation}
f\left(\bx;\btheta\right)
=
\sum_{j=1}^{r}
\pi_{j\bullet}
\left\{
\sum_{k=1}^{c}
\pi_{\bullet k}
f_{\text{N}}\left(\bx;\bmu_j,\bSigma_k\right)
\right\}.
\label{eq:constrained version 2}
\end{equation}
Hence, under separability, and based on \eqref{eq:constrained version 2}, all location clusters share not only the same set of covariance prototypes but also the same relative contributions $\pi_{\bullet 1},\ldots,\pi_{\bullet k}$ of these prototypes. 
The clusters remain distinguished by their location parameters $\bmu_j$, while their within-cluster distributions are obtained by translating the same covariance-mixture structure to the different locations.

The separability constraint also has a simple matrix interpretation. 
Let $\bPi=
\left(\pi_{jk}\right)$
denote the $r\times c$ matrix of joint prior probabilities, and define
$
\bpi_{\mathrm{R}}
=
\left(
\pi_{1\bullet},\ldots,\pi_{r\bullet}
\right)^{\top}$ and $\bpi_{\mathrm{C}}
=
\left(
\pi_{\bullet 1},\ldots,\pi_{\bullet c}
\right)^{\top}
$.
Then \eqref{eq:separability} is equivalent to
\begin{equation}
\bPi
=
\bpi_{\mathrm{R}}
\bpi_{\mathrm{C}}^{\top}.
\label{eq:rank one priors}
\end{equation}
The unconstrained formulation allows a general probability table $\bPi$, whereas the formulation under separability restricts this table to the independence model in \eqref{eq:rank one priors}. 

Throughout the paper, we will often refer to the unconstrained formulation and the formulation under separability as the U and S formulations, respectively.

\section{Statistical motivation and main features}
\label{sec:Motivation}

The formulation introduced in Section~\ref{sec:Model proposal} is motivated by the observation that distributional heterogeneity need not affect all
distributional features. 
Two latent subpopulations may differ in location while sharing the same covariance structure, or have similar locations but differ in variability and dependence. 
A conventional finite Gaussian mixture does not distinguish these possibilities, since component membership simultaneously determines the mean vector and covariance matrix. 
We therefore introduce two latent mechanisms: one governs location and defines the substantive clusters (Section~\ref{subsec:Location clusters dependence prototypes}), whereas the other governs covariance and describes within-cluster variability and dependence (see Sections~\ref{subsec:Flexible within-cluster distributions}, \ref{subsec:Dependence prototypes}, and \ref{subsec:within-cluster kurtosis}). 
For brevity, detailed discussions of the parsimony induced by combinatorial
parameter sharing and of the two-dimensional interpretation of latent
heterogeneity are deferred to Sections~\ref{subsec:Parsimony} and
\ref{subsec:Two-dimensional heterogeneity}, respectively, of the Appendix.

\subsection{Location clusters and covariance prototypes}
\label{subsec:Location clusters dependence prototypes}

A useful interpretation of the model follows directly from the conditional density in \eqref{eq:cond dens}. 
The $r$ mean vectors
$
\bmu_1,\ldots,\bmu_r
$
identify $r$ location clusters, whereas
$
\bSigma_1,\ldots,\bSigma_c
$
represent a common collection of covariance prototypes that can be reused across these clusters.
Accordingly, the $rc$ Gaussian components appearing in \eqref{eq:unconstrained version} should not necessarily be interpreted as $rc$ distinct substantive clusters. 
For a fixed $j$, $j=1,\ldots,r$, the $c$ Gaussian terms $f_{\text{N}}\left(\bx;\bmu_j,\bSigma_1\right),
\ldots,
f_{\text{N}}\left(\bx;\bmu_j,\bSigma_c\right)$ share the same location and jointly contribute to the distribution of the $j$th location cluster. 
Thus, in the proposed formulation, a location cluster is defined by a location prototype $\bmu_j$ and may consist of several Gaussian components, corresponding to the different covariance prototypes $\bSigma_1,\ldots,\bSigma_c$. 
The distinction between Gaussian components and location clusters is therefore part of the model specification itself, rather than the result of a post-estimation merging procedure as in \citet{baudry2010}.

In the unconstrained formulation, the vector
$
\left(
\pi_{1\mid j},\ldots,\pi_{c\mid j}
\right)
$
determines how the common covariance prototypes contribute to location cluster $j$. 
Thus, two location clusters may share exactly the same set of covariance matrices while using them in different proportions. 
Under separability, based on \eqref{eq:conditional separability 2}, these proportions no longer depend on $j$, and the same mixture is shared by all location clusters.

The covariance matrices therefore play a role that differs from the cluster-specific covariance matrices of a conventional Gaussian mixture. 
They constitute a common dictionary of covariance structures that can be combined and reused across location clusters. 
This parameter sharing is central to both the interpretation and the parsimony of the proposed framework.

\subsection{Flexible within-cluster distributions}
\label{subsec:Flexible within-cluster distributions}

The proposed construction is more flexible than a conventional Gaussian mixture with $r$ components when the latter is interpreted as a model for $r$ clusters. 
In a standard Gaussian mixture, cluster $j$ is represented by a single multivariate Gaussian distribution and therefore has elliptical contours. 
By contrast, the within-cluster distribution in the proposed model is given by \eqref{eq:cond dens}. 
When $c=1$, it reduces to a single Gaussian distribution, whereas when $c>1$
it is a finite mixture of Gaussian distributions sharing the same location
prototype $\bmu_j$ but having pairwise distinct covariance matrices by
\eqref{eq:distinct covariances}; all mixture terms receive strictly positive
weights by \eqref{eq:positive weights}. 
Consequently, for $c>1$ the within-cluster distribution is non-Gaussian.

In the multivariate setting, central symmetry is a weaker condition than
elliptical symmetry. 
Following \citet{fang2018} and \citet{serfling2006}, a random vector $\bX$ is said to be
centrally symmetric about a point $\bmu$ if
$
\bX-\bmu \overset{d}{=} \bmu-\bX
$.
Equivalently, if $\bX$ has a density $f$, then
$
f(\bmu+\ba)=f(\bmu-\ba)
$
for every $\ba\in\real^p$. 
Thus, central symmetry requires invariance under reflection through the center,
but does not require the contours of the distribution to be elliptical. 
Since all Gaussian terms in the $j$th location cluster are centrally symmetric about the same location prototype $\bmu_j$, their finite mixture preserves
central symmetry. 
This property is formalized in Proposition~\ref{prop:central symmetry}.
\begin{proposition}
\label{prop:central symmetry}
For each location cluster $j=1,\ldots,r$, the conditional density in
\eqref{eq:cond dens} is centrally symmetric about $\bmu_j$. 
That is, for every $\ba\in\real^p$,
\[
f\left(\bmu_j+\ba\mid j;\btheta_j\right)
=
f\left(\bmu_j-\ba\mid j;\btheta_j\right).
\]
\end{proposition}
\begin{proof}
See Section~\ref{SM:proof1} of the Appendix.
\end{proof}
Central symmetry does not imply elliptical contours.
A sufficient condition for the within-cluster distribution in our framework to be elliptically contoured is given in Corollary~\ref{cor:elliptical within-cluster distribution}.
This corollary corresponds to the finite, discrete-scale special case of the more general Gaussian scale-mixture construction described by \citet[Sec.~2.7.5, pp.~55--56]{anderson2003}.
\begin{corollary}
\label{cor:elliptical within-cluster distribution}
Suppose that, for some positive-definite matrix $\bSigma_0$, the covariance
prototypes satisfy $\bSigma_k=\lambda_k\bSigma_0$, where $\lambda_k>0$,
$k=1,\ldots,c$.
Then, for each location cluster $j$, the conditional distribution in
\eqref{eq:cond dens} is elliptically contoured about $\bmu_j$.
\end{corollary}
\begin{proof}
See Section~\ref{SM:proof2} of the Appendix.
\end{proof}
When the covariance prototypes are not proportional to a common positive-definite matrix, the resulting distribution is non-elliptical.
In that case, the covariance prototypes can encode distinct patterns of dispersion and dependence around the same location, whose combination may produce richer centrally symmetric shapes than a single Gaussian distribution.

The interpretation of $\bmu_j$ as the location of the $j$th cluster is further supported by the following immediate consequence (Corollary~\ref{cor:conditional mean}).
\begin{corollary}
\label{cor:conditional mean}
For each location cluster $j=1,\ldots,r$, the location prototype $\bmu_j$
coincides with the conditional mean of $\bX$, that is,
\[
\mathrm{E}\left(\bX\mid j\right)=\bmu_j.
\]
\end{corollary}
\begin{proof}
See Section~\ref{SM:proof3} of the Appendix.
\end{proof}

\subsection{Within-cluster covariance and dependence structure}
\label{subsec:Dependence prototypes}

The role of the covariance prototypes can be further clarified by considering the second-order moments of the location clusters. 
By Corollary~\ref{cor:conditional mean}, the conditional mean of the $j$th location cluster coincides with its location prototype $\bmu_j$. 
The corresponding covariance matrix is characterized by the following result (Corollary~\ref{cor:conditional covariance}).
\begin{corollary}
\label{cor:conditional covariance}
For each location cluster $j=1,\ldots,r$, the conditional covariance matrix of $\bX$ is
\begin{equation}
\Cov\left(\bX\mid j\right)
=
\sum_{k=1}^{c}
\pi_{k\mid j}\bSigma_k.
\label{eq:conditional covariance cluster}
\end{equation}
\end{corollary}
\begin{proof}
See Section~\ref{SM:proof4} of the Appendix.
\end{proof} 
Corollary~\ref{cor:conditional covariance} provides a useful second-order interpretation of the covariance prototypes. 
The covariance matrix of location cluster $j$ is obtained as a convex combination of the common covariance prototypes $\bSigma_1,\ldots,\bSigma_c$, with weights $\pi_{1\mid j},\ldots,\pi_{c\mid j}$.
In the unconstrained formulation, the same collection of covariance matrices is shared across all location clusters, while the weights $\pi_{k\mid j}$ are allowed to vary with $j$. 
Consequently, different location clusters may exhibit different overall covariance matrices without requiring an unrelated covariance matrix to be estimated for each cluster.

Although Corollary~\ref{cor:conditional covariance} provides a useful interpretation of the covariance prototypes at the level of second-order moments, it is important to distinguish the resulting within-cluster covariance matrix from the richer dependence structure induced by the entire conditional mixture.
\begin{remark}
\label{rem:covariance versus dependence}
The covariance matrix in \eqref{eq:conditional covariance cluster} provides only a second-order summary of the within-cluster dependence structure. 
In general, the conditional density in \eqref{eq:cond dens} cannot be reduced to a Gaussian distribution having mean $\bmu_j$ and covariance matrix $\Cov\left(\bX\mid j\right)$. In particular,
\[
\sum_{k=1}^{c}
\pi_{k\mid j}
f_{\mathrm{N}}\left(\bx;\bmu_j,\bSigma_k\right)
\neq
f_{\mathrm{N}}\left(
\bx;
\bmu_j,
\sum_{k=1}^{c}\pi_{k\mid j}\bSigma_k
\right)
\]
in general. 
Therefore, the full within-cluster dependence structure is determined by the entire collection $\left\{
\left(\pi_{k\mid j},\bSigma_k\right):
k=1,\ldots,c
\right\}
$, rather than by its weighted-average covariance matrix alone. 
This distinction is precisely what allows the proposed model to generate non-Gaussian and potentially non-elliptical cluster distributions while retaining the covariance matrix in \eqref{eq:conditional covariance cluster} as their second-order summary.
\end{remark}

Under separability, i.e., $\pi_{k\mid j}=\pi_{\bullet k}$ for every $j$, the result in \eqref{eq:conditional covariance cluster} reduces to
\begin{equation}
\Cov\left(\bX\mid j\right)
=
\sum_{k=1}^{c}
\pi_{\bullet k}\bSigma_k,
\qquad
j=1,\ldots,r.
\label{eq:conditional covariance separable}
\end{equation}
Thus, under separability, all location clusters share the same overall covariance matrix. 
More strongly, they share the entire within-cluster mixture structure, since both the covariance prototypes $\bSigma_k$ and their mixing weights $\pi_{\bullet k}$, $k=1,\ldots,c$, are common across location clusters. 
Indeed, defining
\[
g\left(\bu\right)
=
\sum_{k=1}^{c}
\pi_{\bullet k}
f_{\mathrm{N}}\left(\bu;\bzero,\bSigma_k\right),
\]
the conditional density of the $j$th location cluster can be written as
$f\left(\bx\mid j\right)=g\left(\bx-\bmu_j\right)$, $j=1,\ldots,r$.
Hence, under separability, the $r$ location-cluster distributions are translations of the same centrally symmetric distribution and differ only through their location prototypes.

\subsection{Within-cluster kurtosis}
\label{subsec:within-cluster kurtosis}

The distinction between the covariance matrix and the within-cluster distribution, emphasized in Remark~\ref{rem:covariance versus dependence}, can be further characterized through the notion of kurtosis.
A common scalar measure is Mardia's multivariate kurtosis \citep{mardia1970}.
This measure provides a global summary of the fourth-order behavior of a multivariate distribution.
For the $j$th location cluster, $j=1,\ldots,r$, let
$
\bV_j
=
\Cov(\bX\mid j)
$.
The within-cluster multivariate kurtosis is defined as
\begin{equation*}
\Kurt\left(\bX\mid j\right)
=
\mathrm{E}\left[
\left\{
(\bX-\bmu_j)^\top
\bV_j^{-1}
(\bX-\bmu_j)
\right\}^{2}
\mid j
\right].
\end{equation*}
For a $p$-variate Gaussian distribution, which corresponds to $c=1$ in the proposed model, this quantity is equal to $p(p+2)$. 

Proposition~\ref{prop:multivariate kurtosis} provides an explicit expression for the multivariate kurtosis of the distribution associated with each location cluster in terms of the covariance prototypes and their conditional weights.
\begin{proposition}
\label{prop:multivariate kurtosis}
For each location cluster $j=1,\ldots,r$, 
\begin{equation}
\Kurt\left(\bX\mid j\right)
=
\sum_{k=1}^{c}
\pi_{k\mid j}
\left[
2\tr\left\{
\left(\bV_j^{-1}\bSigma_k\right)^2
\right\}
+
\left\{
\tr\left(\bV_j^{-1}\bSigma_k\right)
\right\}^{2}
\right].
\label{eq:multivariate kurtosis mixture}
\end{equation}
\end{proposition}
\begin{proof}
See Section~\ref{SM:proof5} of the Appendix.
\end{proof}
Corollary~\ref{cor:multivariate kurtosis lower bound} shows that the multivariate kurtosis in \eqref{eq:multivariate kurtosis mixture} cannot fall below the Gaussian benchmark and is strictly larger whenever $c>1$. 
\begin{corollary}
\label{cor:multivariate kurtosis lower bound}
Under the positivity condition \eqref{eq:positive weights} and the pairwise distinctness condition \eqref{eq:distinct covariances}, for each location
cluster $j=1,\ldots,r$,
\begin{equation}
\Kurt\left(\bX\mid j\right)\geq p(p+2).
\label{eq:multivariate kurtosis lower bound}
\end{equation}
Equality holds if and only if $c=1$.
\end{corollary}
\begin{proof}
See Section~\ref{SM:proof6} of the Appendix.
\end{proof}

Under separability, the weights of the within-cluster covariance mixture do not depend on the location cluster. 
Since the corresponding conditional covariance matrix is also common across location clusters, the preceding result yields the
following Corollary~\ref{cor:multivariate kurtosis separability}.
\begin{corollary}
\label{cor:multivariate kurtosis separability}
Under separability, the multivariate kurtosis is common across location clusters. 
Specifically,
$
\Kurt\left(\bX\mid 1\right)
=
\cdots
=
\Kurt\left(\bX\mid r\right)
$.
\end{corollary}
\begin{proof}
See Section~\ref{SM:proof7} of the Appendix.  
\end{proof}

\section{Identifiability}
\label{sec:Identifiability}

Identifiability is a fundamental requirement for finite mixture models. 
Of particular relevance here, finite mixtures of multivariate Gaussian distributions with strictly positive mixing probabilities and pairwise distinct component distributions are identifiable up to a permutation of their component labels; see, among others, \citet{teicher1963} and \citet{yakowitz1968}.

Throughout this section, we work under the standing conditions \eqref{eq:distinct means}, \eqref{eq:distinct covariances}, and \eqref{eq:positive weights}, introduced in Section~\ref{sec:Model proposal}. 
These conditions ensure that all $rc$ Gaussian terms $f_{\mathrm{N}}\left(\bx;\bmu_j,\bSigma_k\right)$, $j=1,\ldots,r$, $k=1,\ldots,c$, are distinct and have strictly positive mixing probabilities. 
Indeed, two multivariate Gaussian densities coincide if and only if both their mean vectors and covariance matrices coincide. The identifiability result for finite Gaussian mixtures can therefore be applied to the unordered collection of
these $rc$ terms, including their weights, means, and covariance matrices.
The additional issue specific to the proposed parameterization is whether this unordered collection can be uniquely reorganized into $r$ location prototypes and $c$ covariance prototypes. 
We show that the distinct mean vectors identify the rows, whereas the distinct covariance matrices identify the columns.
Consequently, the row--column organization is unique up to independent permutations of the location-prototype labels and the covariance-prototype labels. 
We first establish this result for the unconstrained formulation (Section~\ref{subsec:Identifiability unconstrained}) and then consider the additional restriction imposed by separability (Section~\ref{subsec:Identifiability constrained}).

\subsection{Identifiability of the unconstrained model}
\label{subsec:Identifiability unconstrained}

Consider first the unconstrained density in \eqref{eq:unconstrained version}. 
Although it is formally a Gaussian mixture with $rc$ components, its component parameters are structured: the set of mean--covariance pairs is the Cartesian product
$
\left\{\bmu_1,\ldots,\bmu_r\right\}
\times
\left\{\bSigma_1,\ldots,\bSigma_c\right\}
$.
Proposition~\ref{prop:identifiability unconstrained} shows that this row--column structure is identifiable in addition to the individual Gaussian components.
\begin{proposition}
\label{prop:identifiability unconstrained}
Under the pairwise distinctness conditions \eqref{eq:distinct means}--\eqref{eq:distinct covariances}, and the
strict positivity condition \eqref{eq:positive weights}, the unconstrained model in \eqref{eq:unconstrained version} is identifiable up to independent permutations of the labels of the location and covariance prototypes.
\end{proposition}
\begin{proof}
See Section~\ref{SM:proof8} of the Appendix.
\end{proof}

Proposition~\ref{prop:identifiability unconstrained} shows that the structure of the joint probability matrix $\bPi=(\pi_{jk})$ is also identifiable. The distinct mean vectors determine its rows, while the distinct covariance matrices determine its columns.
Consequently, $\bPi$ is identified up to the corresponding independent row and column permutations.

This label-switching indeterminacy is more restrictive than that of an unstructured $rc$-component Gaussian mixture. Whereas an ordinary mixture is invariant under an arbitrary permutation of its $rc$ component labels, the structured parameterization in \eqref{eq:unconstrained version} is invariant only under independent permutations of the $r$ location labels and the $c$
covariance labels.

\subsection{Identifiability under separability}
\label{subsec:Identifiability constrained}

Consider now the separable model in \eqref{eq:constrained version}, for which the joint probability matrix satisfies $\bPi=\bpi_{\mathrm{R}}\bpi_{\mathrm{C}}^\top$, as established in \eqref{eq:rank one priors}. 
Since the separable model is a restricted version of the unconstrained model, Proposition~\ref{prop:identifiability unconstrained} already identifies the prototypes and the joint probability matrix, up to independent permutations of the location and covariance labels. 
It remains to verify that the marginal probability vectors are uniquely determined by $\bPi$, as established in Corollary~\ref{cor:identifiability constrained}.
\begin{corollary}
\label{cor:identifiability constrained}
Under the pairwise distinctness conditions
\eqref{eq:distinct means}--\eqref{eq:distinct covariances} and the strict
positivity condition \eqref{eq:positive weights}, the model under separability
in \eqref{eq:constrained version} is identifiable up to independent
permutations of the location- and covariance-prototype labels.
\end{corollary}
\begin{proof}
See Section~\ref{SM:proof9} of the Appendix.
\end{proof}
Corollary~\ref{cor:identifiability constrained} shows that separability does not introduce an additional source of non-identifiability. 
It restricts the joint probability as specified in \eqref{eq:rank one priors}, while the corresponding row and column marginal probabilities are uniquely recovered from its margins.

\subsection{Degenerate and boundary cases}
\label{subsec:identifiability degenerate cases}

The distinctness and positivity conditions in \eqref{eq:distinct means}--\eqref{eq:positive weights} are not merely technical. They
exclude redundant prototypes and boundary configurations that are not covered
by the identifiability results established above.

Suppose first that two location prototypes coincide, say
$\bmu_j=\bmu_h$ for some $j\neq h$.
Then, for every $k$,
$f_{\mathrm{N}}\left(\bx;\bmu_j,\bSigma_k\right)
=
f_{\mathrm{N}}\left(\bx;\bmu_h,\bSigma_k\right)$.
Consequently, the two corresponding rows of the probability table can be merged by replacing their cell probabilities with $\pi_{jk}+\pi_{hk}$, $k=1,\ldots,c$.
The representation with $r$ location prototypes is therefore redundant.

Similarly, if two covariance prototypes coincide, say $\bSigma_k=\bSigma_l$ for some $k\neq l$, then, for every $j$,
$f_{\mathrm{N}}\left(\bx;\bmu_j,\bSigma_k\right)
=
f_{\mathrm{N}}\left(\bx;\bmu_j,\bSigma_l\right)$.
The corresponding columns can consequently be merged by replacing their cell probabilities with $\pi_{jk}+\pi_{jl}$, $j=1,\ldots,r$.
Thus, the representation with $c$ covariance prototypes is redundant.

These cases explain why pairwise distinctness is imposed separately on the location and covariance prototypes. 
The conditions ensure not only that the $rc$ Gaussian terms are distinct, but also that the row--column decomposition is minimal with respect to repeated prototypes.

Strict positivity excludes boundary configurations that are not covered by the preceding identifiability results. 
If a cell probability is zero, the corresponding Gaussian component is absent from the mixture, so the full Cartesian-product representation is no longer present. 
An entire row with zero total probability removes the corresponding location prototype, whereas an entire column with zero total probability removes the corresponding covariance prototype. 
Under separability, these cases correspond respectively to a zero location marginal probability and a zero covariance marginal
probability. Such boundary configurations are therefore excluded from the parameter space considered here.
Related issues arise in mixture-of-mixtures models, where repeated or
otherwise indistinguishable elementary components can prevent recovery of the
higher-level mixture structure; see, e.g., \citet{dizio2007}.

\section{ML estimation via the ECM algorithm}
\label{sec:ML estimation}

Let $\bx_1,\ldots,\bx_n$ be independent observations from the distribution of $\bX$, under either the unconstrained formulation in \eqref{eq:unconstrained version} or the model under separability in \eqref{eq:constrained version}. 
Maximum likelihood (ML) estimation is based on the latent-variable representation of these models. 
Direct maximization of the observed-data log-likelihood is inconvenient because of the mixture structure. 
Once the latent allocations are introduced, the maximization in a conventional Gaussian mixture decomposes into component-specific updates. 
In the proposed models, instead, sharing the location and covariance prototypes across Gaussian terms couples the two parameter blocks: each
location prototype is combined with several covariance prototypes, and each covariance prototype is shared across several location prototypes. 
We therefore use the expectation--conditional-maximization (ECM) algorithm of \citet{mengrubin1993}, which replaces the M-step of the EM algorithm with a sequence of simpler conditional-maximization (CM) steps. 
For both formulations of the proposed model, ML estimation is performed by iterating until convergence through an E-step followed by two CM-steps. 
In the first CM-step, the mixing probabilities and the location prototypes are updated while keeping the covariance
prototypes fixed at their current values. 
In the second CM-step, the covariance prototypes are updated conditionally on the newly updated
location prototypes. 
The distinction between the unconstrained and separable formulations affects the E-step and the update of the mixing probabilities, whereas the conditional updates of the location and covariance prototypes have the same general structure.

Following, for example, the notation of \citet{tomarchio2024skew}, throughout the algorithmic description a single dot denotes parameter values from the previous iteration, whereas two dots denote updated parameter values at the current iteration. 
We derive the ECM algorithm for the unconstrained formulation in Section~\ref{subsec:ML unconstrained}; further details on the formulation under
separability, initialization, and the stopping criterion are provided in Section~\ref{sec:ECM details} of the Appendix.


\subsection{Unconstrained model}
\label{subsec:ML unconstrained}

For the unconstrained model in \eqref{eq:unconstrained version}, the observed-data log-likelihood is
\begin{equation}
\ell\left(\btheta\right)
=
\sum_{i=1}^{n}
\log
\left\{
\sum_{j=1}^{r}
\sum_{k=1}^{c}
\pi_{jk}
f_{\mathrm{N}}
\left(
\bx_i;\bmu_j,\bSigma_k
\right)
\right\}.
\label{eq:observed loglik unconstrained}
\end{equation}
Direct maximization of \eqref{eq:observed loglik unconstrained} is complicated by the logarithm of the double sum. 
The following latent-variable representation of the model leads naturally to an ECM procedure.

\subsubsection*{Complete-data formulation}

For each observation $\bx_i$, $i=1,\ldots,n$, let $Z_{ijk}$ equal 1 if $\bx_i$ is associated with location prototype $\bmu_j$ and covariance prototype $\bSigma_k$, and 0 otherwise.
The collection of joint latent indicators for $\bx_i$ can be conveniently arranged in the $r\times c$ latent allocation matrix
$
\bZ_i
=
\left(Z_{ijk}\right)_
{\substack{j=1,\ldots,r\\k=1,\ldots,c}}
$.
The row and column marginal latent indicators are defined as
\begin{equation}
Z_{ij\bullet}
=
\sum_{k=1}^{c}Z_{ijk}
\quad\text{and}\quad
Z_{i\bullet k}
=
\sum_{j=1}^{r}Z_{ijk}.
\label{eq:latent margins}
\end{equation}
Thus, $Z_{ij\bullet}=1$ indicates that $\bx_i$ is associated with the
$j$th location prototype, irrespective of the covariance prototype,
whereas $Z_{i\bullet k}=1$ indicates that $\bx_i$ is associated with
the $k$th covariance prototype, irrespective of the location prototype.
The latent allocation matrix $\bZ_i$, augmented with its row and column
margins, can therefore be represented as
\begin{equation}
\renewcommand{\arraystretch}{0.60}
\begin{array}{c|ccccc|c}
& \bSigma_1 & \cdots & \bSigma_k & \cdots & \bSigma_c & \\
\hline
\bmu_1
& Z_{i11} & \cdots & Z_{i1k} & \cdots & Z_{i1c}
& Z_{i1\bullet} \\
\vdots
& \vdots & \ddots & \vdots & & \vdots
& \vdots \\
\bmu_j
& Z_{ij1} & \cdots & Z_{ijk} & \cdots & Z_{ijc}
& Z_{ij\bullet} \\
\vdots
& \vdots & & \vdots & \ddots & \vdots
& \vdots \\
\bmu_r
& Z_{ir1} & \cdots & Z_{irk} & \cdots & Z_{irc}
& Z_{ir\bullet} \\
\hline
& Z_{i\bullet 1} & \cdots & Z_{i\bullet k} & \cdots
& Z_{i\bullet c} & 1
\end{array}.
\label{eq:latent allocation table}
\end{equation}
This is the observation-level latent counterpart of the prior probability table in \eqref{eq:priors unconstrained}.

The latent structure of the unconstrained model can then be summarized
through the following hierarchical representation:
\begin{equation}
\begin{aligned}
\vect\left(\bZ_i\right)
&\stackrel{\mathrm{iid}}{\sim}
\mathcal{M}_{rc}\left(\vect\left(\bPi\right)\right),\\
\bX_i\mid Z_{ijk}=1
&\stackrel{\mathrm{ind}}{\sim}
\mathcal{N}_p\left(\bmu_j,\bSigma_k\right),
\qquad
j=1,\ldots,r,\quad k=1,\ldots,c,
\end{aligned}
\label{eq:hierarchical representation unconstrained}
\end{equation}
where $\mathcal{M}_{rc}\{\vect(\bPi)\}$ denotes a one-trial multinomial distribution over $rc$ categories, with cell-probability vector $\vect(\bPi)$, and where $\vect(\bPi)$ is obtained by stacking the entries of the matrix $\bPi$ row by row.

Let $z_{ijk}$ denote a realization of $Z_{ijk}$. 
Ignoring additive constants that do not depend on the model parameters, the complete-data log-likelihood is
\begin{equation}
\begin{aligned}
\ell_c\left(\btheta\right)
={}&
\sum_{i=1}^{n}
\sum_{j=1}^{r}
\sum_{k=1}^{c}
z_{ijk}\log\pi_{jk}
-
\frac{1}{2}
\sum_{i=1}^{n}
\sum_{j=1}^{r}
\sum_{k=1}^{c}
z_{ijk}\log\left|\bSigma_k\right|
\\
&
-
\frac{1}{2}
\sum_{i=1}^{n}
\sum_{j=1}^{r}
\sum_{k=1}^{c}
z_{ijk}
\left(\bx_i-\bmu_j\right)^\top
\bSigma_k^{-1}
\left(\bx_i-\bmu_j\right).
\end{aligned}
\label{eq:complete loglik unconstrained}
\end{equation}

\subsubsection*{E-step}

Given 
$\dot{\btheta}$, the E-step requires the calculation of 
$
Q\left(\btheta\mid\dot{\btheta}\right)
=
\mathrm{E}_{\dot{\btheta}}
\left[
\ell_c\left(\btheta\right)
\mid
\bx_1,\ldots,\bx_n
\right]
$,
where $\mathrm{E}_{\dot{\btheta}}$ denotes expectation with respect to the conditional distribution of the latent variables given the observed data, evaluated at $\dot{\btheta}$.
Since the latent indicators enter linearly in \eqref{eq:complete loglik unconstrained}, this amounts to replacing each $z_{ijk}$ by
$
\ddot z_{ijk}
=
\mathrm{E}_{\dot{\btheta}}
\left(
Z_{ijk}\mid\bx_i
\right)
$,
where
\begin{equation}
\ddot z_{ijk}
=
\frac{
\dot{\pi}_{jk}
f_{\mathrm{N}}
\left(
\bx_i;
\dot{\bmu}_j,
\dot{\bSigma}_k
\right)
}{
\displaystyle
\sum_{h=1}^{r}
\sum_{l=1}^{c}
\dot{\pi}_{hl}
f_{\mathrm{N}}
\left(
\bx_i;
\dot{\bmu}_h,
\dot{\bSigma}_l
\right)
}.
\label{eq:posterior joint}
\end{equation}
The quantity $\ddot z_{ijk}$ is the posterior probability that observation $i$ is associated with the pair formed by location prototype $j$ and covariance prototype $k$, evaluated at the current fit.
The corresponding posterior row and column marginal probabilities are
\begin{equation*}
\ddot z_{ij\bullet}
=
\sum_{k=1}^{c}\ddot z_{ijk},
\quad
j=1,\ldots,r,
\quad\text{and}\quad
\ddot z_{i\bullet k}
=
\sum_{j=1}^{r}\ddot z_{ijk},
\quad
k=1,\ldots,c.
\end{equation*}
Hence, the row--column organization used for the prior-probability matrix in \eqref{eq:priors unconstrained} and for the latent indicators in \eqref{eq:complete loglik unconstrained} also carries over to the posterior quantities. 
In particular, $\ddot z_{ij\bullet}$ represents the posterior uncertainty about membership in location cluster $j$, whereas $\ddot z_{i\bullet k}$ represents the posterior uncertainty about membership in the $k$th dependence prototype.
Consequently, the resulting $Q$-function is
\begin{equation}
\begin{aligned}
Q\left(\btheta\mid\dot{\btheta}\right)
={}&
\sum_{i=1}^{n}
\sum_{j=1}^{r}
\sum_{k=1}^{c}
\ddot z_{ijk}\log\pi_{jk}
-
\frac{1}{2}
\sum_{i=1}^{n}
\sum_{j=1}^{r}
\sum_{k=1}^{c}
\ddot z_{ijk}
\log\left|\bSigma_k\right|
\\
&
-
\frac{1}{2}
\sum_{i=1}^{n}
\sum_{j=1}^{r}
\sum_{k=1}^{c}
\ddot z_{ijk}
\left(\bx_i-\bmu_j\right)^\top
\bSigma_k^{-1}
\left(\bx_i-\bmu_j\right).
\end{aligned}
\label{eq:Q unconstrained}
\end{equation}

\subsubsection*{CM-step 1: mixing probabilities and location prototypes}

In the first conditional maximization step, the $Q$-function in \eqref{eq:Q unconstrained} is maximized with respect to the joint mixing probabilities $\{\pi_{jk}\}$ and the location prototypes $\{\bmu_j\}$, while the covariance prototypes are held fixed at $\dot{\bSigma}_1,\ldots,\dot{\bSigma}_c$.
Notice that, conditional on the current covariance prototypes, the terms of the $Q$-function involving the mixing probabilities and those involving the location prototypes are parameter-wise separable. 
Hence, both sets of parameters can be updated within the same CM-step.

Maximization with respect to the joint mixing probabilities, subject to
$\displaystyle \sum_{j=1}^{r}\sum_{k=1}^{c}\pi_{jk}=1$,
gives
\begin{equation*}
\ddot{\pi}_{jk}
=
\frac{1}{n}
\sum_{i=1}^{n}
\ddot z_{ijk},
\qquad
j=1,\ldots,r,\quad k=1,\ldots,c.
\end{equation*}
The corresponding marginal probabilities are therefore
\begin{equation*}
\ddot{\pi}_{j\bullet}
=
\frac{1}{n}
\sum_{i=1}^{n}
\ddot z_{ij\bullet},
\quad
j=1,\ldots,r,
\quad\text{and}\quad
\ddot{\pi}_{\bullet k}
=
\frac{1}{n}
\sum_{i=1}^{n}
\ddot z_{i\bullet k},
\quad
k=1,\ldots,c.
\end{equation*}


Maximization the $Q$-function in \eqref{eq:Q unconstrained} with respect to $\bmu_j$ yields
\begin{equation}
\ddot{\bmu}_j
=
\left(
\sum_{i=1}^{n}
\sum_{k=1}^{c}
\ddot z_{ijk}
\dot{\bSigma}_k^{-1}
\right)^{-1}
\left(
\sum_{i=1}^{n}
\sum_{k=1}^{c}
\ddot z_{ijk}
\dot{\bSigma}_k^{-1}
\bx_i
\right),
\qquad
j=1,\ldots,r.
\label{eq:update mu}
\end{equation}
Unlike the usual update for a component-specific mean in a Gaussian mixture, \eqref{eq:update mu} is a matrix-weighted average of the observations. 
This reflects the fact that the same $\bmu_j$ is shared across Gaussian terms characterized by potentially different covariance matrices.

\subsubsection*{CM-step 2: covariance prototypes}

In the next conditional maximization step, the location prototypes are fixed at their updated values $\ddot{\bmu}_j$. 
Maximization the $Q$-function in \eqref{eq:Q unconstrained} with respect to $\bSigma_k$ yields
\begin{equation}
\ddot{\bSigma}_k
=
\frac{
\displaystyle
\sum_{i=1}^{n}
\sum_{j=1}^{r}
\ddot z_{ijk}
\left(\bx_i-\ddot{\bmu}_j\right)
\left(\bx_i-\ddot{\bmu}_j\right)^\top
}{
\displaystyle
\sum_{i=1}^{n}
\ddot z_{i\bullet k}
},
\qquad
k=1,\ldots,c.
\label{eq:update Sigma}
\end{equation}
Thus, each covariance prototype is estimated by pooling information across all location clusters, weighted by the corresponding joint posterior probabilities.

\section{Real data analyses}
\label{sec:Real data analyses}

In Sections~\ref{crabs} and~\ref{primate}, we illustrate the practical utility of the proposed models by applying them to two real datasets.
As a benchmark, we consider the classical unconstrained Gaussian mixture model, fitted using either the \texttt{mclust} \citep{Scrucca23:mclust} or the \texttt{mixture} \citep{mixture2025} package in \texttt{R}, both of which are widely used in the model-based clustering literature. 
Here, we fit the benchmark model using both packages and report the results corresponding to the fit with the lowest BIC. 

\subsection{Crabs dataset}
\label{crabs}

The first real-data application concerns the \textit{crabs} dataset, available in the \texttt{MASS} package \citep{venables99} in \texttt{R}. 
Introduced by \citet{campbell74}, these data have been extensively analyzed in the model-based clustering literature (see, e.g., \citealp{mclachlanpeel2000, mcnicholas16}).
The dataset comprises $n = 200$ observations on $p=5$ morphometric measurements: frontal lobe size (\texttt{FL}), rear width (\texttt{RW}), carapace length (\texttt{CL}), carapace width (\texttt{CW}), and body depth (\texttt{BD}).
The specimens are classified according to species (blue and orange) and sex (male and female), resulting in four known groups of observations.

\begin{figure}[!ht]
    \centering
    \includegraphics[width=0.70\textwidth]{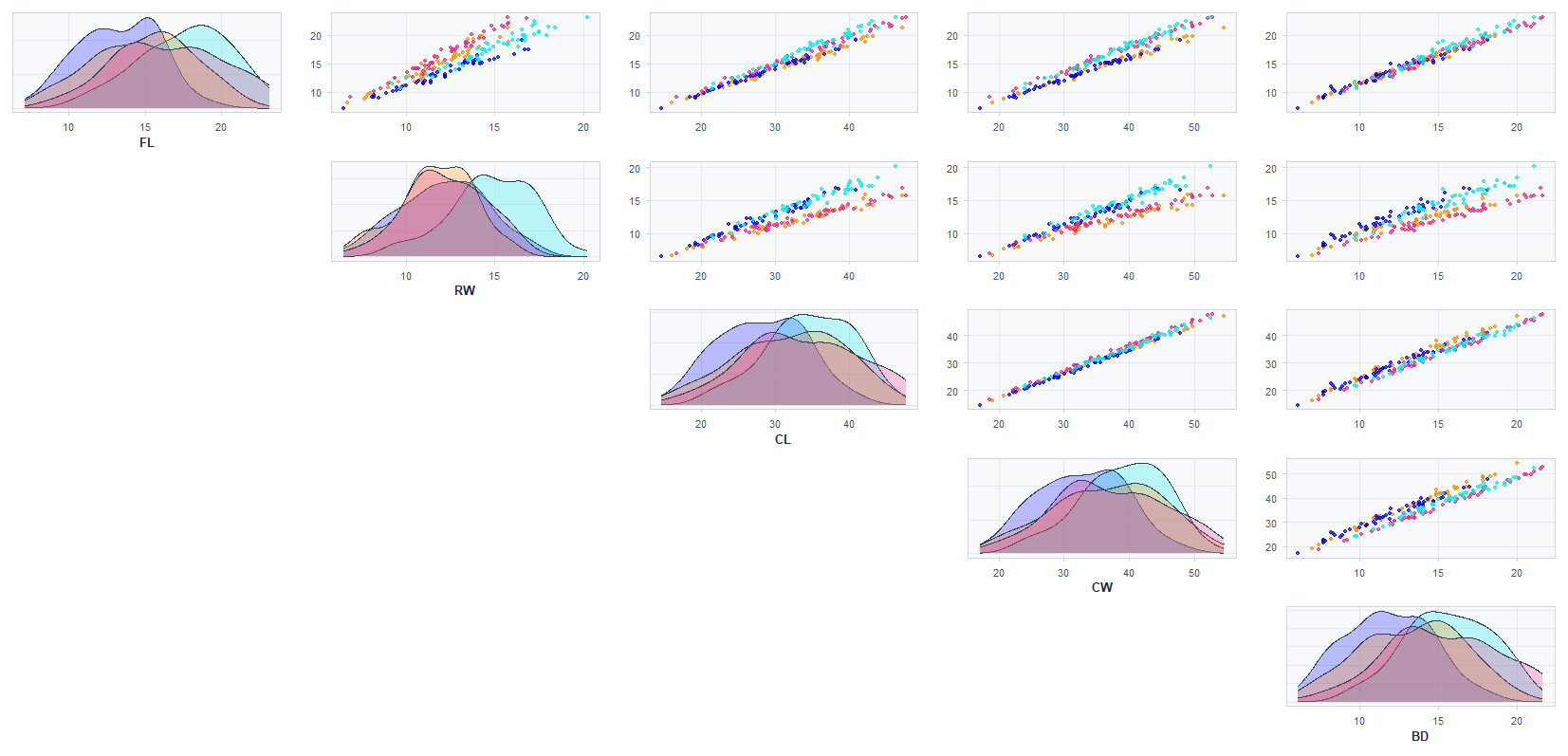}
		\caption{Pairwise scatterplot matrix of the five morphometric measurements in
the \textit{crabs} dataset, with points colored by the four true
species--sex groups.}
    \label{fig:crabs_scatterplot}
\end{figure}

As noted by \citet{mcnicholas16}, the \textit{crabs} dataset is particularly challenging for model-based clustering because of the strong correlations among variables and the substantial overlap between groups.
These features are clearly visible in the matrix of pairwise scatterplots shown in \figurename~\ref{fig:crabs_scatterplot}, where the points are colored according to their true group labels.

We fit both the unconstrained model and the model under separability to these data, considering $r \in \{1,\ldots,5\}$ location prototypes and $c \in \{1,\ldots,4\}$ covariance prototypes.
The results indicate that the unconstrained model with $r=4$ and $c=2$ provides the best fit among the proposed specifications, achieving a BIC of $2851.39$. 
For comparison, the classical unconstrained Gaussian mixture model, fitted for $g\in\{1,\ldots,5\}$ components, attains its minimum BIC of $2979.82$ when $g=4$. 
Since lower BIC values indicate better fit, this result shows that the proposed unconstrained model provides a substantially better fit to these data than the classical Gaussian mixture model.

From a clustering perspective, the BIC-selected proposed model achieves an ARI of $0.82$, indicating strong agreement with the true group labels. 
The classical Gaussian mixture model attains a considerably lower ARI of $0.51$. 
Thus, the proposed framework provides a substantially more accurate clustering solution, suggesting that its separate location and covariance prototypes capture the structure of these data more effectively.

\begin{figure}[!ht]
    \centering
    \includegraphics[width=0.70\textwidth]{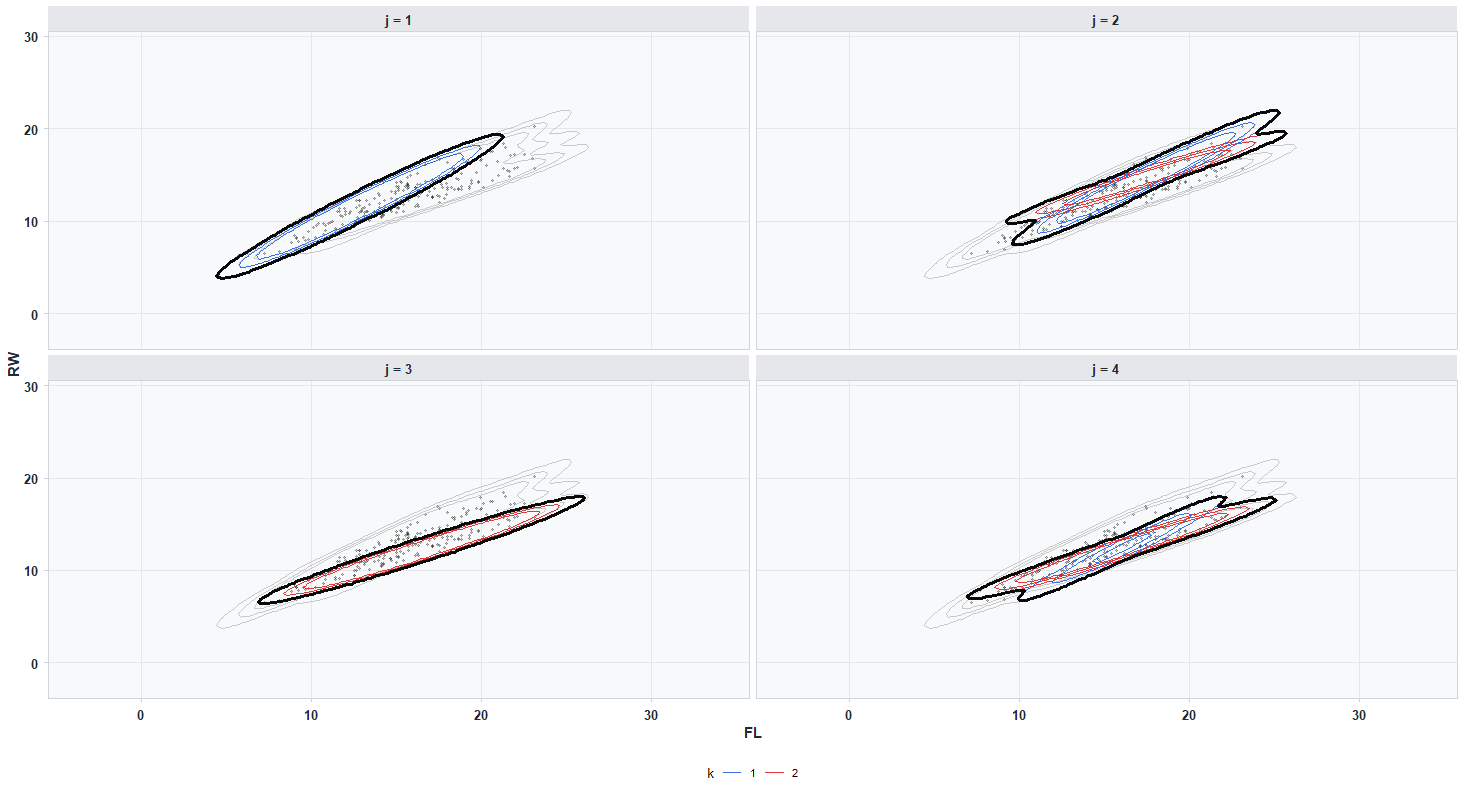}
		\caption{Cluster-specific contours for the fitted unconstrained model with
$r=4$ location and $c=2$ covariance prototypes, for \texttt{RW} and
\texttt{FL} in the \textit{crabs} data. Black contours show the estimated
within-cluster densities, and light-gray contours show the overall fitted
density.}
    \label{fig:crabs_contours}
\end{figure}

To further examine the interaction between the location and covariance prototypes, \tablename~\ref{tab:priors_crabs} reports the estimated joint prior probability matrix $\widehat{\bPi}$ and its corresponding row and column marginal probability vectors, $\widehat{\bpi}_{\mathrm{R}}$ and $\widehat{\bpi}_{\mathrm{C}}$, respectively, obtained from the fitted unconstrained model. 
The corresponding conditional probabilities of the covariance prototypes given the location prototypes, collected in $\widehat{\bPi}_{\mathrm{C}\mid\mathrm{R}}$, are reported in
\tablename~\ref{tab:cond_crabs}.
Inspection of \tablename~\ref{tab:priors_crabs} shows that the four location prototypes have different marginal prevalences, whereas the two covariance
prototypes have approximately equal marginal probabilities.
The largest joint probabilities correspond to the pairs $(\bmu_1,\bSigma_1)$ and $(\bmu_3,\bSigma_2)$, which together account for more than $57\%$ of the total probability mass. 
This indicates that the heterogeneity of the data is concentrated primarily in these two mean--covariance configurations.
\begin{table}[!ht]
\centering
\caption{Estimated joint and conditional prior probability matrices for the
location and covariance prototypes obtained from the unconstrained model fitted
to the \textit{crabs} dataset.}
\label{tab:crabs_probabilities}
\begin{subtable}[t]{0.50\textwidth}
\centering
\caption{Joint probability matrix $\widehat{\bPi}$.}
\label{tab:priors_crabs}
\renewcommand{\arraystretch}{0.55}
\resizebox{\linewidth}{!}{%
\begin{tabular}{c|cc|c}
\toprule
& $\bSigma_1$ & $\bSigma_2$ & Marginal \\
\midrule
$\bmu_1$ & $0.312$ & $8.63 \times 10^{-6}$ & $0.312$ \\
$\bmu_2$ & $0.164$ & $0.074$ & $0.238$ \\
$\bmu_3$ & $1.14 \times 10^{-9}$ & $0.260$ & $0.260$ \\
$\bmu_4$ & $0.031$ & $0.160$ & $0.191$ \\
\midrule
Marginal & $0.507$ & $0.494$ & $1.000$ \\
\bottomrule
\end{tabular}%
}
\end{subtable}
\hfill
\begin{subtable}[t]{0.48\textwidth}
\centering
\caption{Conditional probability matrix
$\widehat{\bPi}_{\mathrm{C}\mid\mathrm{R}}$.}
\label{tab:cond_crabs}
\renewcommand{\arraystretch}{0.55}
\resizebox{\linewidth}{!}{%
\begin{tabular}{c|cc|c}
\toprule
& $\bSigma_1$ & $\bSigma_2$ & Row sum \\
\midrule
$\bmu_1$ & $1.000$ & $2.74 \times 10^{-5}$ & $1.000$ \\
$\bmu_2$ & $0.690$ & $0.310$ & $1.000$ \\
$\bmu_3$ & $4.37 \times 10^{-9}$ & $1.000$ & $1.000$ \\
$\bmu_4$ & $0.161$ & $0.839$ & $1.000$ \\
\bottomrule
\end{tabular}%
}
\end{subtable}
\end{table}
As for the two covariance prototypes $\bSigma_1$ and $\bSigma_2$, they do not operate in the same way across all location clusters. 
The conditional probability matrix $\widehat{\bPi}_{\mathrm{C}\mid\mathrm{R}}$, reported in
\tablename~\ref{tab:cond_crabs}, reveals a clear structural dichotomy.
The clusters associated with the location prototypes $\bmu_1$ and $\bmu_3$
are characterized by an almost deterministic association with a single
covariance prototype, namely $\bSigma_1$ and $\bSigma_2$, respectively, with the alternative probabilities being nearly zero. 
In contrast, the clusters associated with $\bmu_2$ and $\bmu_4$ combine both covariance prototypes with non-negligible probabilities. 
These clusters therefore exploit the shared covariance prototypes in different combinations, generating the flexible, potentially non-elliptical within-cluster distributions discussed in Section~\ref{sec:Motivation} and
illustrated by the contour plots in
\figurename~\ref{fig:crabs_contours}.
In detail, \figurename~\ref{fig:crabs_contours} displays the estimated weighted within-cluster density contours associated with each location prototype, together with the overall fitted mixture density, for the \texttt{RW} and \texttt{FL} variables.
These variables were selected as representative of the morphometric characteristics of the dataset. 
More precisely, for location prototype $\bmu_j$, $j=1,\ldots,4$, the plotted weighted density is $\widehat{\pi}_{j\bullet} f(\bx\mid j; \widehat{\btheta}_j)$; this quantity corresponds to the $j$th location-cluster contribution in the decomposition of the unconstrained density given in \eqref{eq:unconstrained version 2}.
For the location prototypes $\bmu_1$ and $\bmu_3$, the contours are nearly
elliptical, reflecting the almost deterministic association of these clusters
with a single covariance prototype. 
In contrast, the clusters associated with $\bmu_2$ and $\bmu_4$ combine both
covariance prototypes and exhibit more complex, non-elliptical contours.
Such shapes would generally not be adequately represented by a single
Gaussian distribution, illustrating the additional within-cluster flexibility
provided by the proposed model.

A domain interpretation is also consistent with the fitted structure.
The five measurements are linear body dimensions that reflect overall size and
relative body shape.
In their analysis of these data, \citet{campbell74} found that
differences between colour forms and sexes were primarily expressed through
contrasts among body dimensions and reported evidence against covariance
homogeneity across the four groups.
These findings are consistent with the fitted $r=4$ and $c=2$ structure, in
which the location prototypes represent distinct morphometric regimes, while
the covariance prototypes capture recurring, but not uniformly expressed,
patterns of within-group variability and dependence.

\subsection{Primate Scapulae dataset}
\label{primate}

\begin{figure}[!ht]
    \centering
    \includegraphics[width=0.98\textwidth]{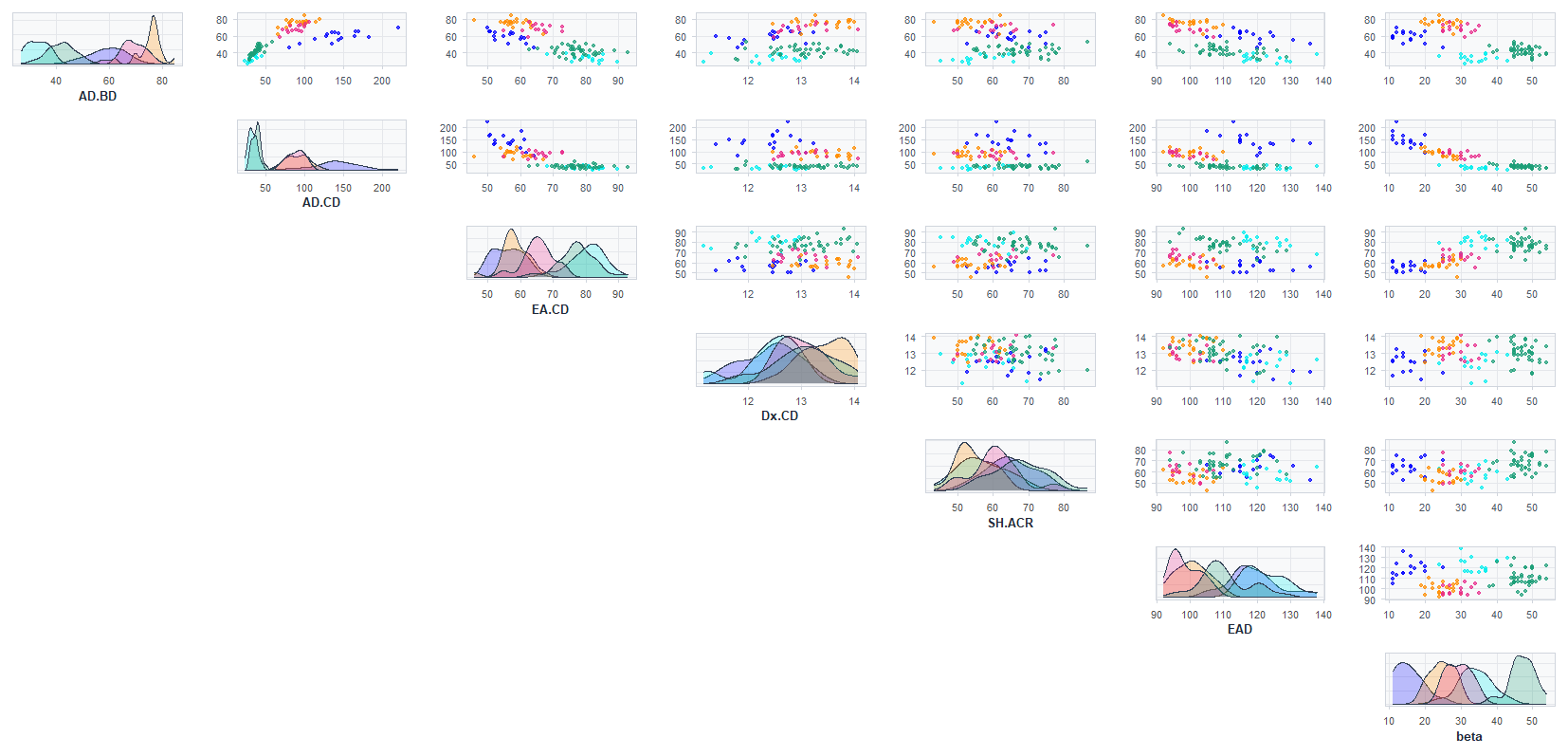}
		\caption{Pairwise scatterplot matrix of the seven morphometric measurements in the \textit{primate.scapulae} dataset, with points colored by their true group labels.}
    \label{fig:primate_scatterplot}
\end{figure}

The second application considers the \textit{primate.scapulae} dataset, which was originally provided in the \texttt{MMST} package \citep{MMSTpkg}. 
Although this package has been archived from the CRAN repository, its source code and historical versions remain accessible through the CRAN archive.
Originally compiled as part of the broader comparative morphological study of thirty primate genera by \citet{ashton1965scapular}, the dataset considered here comprises adult specimens from five genera: \textit{Hylobates}, \textit{Pongo}, \textit{Pan}, \textit{Gorilla}, and \textit{Homo}. 
These genera define the five known groups in the dataset.
The dataset comprises $n = 105$ observations described by eight variables capturing structural scapular proportions rather than functional properties.
These comprise five morphometric indices (\texttt{AD.BD}, \texttt{AD.CD}, \texttt{EA.CD}, \texttt{Dx.CD}, and \texttt{SH.ACR}) and three angular measurements (\texttt{EAD}, \texttt{beta}, and \texttt{gamma}). 
Consistent with previous analyses \citep{Izen:Mode:2008}, we omit the angle \texttt{gamma}, which was not available for specimens of the genus \textit{Homo}, resulting in a total of $p=7$ variables.
The pairwise scatterplot matrix in \figurename~\ref{fig:primate_scatterplot} shows that some genera are well separated, whereas others exhibit greater overlap.

We fit both the unconstrained model and the model under separability to this dataset, considering $r\in\{1,\ldots,6\}$ location prototypes and $c\in\{1,\ldots,4\}$ covariance prototypes. 
The model under separability with $r=5$ and $c=3$ provides the best fit,
achieving a BIC of $4483.29$.
For comparison, the classical unconstrained Gaussian mixture model, fitted for $g\in\{1,\ldots,6\}$ components, attains its minimum BIC of $4609.94$ for $g=2$. 
Thus, it provides a substantially worse fit than the proposed model and, in addition, selects a two-component solution that does not recover the five known groups in the dataset.

From a clustering perspective, the best-BIC proposed model achieves an ARI of $0.84$, indicating strong agreement with the five true group labels.
By contrast, the classical Gaussian mixture model achieves a substantially lower ARI of $0.48$.
Its lower clustering performance is at least partly attributable to the BIC-selected number of components, which does not coincide with the five known groups.
Thus, the proposed model provides a more accurate recovery of the underlying group structure in this dataset.

To gain further insight into the estimated model structure, we examine the marginal mixing-proportion vectors $\bpi_{\mathrm{R}}$ and $\bpi_{\mathrm{C}}$, which govern the location and covariance prototypes, respectively.
The estimated location proportions, $\widehat{\bpi}_{\mathrm{R}}=(0.381,0.324,0.143,0.057,0.095)^\top$, closely
reflect the relative frequencies of the five primate genera in the sample, with the first two location prototypes accounting for $70.5\%$ of the observations.
The estimated covariance-prototype proportions, $\widehat{\bpi}_{\mathrm{C}}=(0.558,0.114,0.327)^\top$, quantify the
contributions of the $c=3$ covariance structures.
The first prototype has the largest weight, $55.8\%$, whereas the remaining prototypes provide additional patterns of variability and dependence across the measured features.
Under separability, $\bPi=\bpi_{\mathrm{R}}\bpi_{\mathrm{C}}^\top$, so the mixture of covariance prototypes is the same for every location group.
This suggests that the morphological differences among the primate genera are represented primarily through shifts in the location prototypes $\bmu_j$, whereas the within-group variability and dependence structures are shared through a common covariance dictionary.
The result is a parsimonious representation that nevertheless retains within-group flexibility.

\begin{figure}[!ht]
    \centering
    \includegraphics[width=0.80\textwidth]{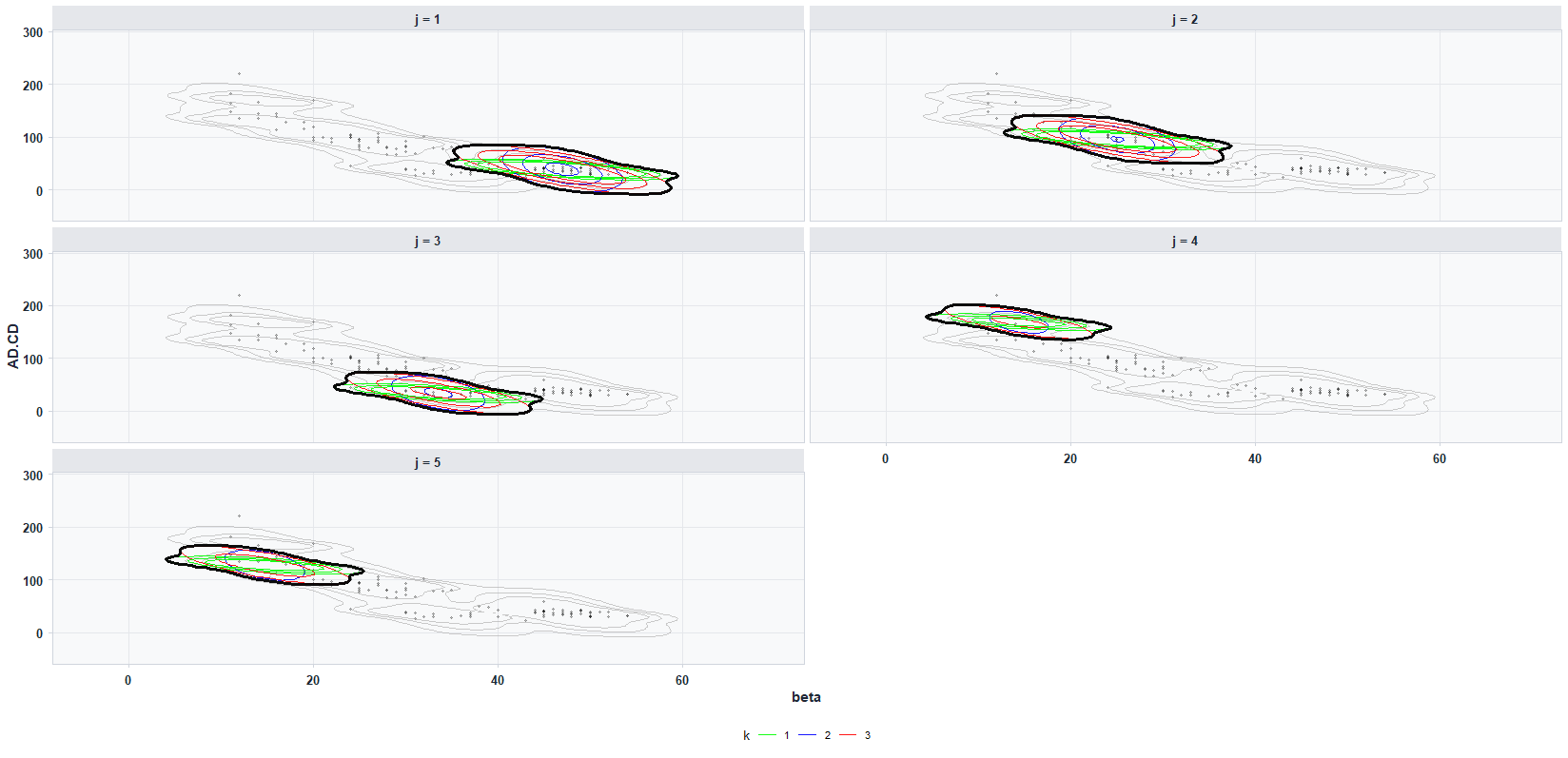}
		\caption{Fitted density contours for the \textit{primate.scapulae} data under
the model with $r=5$ location and $c=3$ covariance prototypes, for the
\texttt{beta}--\texttt{AD.CD} pair, showing the $rc$ prototype combinations
and the overall mixture density.}
    \label{fig:primate_contours}
\end{figure}

This structure is further illustrated in
\figurename~\ref{fig:primate_contours}, which displays the estimated density
contours for each combination of location and covariance prototypes, together
with the overall fitted mixture density, for the variables
\texttt{beta} and \texttt{AD.CD}.
These variables were selected as representative of the morphometric
characteristics of the dataset.
The contours associated with the different location prototypes have distinct
centres, reflecting differences in the estimated morphological profiles.
However, under separability, their shapes are the same up to translation,
because all location prototypes share the same mixture of covariance
prototypes.
Moreover, the contours are clearly non-elliptical, illustrating the ability of
the proposed model to represent flexible within-cluster distributions.

A domain interpretation is also consistent with this result.
The variables describe aspects of scapular form and orientation that are relevant to primate shoulder morphology and locomotor behaviour \citep{ashton1965scapular,lee2023shoulder}.
The selected value $r=5$ is compatible with the five genera represented in the dataset, whereas the common covariance-mixture structure under separability suggests that genera differ primarily in average scapular morphology while sharing recurring patterns of within-group variability and dependence.

\section{Conclusions}
\label{sec:Conclusion}

This paper introduced a Gaussian mixture framework in which separate latent dimensions govern location and covariance. By combining $r$ location prototypes
with $c$ covariance prototypes, the model organizes $rc$ Gaussian components into $r$ location clusters, while allowing the association between the two prototype systems either to remain unrestricted or to satisfy separability.
Theoretical results show that this combinatorial parameter sharing yields substantial savings relative to an unrestricted $rc$-component Gaussian mixture and, for $c>1$, flexible centrally symmetric within-cluster distributions that may be non-elliptical.
Under the stated positivity and distinctness conditions, both formulations are identifiable up to independent label permutations, and the ECM algorithm provides closed-form updates for all parameters.
The simulation study supports parameter recovery, location-cluster recovery,
and BIC-based discrimination between the two formulations, while the real-data
analyses show that the preferred association structure is data-dependent: the
unconstrained formulation is preferred for the \textit{crabs} data, whereas the
formulation under separability is preferred for the
\textit{primate.scapulae} data.

Several directions for future research follow naturally from the proposed framework. 
First, building, for example, on \citet{Lin2009}, \citet{Peel:McLa:Robu:2000}, and \citet{WangNgMcLachlan2009} (see, also, \citealp{Lin2010}), a natural extension would replace the Gaussian components with multivariate skew-normal, $t$, or skew-$t$ distributions, allowing the location and covariance prototypes to be complemented by separate skewness and/or tail-weight parameters.
Second, building, for example, on the parsimonious covariance structures of
\citet{banfield1993} (see, also, \citealp{Cele:Gova:Gaus:1995}),
\citet{mcnicholas2008}, and \citet{biernacki2014stable}, one could apply one
of these decompositions to the covariance matrices. 
In this way, each covariance prototype would be decomposed into separate prototype families associated with the constituent terms of the selected decomposition. 
For example, under the eigendecomposition, four distinct categorical latent mechanisms could govern location, volume, shape, and orientation, respectively, with the selected prototypes combined to construct each Gaussian component.
Third, the framework could be extended to conditional modelling with covariates. 
In finite mixtures of regression models, covariates enter the component-specific mean functions while the mixing proportions remain fixed \citep{QuandtRamsey1978,WedelDeSarbo1995}. 
Within the proposed framework, the location prototypes could therefore be replaced by regression-coefficient prototypes. 
The separation principle could operate within this regression layer: separate latent mechanisms could govern individual regression coefficients, or a common latent mechanism could select an entire coefficient vector, including intercepts and slopes. 
The covariance prototypes would continue to describe residual variability and dependence.

\vspace{-5mm}

\section{Disclosure Statement}\label{disclosure-statement}

The authors declare that they have no conflicts of interest.

\vspace{-5mm}

\section{Data Availability Statement}\label{data-availability-statement}

The data used in this study are available, with details on their location provided in Section~\ref{sec:Real data analyses}.




\clearpage
\begin{center}
	\Large{Appendix}
\end{center}
\begin{center}
\bigskip
\Large{\textbf{Gaussian Mixture Models with Distinct Mean and Covariance Prototypes}}
\end{center}
\bigskip
\bigskip
\bigskip
\bigskip

 %
%

\appendix

This Appendix collects technical details, proofs, and additional
analyses supporting the main paper. 
Section~\ref{SM:Proofs} presents the proofs
of the propositions and corollaries. 
Section~\ref{SM:Additional features of the proposed model} discusses parameter parsimony and the two-dimensional
representation of latent heterogeneity. 
Section~\ref{sec:Relation with existing
literature} expands the discussion of connections with related mixture and
latent-structure models. Section~\ref{sec:ECM details} provides further details
on ECM estimation, including the separable formulation, initialization, and
stopping criterion. Finally, Section~\ref{sec: sim} presents the simulation
study, including its design, performance assessment, and numerical results.

\renewcommand{\thesection}{A}
\renewcommand{\theequation}{A\arabic{equation}}
\renewcommand{\thetable}{A\arabic{table}}
\renewcommand{\thefigure}{A\arabic{figure}}

\section{Proofs of propositions and corollaries in the main paper}
\label{SM:Proofs}

This section collects the proofs of the propositions and corollaries presented in the main paper.


\subsection{Proof of Proposition \ref{prop:central symmetry}}
\label{SM:proof1}

\begin{proof}
For each $k=1,\ldots,c$, the multivariate Gaussian density with mean
$\bmu_j$ and covariance matrix $\bSigma_k$ satisfies
\[
f_{\mathrm{N}}\left(\bmu_j+\ba;\bmu_j,\bSigma_k\right)
=
f_{\mathrm{N}}\left(\bmu_j-\ba;\bmu_j,\bSigma_k\right),
\]
since
\[
\ba^\top\bSigma_k^{-1}\ba
=
(-\ba)^\top\bSigma_k^{-1}(-\ba).
\]
Therefore,
\[
\begin{aligned}
f\left(\bmu_j+\ba\mid j;\btheta_j\right)
&=
\sum_{k=1}^{c}
\pi_{k\mid j}
f_{\mathrm{N}}\left(\bmu_j+\ba;\bmu_j,\bSigma_k\right)\\
&=
\sum_{k=1}^{c}
\pi_{k\mid j}
f_{\mathrm{N}}\left(\bmu_j-\ba;\bmu_j,\bSigma_k\right)\\
&=
f\left(\bmu_j-\ba\mid j;\btheta_j\right),
\end{aligned}
\]
which proves the result.
\end{proof}


\subsection{Proof of Corollary \ref{cor:elliptical within-cluster distribution}}
\label{SM:proof2}

\begin{proof}
Consider the affine transformation
\[
\bZ=\bSigma_0^{-1/2}(\bX-\bmu_j).
\]
Conditional on location cluster $j$, $\bZ$ follows a finite mixture of centered Gaussian distributions with covariance matrices
$\lambda_k\bI_p$. 
Its density is therefore a function of $\bZ^\top\bZ$ only, which proves that the distribution of $\bX\mid j$ is elliptically contoured about $\bmu_j$.
\end{proof}

\subsection{Proof of Corollary \ref{cor:conditional mean}}
\label{SM:proof3}

\begin{proof}
Using the conditional mixture representation,
\[
\begin{aligned}
\mathrm{E}\left(\bX\mid j\right)
&=
\sum_{k=1}^{c}
\pi_{k\mid j}
\mathrm{E}\left(\bX\mid j,k\right)\\
&=
\sum_{k=1}^{c}
\pi_{k\mid j}\bmu_j
=
\bmu_j,
\end{aligned}
\]
since $\displaystyle\sum_{k=1}^{c}\pi_{k\mid j}=1$.
\end{proof}


\subsection{Proof of Corollary \ref{cor:conditional covariance}}
\label{SM:proof4}

\begin{proof}
Using the conditional mixture representation in \eqref{eq:cond dens} and the law of total covariance,
\[
\begin{aligned}
\Cov\left(\bX\mid j\right)
&=
\sum_{k=1}^{c}
\pi_{k\mid j}
\left\{
\bSigma_k
+
\left[
\mathrm{E}\left(\bX\mid j,k\right)
-
\mathrm{E}\left(\bX\mid j\right)
\right]
\left[
\mathrm{E}\left(\bX\mid j,k\right)
-
\mathrm{E}\left(\bX\mid j\right)
\right]^\top
\right\}.
\end{aligned}
\]
Since
$
\mathrm{E}\left(\bX\mid j,k\right)=\bmu_j
$
for every $k$, and, by Corollary~\ref{cor:conditional mean},
$
\mathrm{E}\left(\bX\mid j\right)=\bmu_j
$, the between-component contribution vanishes. 
Therefore,
\[
\Cov\left(\bX\mid j\right)
=
\sum_{k=1}^{c}
\pi_{k\mid j}\bSigma_k,
\]
which proves the result.
\end{proof}


\subsection{Proof of Proposition \ref{prop:multivariate kurtosis}}
\label{SM:proof5}

\begin{proof}
For each pair $(j,k)$, $j=1,\ldots,r$ and $k=1,\ldots,c$, let
\[
\bB_{jk}
=
\bV_j^{-1/2}\bSigma_k\bV_j^{-1/2}.
\]
By \eqref{eq:conditional covariance cluster}, we have
\begin{equation}
\sum_{k=1}^{c}\pi_{k\mid j}\bB_{jk}
=
\bI_p.
\label{eq:weighted_Bjk}
\end{equation}
Conditional on $(j,k)$, we have
\[
\bV_j^{-1/2}(\bX-\bmu_j)\mid j,k
\sim
\mathcal{N}_p(\bzero,\bB_{jk}).
\]
For each $j=1,\ldots,r$, define the quadratic form 
$$
Y_j
=
\left\{
\bV_j^{-1/2}(\bX-\bmu_j)
\right\}^{\top}
\left\{
\bV_j^{-1/2}(\bX-\bmu_j)
\right\}.
$$
Therefore, using the second-moment formula for quadratic forms \citep[Lemma~2.3, p.~203]{magnus1978}, conditional on $(j,k)$ we have
\[
\E\left(Y_j^2\mid j,k\right)
=
\{\tr(\bB_{jk})\}^{2}
+
2\tr(\bB_{jk}^{2}).
\]
The corresponding first moment is
\[
\E\left(Y_j\mid j,k\right)
=
\tr(\bB_{jk}).
\]
By the law of iterated expectations and by the properties of the trace operator,
\[
\begin{aligned}
\E\left(Y_j^2\mid j\right)=\Kurt\left(\bX\mid j\right)
&=
\sum_{k=1}^{c}\pi_{k\mid j}
\E\left(Y_j^2\mid j,k\right)\\
&=
\sum_{k=1}^{c}\pi_{k\mid j}
\left[
\{\tr(\bB_{jk})\}^{2}
+
2\tr(\bB_{jk}^{2})
\right]\\
&=\sum_{k=1}^{c}
\pi_{k\mid j}
\left[
2\tr\left\{
\left(\bV_j^{-1}\bSigma_k\right)^2
\right\}
+
\left\{
\tr\left(\bV_j^{-1}\bSigma_k\right)
\right\}^{2}
\right],
\end{aligned}
\]
which gives \eqref{eq:multivariate kurtosis mixture}.
\end{proof}


\subsection{Proof of Corollary \ref{cor:multivariate kurtosis lower bound}}
\label{SM:proof6}

\begin{proof}
By \eqref{eq:weighted_Bjk}, 
\begin{equation}
\E\left(Y_j\mid j\right)
=
\sum_{k=1}^{c}\pi_{k\mid j}\tr(\bB_{jk})
=
\tr\left(
\sum_{k=1}^{c}\pi_{k\mid j}\bB_{jk}
\right)=
\tr(\bI_p)
=
p.
\label{eq:cond exp}
\end{equation}
So, we can write the multivariate Gaussian kurtosis as 
\begin{equation}\label{eq:gauss_kurt}
p(p+2)=p^2+2p
=
\left\{
\sum_{k=1}^{c}\pi_{k\mid j}\tr(\bB_{jk})
\right\}^{2}
+
2\sum_{k=1}^{c}\pi_{k\mid j}\tr(\bB_{jk}).
\end{equation}
Therefore, using \eqref{eq:multivariate kurtosis mixture} and \eqref{eq:gauss_kurt},
\begin{equation}
\begin{aligned}
\Kurt(\bX\mid j)-p(p+2)
=&
\sum_{k=1}^{c}\pi_{k\mid j}
\left[
\{\tr(\bB_{jk})\}^{2}
+
2\tr(\bB_{jk}^{2})
-
p^2-2p
\right]\\
={}&
\left[
\sum_{k=1}^{c}\pi_{k\mid j}
\{\tr(\bB_{jk})\}^{2}
-p^2
\right]
+
2\left[
\sum_{k=1}^{c}\pi_{k\mid j}
\tr(\bB_{jk}^{2})
-p
\right].
\end{aligned}
\label{eq:cond kurt diff}
\end{equation}
Using $\sum_{k=1}^{c}\pi_{k\mid j}=1$ and \eqref{eq:cond exp}, the two
bracketed terms on the right-hand side of the second line of
\eqref{eq:cond kurt diff} can be rewritten as
\[
\sum_{k=1}^{c}\pi_{k\mid j}
\{\tr(\bB_{jk})\}^{2}-p^{2}
=
\sum_{k=1}^{c}\pi_{k\mid j}
\left\{\tr(\bB_{jk}-\bI_p)\right\}^{2}
\]
and
\[
2\left[
\sum_{k=1}^{c}\pi_{k\mid j}\tr(\bB_{jk}^{2})-p
\right]
=
2\sum_{k=1}^{c}\pi_{k\mid j}
\tr\left\{(\bB_{jk}-\bI_p)^2\right\}.
\]
The first expression is a weighted sum of squared scalar quantities. Moreover,
since $\bB_{jk}$ is symmetric,
\[
\tr\left\{(\bB_{jk}-\bI_p)^2\right\}
=
\|\bB_{jk}-\bI_p\|_{\mathrm{F}}^{2}\geq 0,
\]
where $\|\cdot\|_{\mathrm{F}}^{2}$ denotes the squared Frobenius norm.
Hence, both expressions are non-negative.
Combining these identities with \eqref{eq:cond kurt diff} gives
\begin{equation}
\Kurt\left(\bX\mid j\right)-p(p+2)
=\sum_{k=1}^{c}\pi_{k\mid j}
\left\{\tr(\bB_{jk}-\bI_p)\right\}^{2}
+2\sum_{k=1}^{c}\pi_{k\mid j}
\tr\left\{(\bB_{jk}-\bI_p)^2\right\}.
\label{eq:excess kurtosis}
\end{equation}
Given that both the summations in \eqref{eq:excess kurtosis} are non-negative, this proves \eqref{eq:multivariate kurtosis lower bound}.

Because all joint weights are strictly positive by \eqref{eq:positive weights}, all conditional weights $\pi_{k\mid j}$ in \eqref{eq:conditional dependence prior} are strictly positive. 
Consequently, the quantity in \eqref{eq:excess kurtosis} can equal zero only if $\bB_{jk}=\bI_p$ for every
$k$. 
This is equivalent to $\bSigma_k=\bV_j$ for every $k$. 
Under the standing assumption that the covariance prototypes are pairwise distinct, this can occur if and only if $c=1$.
\end{proof}


\subsection{Proof of Corollary \ref{cor:multivariate kurtosis separability}}
\label{SM:proof7}

\begin{proof}
Under separability, $\pi_{k\mid j}=\pi_{\bullet k}$ for every
$j=1,\ldots,r$. Moreover, by \eqref{eq:conditional covariance separable},
\[
\bV_j
=
\sum_{k=1}^{c}\pi_{\bullet k}\bSigma_k
=:\bV,
\qquad j=1,\ldots,r.
\]
Substituting these expressions into
\eqref{eq:multivariate kurtosis mixture} gives
\[
\Kurt\left(\bX\mid j\right)
=
\sum_{k=1}^{c}
\pi_{\bullet k}
\left[
2\tr\left\{
\left(\bV^{-1}\bSigma_k\right)^2
\right\}
+
\left\{
\tr\left(\bV^{-1}\bSigma_k\right)
\right\}^{2}
\right],
\]
whose right-hand side does not depend on $j$. 
Therefore, 
$
\Kurt\left(\bX\mid 1\right)
=
\cdots
=
\Kurt\left(\bX\mid r\right)
$.
\end{proof}


\subsection{Proof of Proposition \ref{prop:identifiability unconstrained}}
\label{SM:proof8}

\begin{proof}
Suppose that two parameterizations,
\[
\btheta
=
\left\{
\pi_{jk},\bmu_j,\bSigma_k:
j=1,\ldots,r,\;
k=1,\ldots,c
\right\}
\]
and
\[
\widetilde{\btheta}
=
\left\{
\widetilde{\pi}_{hl},
\widetilde{\bmu}_h,\widetilde{\bSigma}_l:
h=1,\ldots,\widetilde r,\;
l=1,\ldots,\widetilde c
\right\},
\]
belonging to the parameter space defined above, generate the same density.

By the standing positivity and distinctness conditions, both parameterizations are finite mixtures of positive-weight, pairwise distinct multivariate Gaussian distributions. 
Identifiability of finite Gaussian mixtures therefore implies that the two representations contain the same unordered collection of Gaussian components, including their mixing probabilities, mean vectors, and covariance matrices. 
In particular,
\[
rc=\widetilde r\,\widetilde c.
\]

The first representation contains exactly $r$ distinct mean vectors, whereas the second contains exactly $\widetilde r$ distinct mean vectors. 
Since the two collections of Gaussian components coincide, these numbers must be equal.
Hence,
\[
\widetilde r=r,
\]
and there exists a permutation $\rho$ of $\{1,\ldots,r\}$ such that
\[
\widetilde{\bmu}_{\rho(j)}=\bmu_j,
\quad
j=1,\ldots,r.
\]

The same argument applied to the covariance matrices gives
\[
\widetilde c=c,
\]
and there exists a permutation $\gamma$ of $\{1,\ldots,c\}$ such that
\[
\widetilde{\bSigma}_{\gamma(k)}=\bSigma_k,
\qquad
k=1,\ldots,c.
\]

Consider now the Gaussian component indexed by $(j,k)$ in the first parameterization. 
Under the correspondence established by Gaussian-mixture identifiability, it must coincide with a term indexed by some pair $(h,l)$ in the second parameterization. 
Since the location prototypes are pairwise distinct and
\[
\widetilde{\bmu}_h=\bmu_j,
\]
we must have $h=\rho(j)$. 
Similarly, since the covariance prototypes are
pairwise distinct and
\[
\widetilde{\bSigma}_l=\bSigma_k,
\]
we must have $l=\gamma(k)$. 
Therefore,
\[
\widetilde{\pi}_{\rho(j)\gamma(k)}
=
\pi_{jk},
\qquad
j=1,\ldots,r,\quad k=1,\ldots,c.
\]
Thus, the two parameterizations can differ only through an independent permutation of the location-prototype labels and a permutation of the covariance-prototype labels.
\end{proof}


\subsection{Proof of Corollary \ref{cor:identifiability constrained}}
\label{SM:proof9}

\begin{proof}
Since the model under separability is a submodel of the unconstrained model, Proposition~\ref{prop:identifiability unconstrained} identifies the location prototypes, the covariance prototypes, and the joint probability matrix $\bPi$, up to independent permutations of the corresponding labels.
It remains to show that the marginal probability vectors are uniquely determined by $\bPi$.

It remains to recover the marginal probability vectors from $\bPi$. 
Since $\bPi=\bpi_{\mathrm{R}}\bpi_{\mathrm{C}}^\top$, with $\bpi_{\mathrm{R}}$ and $\bpi_{\mathrm{C}}$ probability vectors, its
margins satisfy
\[
\bpi_{\mathrm{R}}=\bPi\bone_c
\quad\text{and}\quad
\bpi_{\mathrm{C}}=\bPi^\top\bone_r,
\]
where $\bone_r$ and $\bone_c$ denote vectors of ones of dimensions $r$ and
$c$, respectively. 
Hence, both marginal probability vectors are uniquely determined by $\bPi$, up to the same row and column permutations already
identified in Proposition~\ref{prop:identifiability unconstrained}.
\end{proof}


\renewcommand{\thesection}{B}
\renewcommand{\theequation}{B\arabic{equation}}
\renewcommand{\thetable}{B\arabic{table}}
\renewcommand{\thefigure}{B\arabic{figure}}

\section{Additional features of the proposed model}
\label{SM:Additional features of the proposed model}

\subsection{Parsimony through combinatorial parameter sharing}
\label{subsec:Parsimony}

Given the way the proposed framework has been introduced, it is useful to assess its parameter parsimony relative to two Gaussian mixture benchmarks. 
The first benchmark is an unrestricted Gaussian mixture with $rc$ components, which has the same number of Gaussian terms as the proposed framework. 
This comparison evaluates the savings obtained through the sharing of mean and covariance prototypes and is discussed in Section~\ref{subsubsec:Parsimony rc}.
The second benchmark is an unrestricted Gaussian mixture with $r$ components, which has the same number of location clusters as the proposed framework. 
This comparison is more nuanced: when $c>1$, the proposed model allows richer within-cluster distributions. 
We address this comparison in Section~\ref{subsubsec:Parsimony r}.

We quantify the parameter saving of either the unconstrained model or the model under separability relative to the corresponding benchmark by
\[
\mathrm{\%\_Saving}
=
100\,
\frac{d_{\mathrm{benchmark}}-d_{\mathrm{proposed}}}
{d_{\mathrm{benchmark}}},
\]
where $d_{\mathrm{benchmark}}$ and $d_{\mathrm{proposed}}$ denote the numbers
of free parameters in the benchmark and proposed models, respectively.
Positive values of \%\_Saving indicate that the proposed model is more
parsimonious, whereas negative values indicate that the benchmark model uses
fewer parameters.

For compactness, let U and S denote, respectively, the unconstrained formulation and the formulation under separability for our model. 
Their numbers of free parameters are
\[
d_{\mathrm{U}}
=
(rc-1)+r\,p+c\,\frac{p(p+1)}{2}
\quad \text{and} \quad
d_{\mathrm{S}}
=
r+c-2+r\,p+c\,\frac{p(p+1)}{2}.
\]

\subsubsection{Comparison with an unrestricted $rc$-component Gaussian mixture}
\label{subsubsec:Parsimony rc}

Let $rc$-GM denote an unrestricted Gaussian mixture with $rc$ components.
Its number of free parameters is
\[
d_{rc\text{-GM}}
=
(rc-1)+rc\,p+rc\,\frac{p(p+1)}{2}.
\]
The corresponding reductions relative to the U and S formulations are,
respectively,
\begin{equation}
d_{rc\text{-GM}}-d_{\mathrm{U}}
=
r(c-1)p
+
c(r-1)\frac{p(p+1)}{2},
\label{eq:rcGM unconstrained saving}
\end{equation}
and
\begin{align}
d_{rc\text{-GM}}-d_{\mathrm{S}}
&=
r(c-1)p
+
c(r-1)\frac{p(p+1)}{2}
+
(r-1)(c-1)\nonumber\\
&= d_{rc\text{-GM}}-d_{\mathrm{U}} + (r-1)(c-1).
\label{eq:rcGM separable saving}
\end{align}
The first term on the right-hand side of \eqref{eq:rcGM unconstrained saving} represents the parameter saving obtained by sharing the mean vectors, whereas the second represents the saving obtained by sharing the covariance matrices.
Accordingly, when $r>1$, the savings generally increase with $p$, because the number of covariance parameters grows quadratically with the dimension.
The boundary case $r=1$ is different: only the mean vectors are shared, so the relative saving may decrease as $p$ increases because covariance parameters dominate both models.
Under separability, the additional term $(r-1)(c-1)$ on the right-hand side of \eqref{eq:rcGM separable saving} reflects the saving obtained by factorizing the joint mixing probabilities.

\begin{figure}[!ht]
\centering

\begin{subfigure}[t]{0.31\textwidth}
\centering
\includegraphics[width=\linewidth]{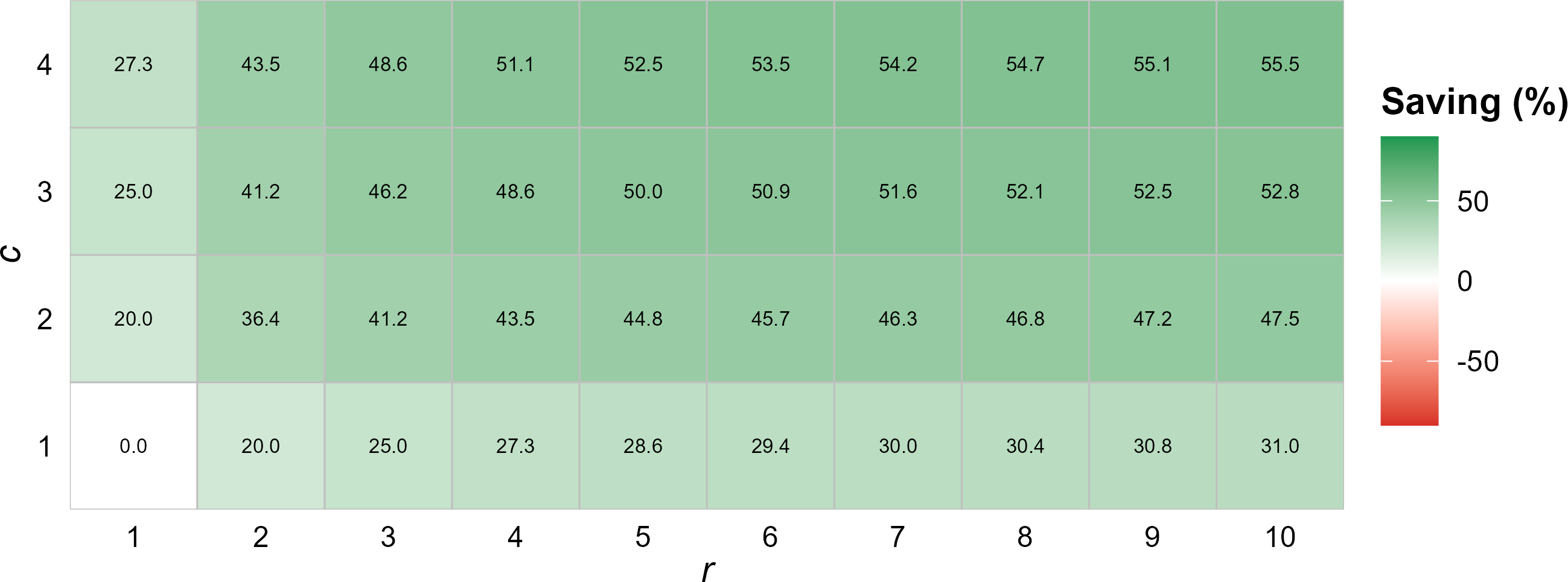}
\caption{$p=1$}
\end{subfigure}
\hfill
\begin{subfigure}[t]{0.31\textwidth}
\centering
\includegraphics[width=\linewidth]{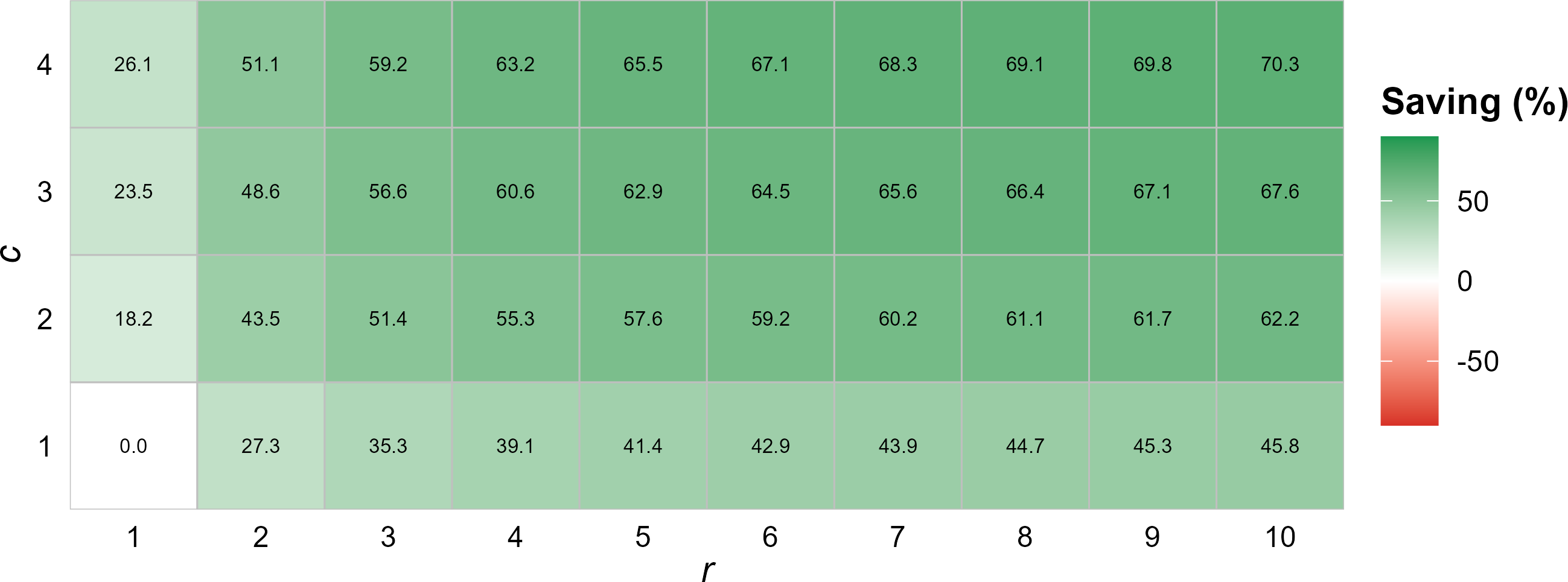}
\caption{$p=2$}
\end{subfigure}
\hfill
\begin{subfigure}[t]{0.31\textwidth}
\centering
\includegraphics[width=\linewidth]{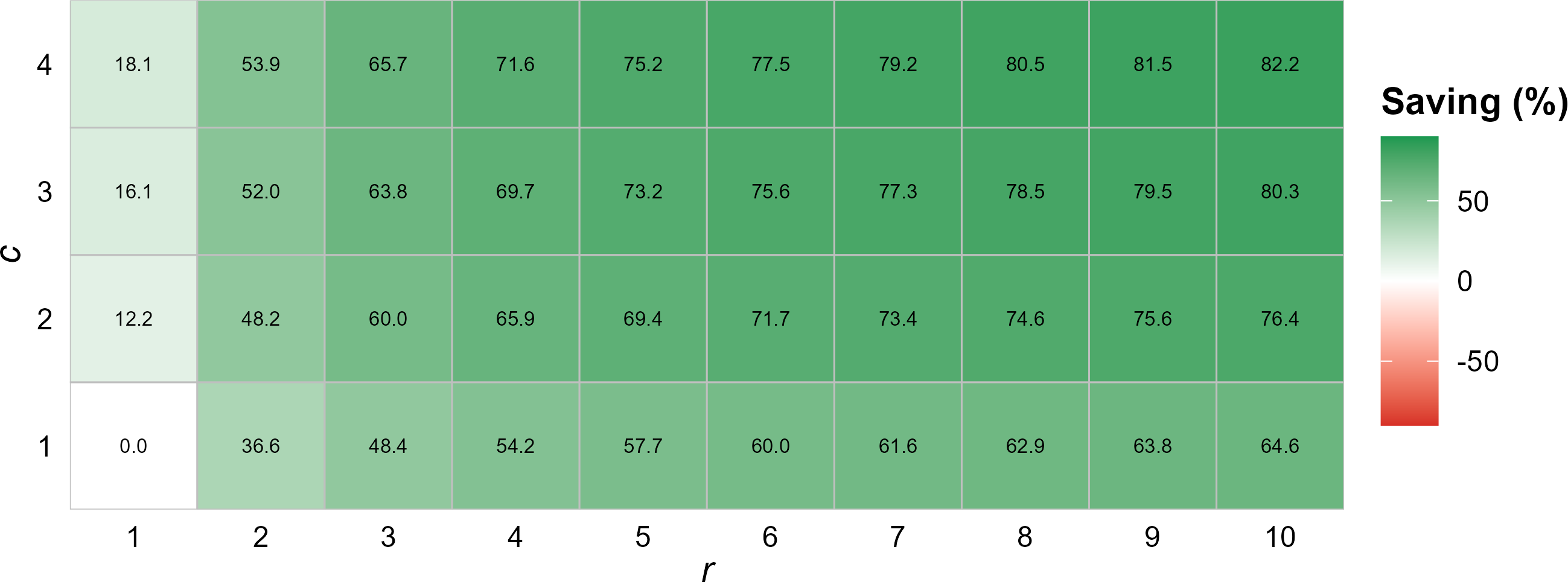}
\caption{$p=5$}
\end{subfigure}

\medskip

\begin{subfigure}[t]{0.31\textwidth}
\centering
\includegraphics[width=\linewidth]{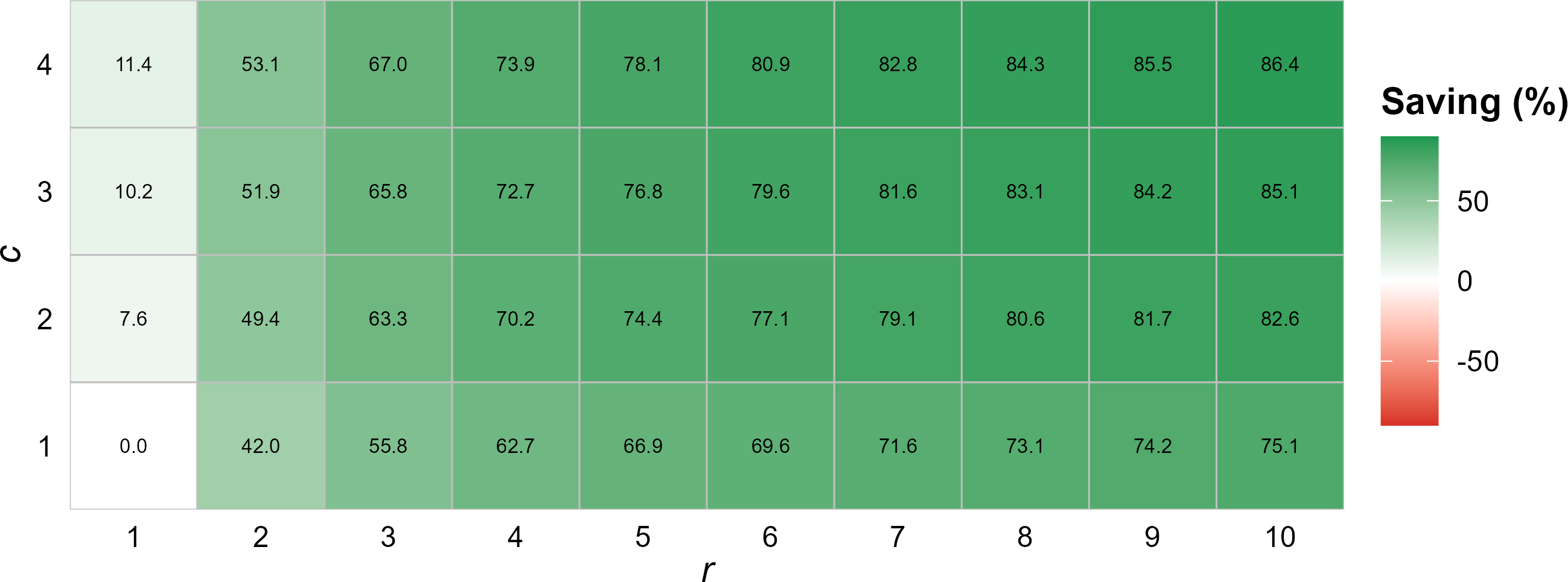}
\caption{$p=10$}
\end{subfigure}
\hfill
\begin{subfigure}[t]{0.31\textwidth}
\centering
\includegraphics[width=\linewidth]{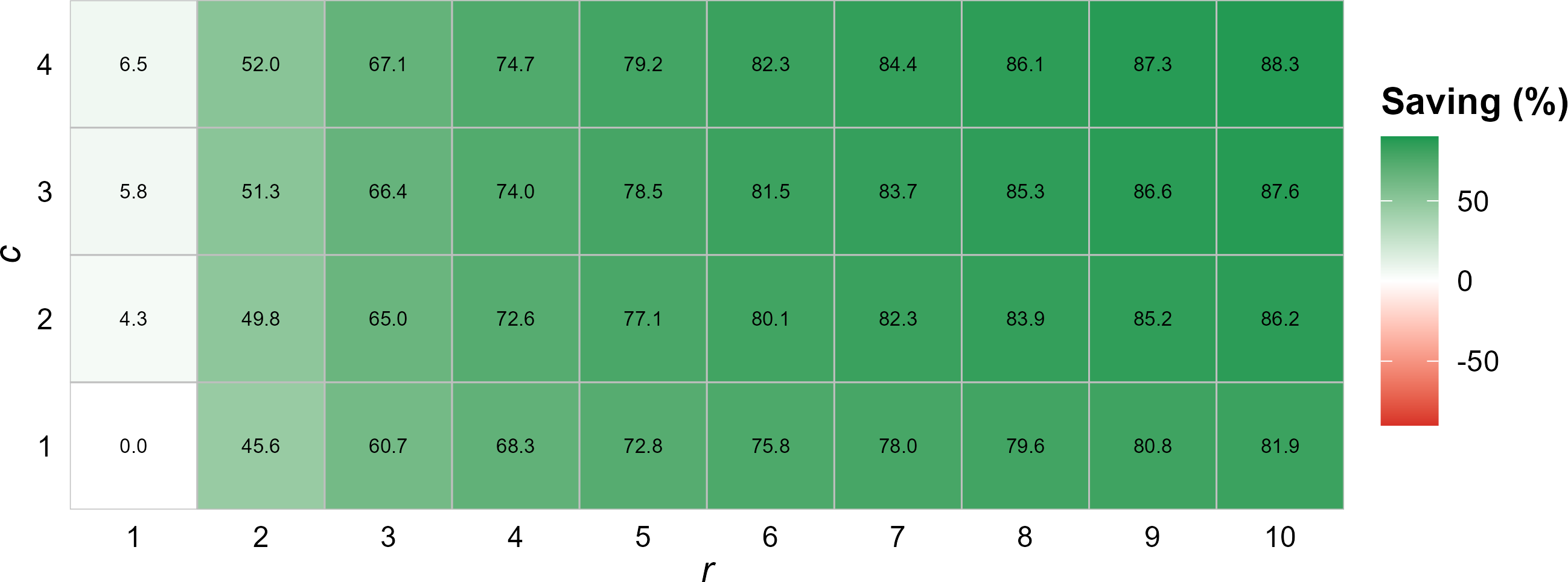}
\caption{$p=20$}
\end{subfigure}
\hfill
\begin{subfigure}[t]{0.31\textwidth}
\centering
\includegraphics[width=\linewidth]{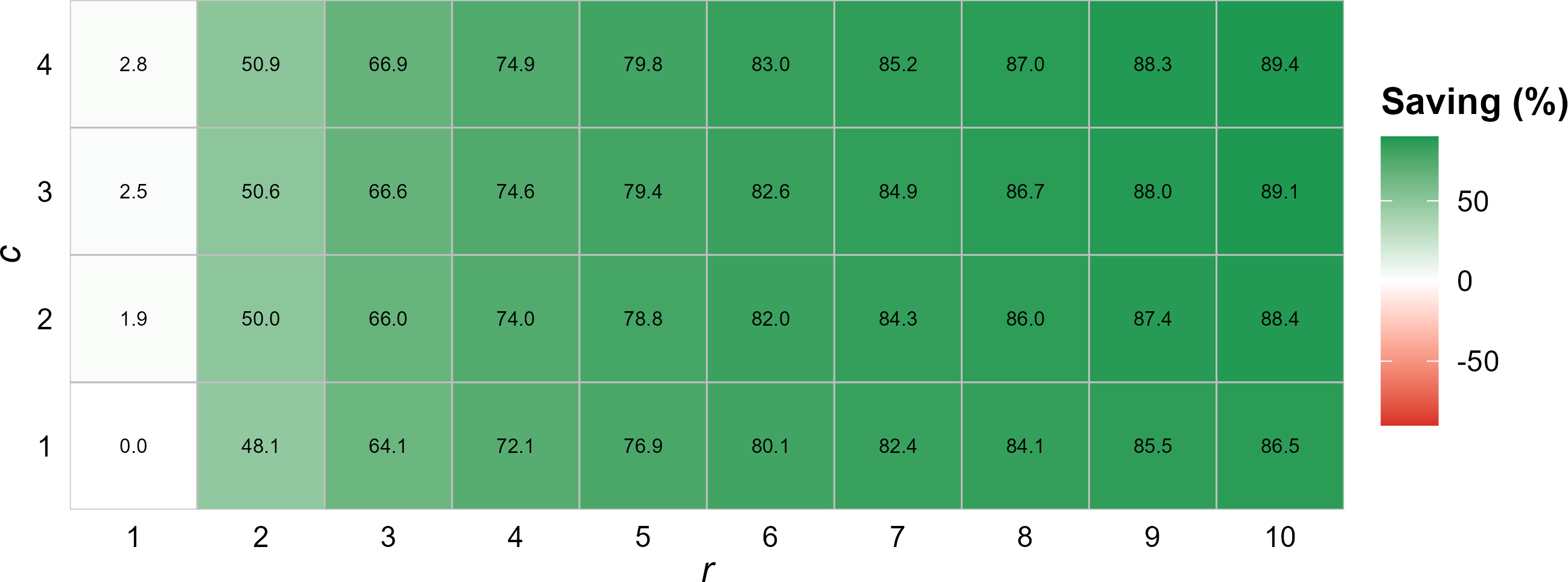}
\caption{$p=50$}
\end{subfigure}

\caption{Percentage parameter savings (\%\_Saving) of the U formulation
relative to an unrestricted Gaussian mixture with $rc$ components.
Panels correspond to $p\in\{1,2,5,10,20,50\}$, with $r=1,\ldots,10$ on the
horizontal axis and $c=1,\ldots,4$ on the vertical axis.}
\label{fig:parsimony_rc_unconstrained}
\end{figure}

\begin{figure}[!ht]
\centering

\begin{subfigure}[t]{0.31\textwidth}
\centering
\includegraphics[width=\linewidth]{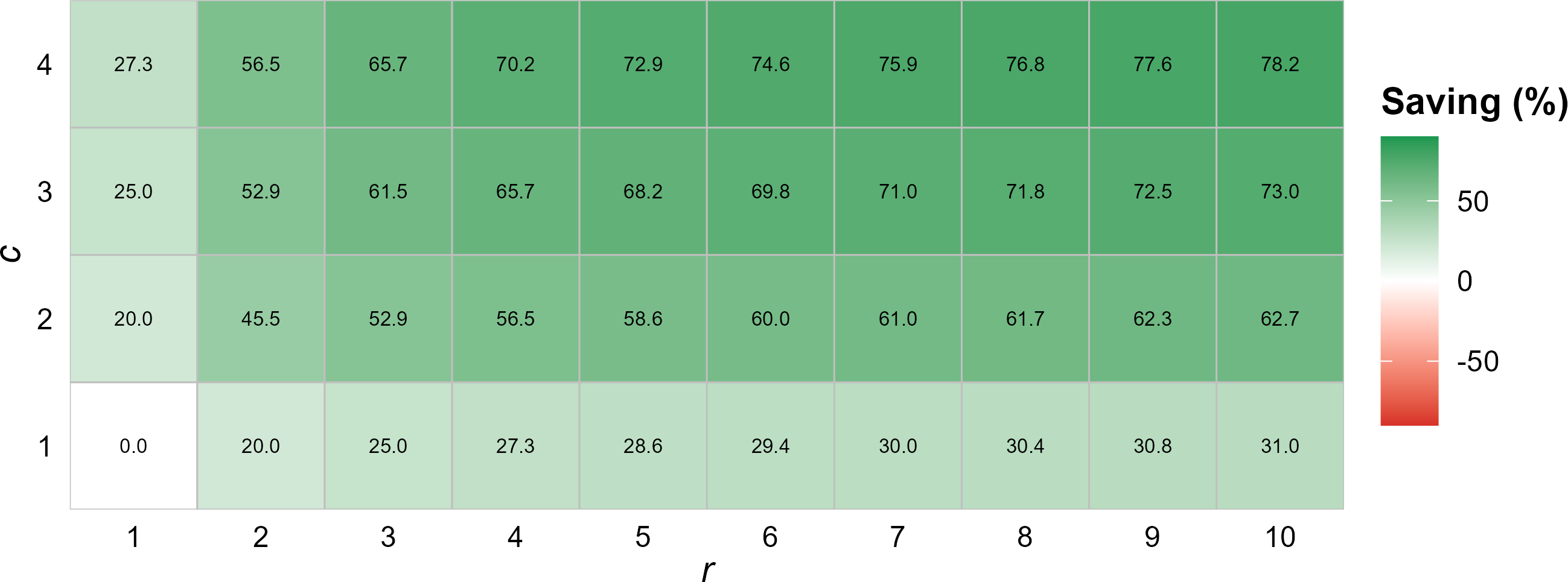}
\caption{$p=1$}
\end{subfigure}
\hfill
\begin{subfigure}[t]{0.31\textwidth}
\centering
\includegraphics[width=\linewidth]{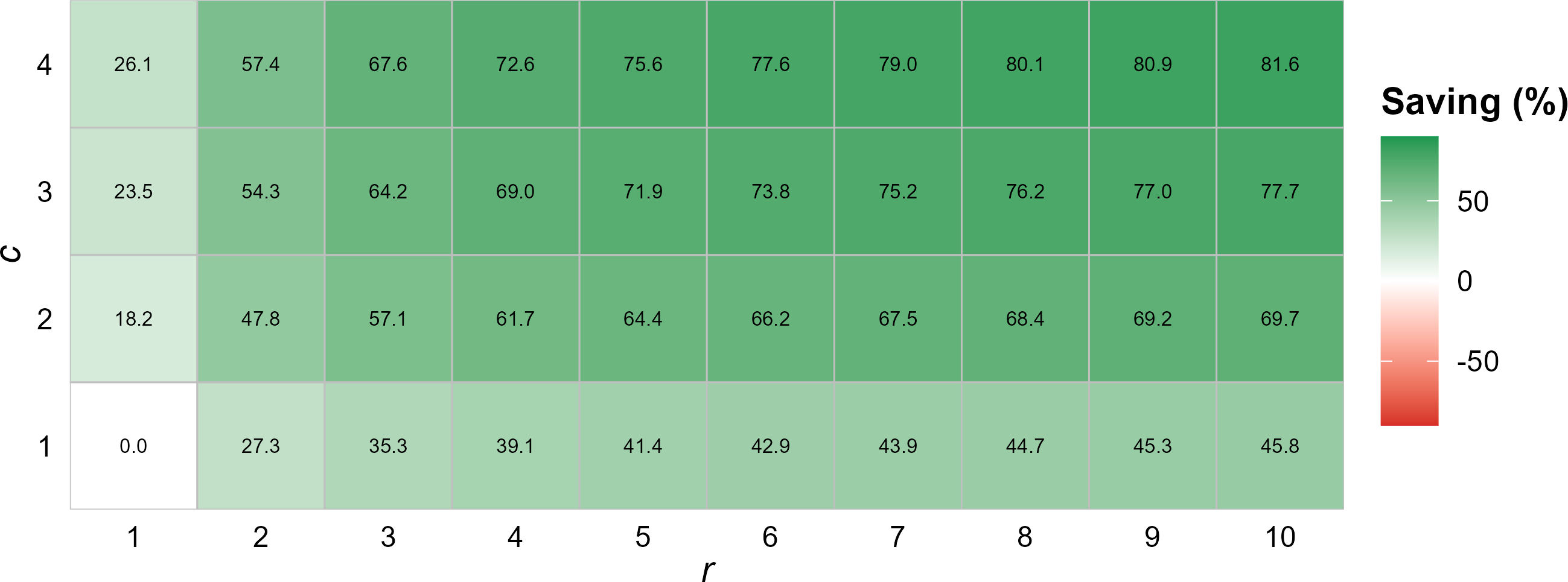}
\caption{$p=2$}
\end{subfigure}
\hfill
\begin{subfigure}[t]{0.31\textwidth}
\centering
\includegraphics[width=\linewidth]{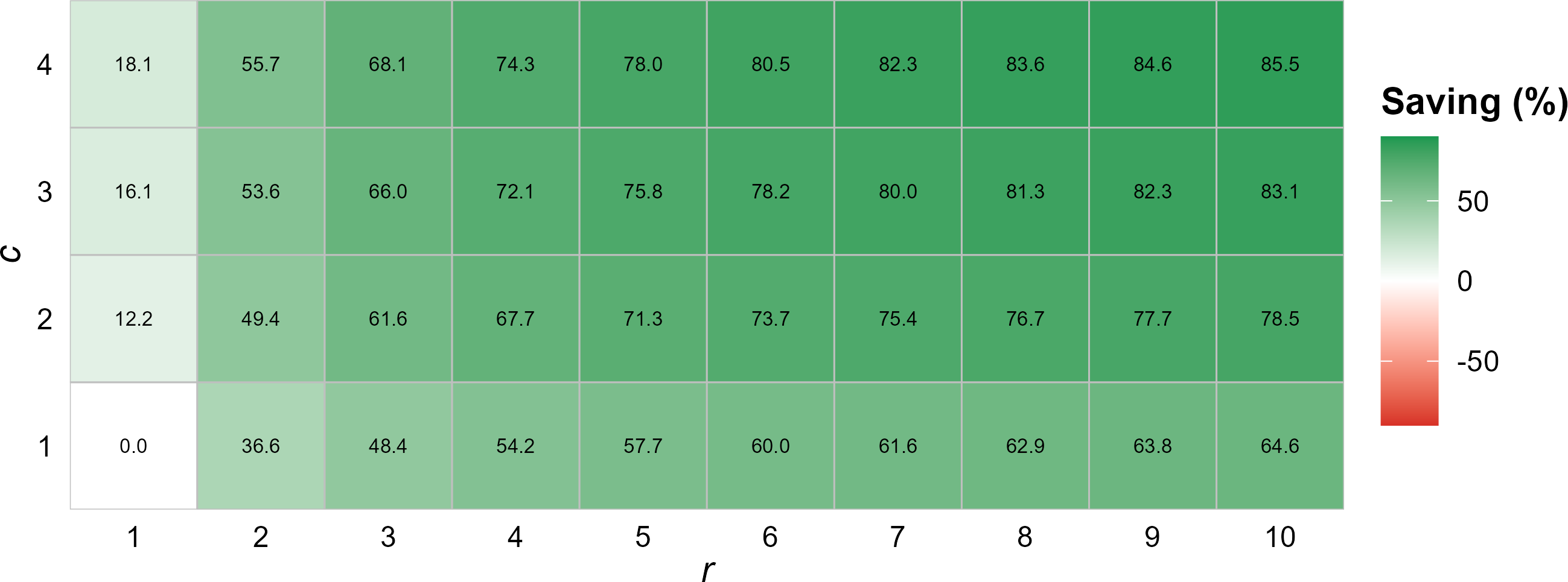}
\caption{$p=5$}
\end{subfigure}

\medskip

\begin{subfigure}[t]{0.31\textwidth}
\centering
\includegraphics[width=\linewidth]{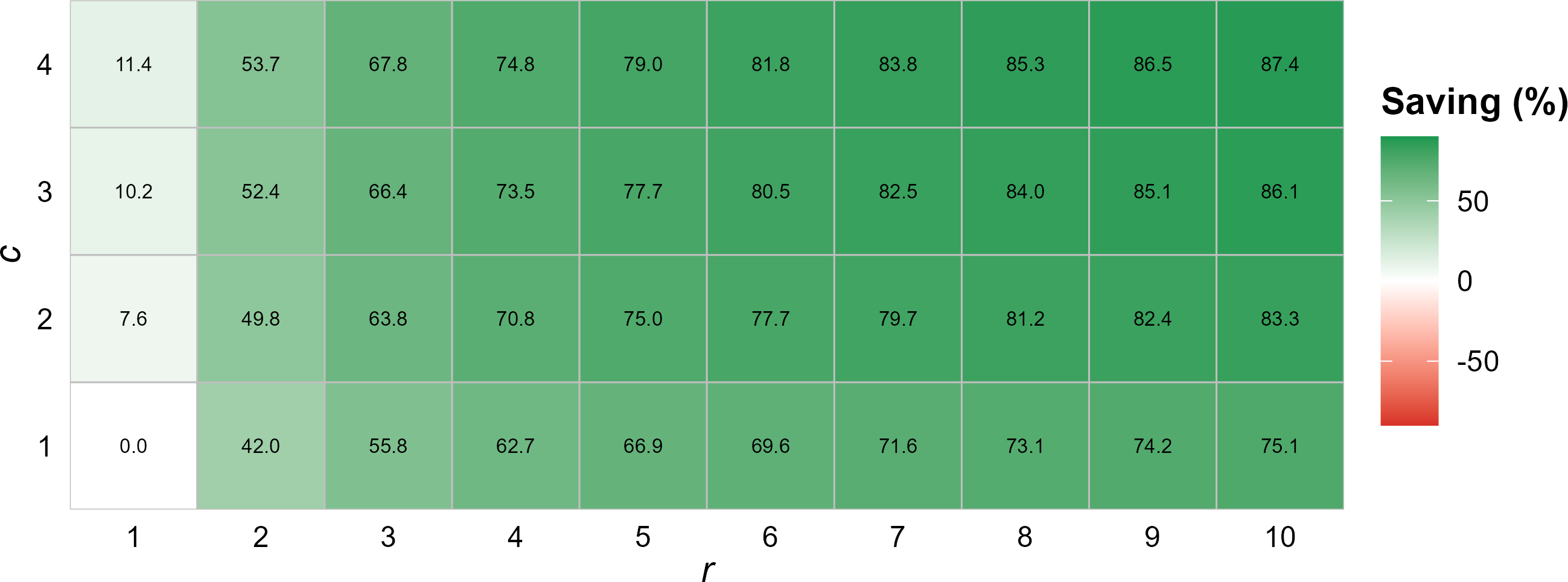}
\caption{$p=10$}
\end{subfigure}
\hfill
\begin{subfigure}[t]{0.31\textwidth}
\centering
\includegraphics[width=\linewidth]{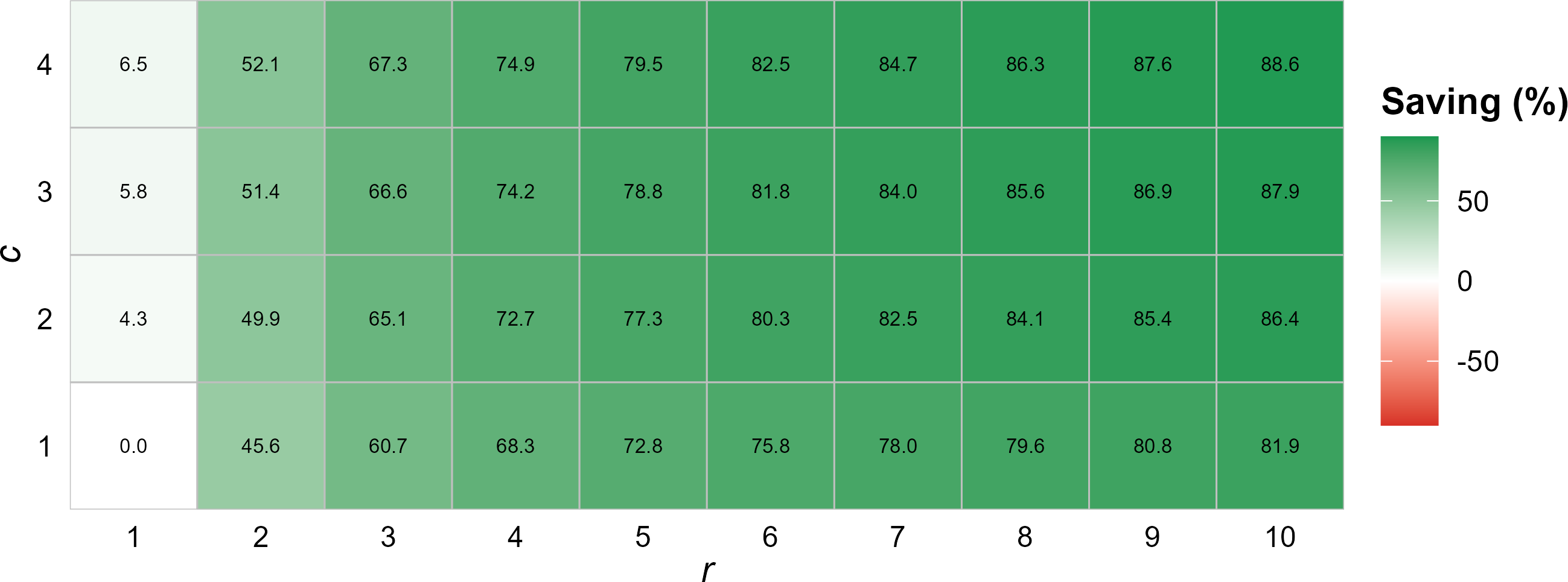}
\caption{$p=20$}
\end{subfigure}
\hfill
\begin{subfigure}[t]{0.31\textwidth}
\centering
\includegraphics[width=\linewidth]{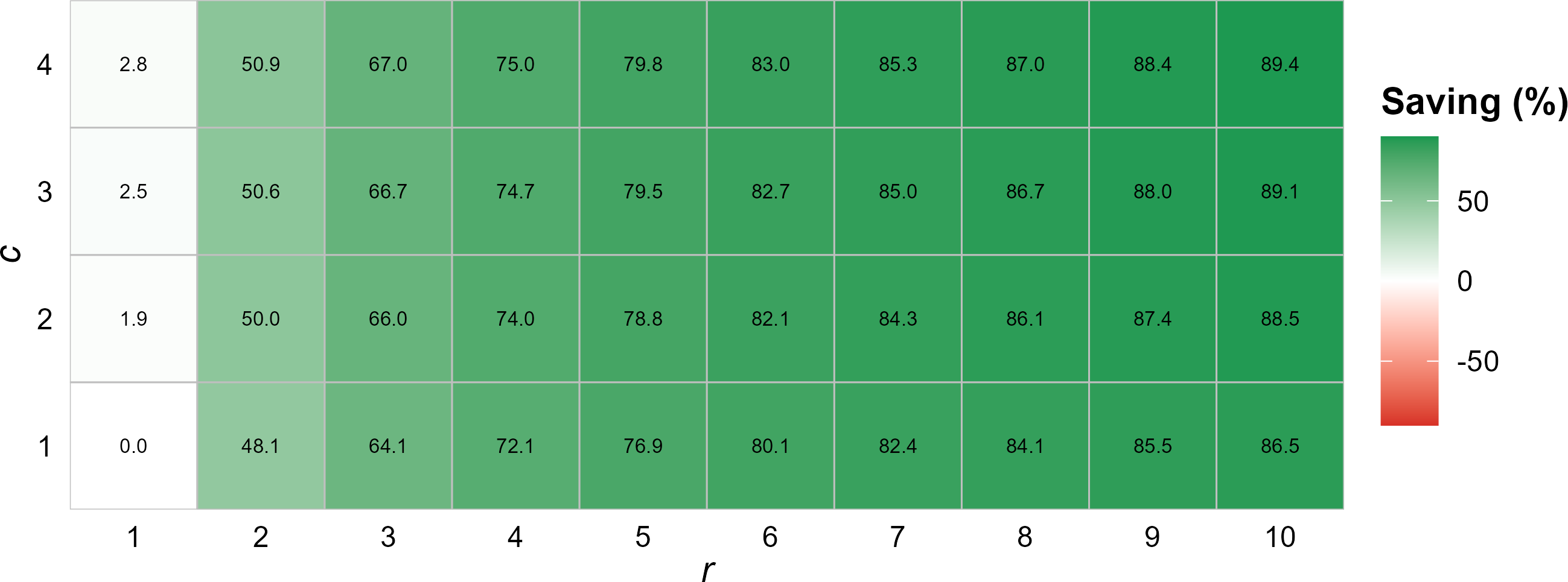}
\caption{$p=50$}
\end{subfigure}

\caption{Percentage parameter savings (\%\_Saving) of the S formulation
relative to an unrestricted Gaussian mixture with $rc$ components.
Panels correspond to $p\in\{1,2,5,10,20,50\}$, with $r=1,\ldots,10$ on the
horizontal axis and $c=1,\ldots,4$ on the vertical axis.}
\label{fig:parsimony_rc_separable}
\end{figure}

The percentage savings relative to $rc$-GM are displayed in
\figurename~\ref{fig:parsimony_rc_unconstrained} for the U formulation and in
\figurename~\ref{fig:parsimony_rc_separable} for the S formulation.
We consider $p\in\{1,2,5,10,20,50\}$ to cover low- and high-dimensional
settings.
For $r$ and $c$, we consider the grid
$r\in\{1,\ldots,10\}$ and $c\in\{1,\ldots,4\}$.
The asymmetric ranges are motivated by the fact that a relatively small
number of covariance prototypes can already provide substantial flexibility
in the within-cluster distribution, as discussed in
Section~\ref{subsec:Flexible within-cluster distributions}.
Accordingly, this choice reflects the intended use of the model, in which a
parsimonious covariance dictionary is shared across a potentially larger
collection of location prototypes.
Each heatmap corresponds to a fixed value of $p$, with $r$ on the horizontal
axis and $c$ on the vertical axis.
All heatmaps use the same colour scale for \%\_Saving.
As before, green indicates positive parameter savings, red indicates negative savings, and white indicates equal parameter counts.

The two figures show that all savings are nonnegative, as also follows directly from \eqref{eq:rcGM unconstrained saving} and \eqref{eq:rcGM separable saving}.
The white cell at $(r,c)=(1,1)$ corresponds to the absence of parameter sharing, since both the proposed models and the benchmark $rc$-GM reduce to a one-component Gaussian model.
Away from this corner, the savings arise from reusing location prototypes, covariance prototypes, or both across the $rc$ Gaussian terms.

The heatmaps in \figurename~\ref{fig:parsimony_rc_separable} for the formulation under separability exhibit the same general pattern, but with larger savings whenever $r>1$ and $c>1$.
Indeed, separability contributes the additional reduction $(r-1)(c-1)$ by replacing the $rc-1$ unrestricted joint probabilities with
the $r-1$ and $c-1$ marginal probabilities.
This additional gain is most visible in lower-dimensional settings, whereas
for large $p$ it becomes relatively small compared with the covariance
parameter savings.

\subsubsection{Comparison with a conventional $r$-component Gaussian mixture}
\label{subsubsec:Parsimony r}

The comparison with a conventional Gaussian mixture containing $r$ components
is different, since this benchmark has the same number of location clusters,
but not the same number of Gaussian terms, as the proposed framework.
Let $r$-GM denote a conventional Gaussian mixture with $r$ components.
Its number of free parameters is
\[
d_{r\text{-GM}}
=
(r-1)+r\,p+r\,\frac{p(p+1)}{2}.
\]
The corresponding reductions relative to the U and S formulations are,
respectively,
\begin{equation*}
d_{r\text{-GM}}-d_{\mathrm{U}}
=
(r-c)\frac{p(p+1)}{2}
-r(c-1)
\end{equation*}
and
\begin{equation*}
d_{r\text{-GM}}-d_{\mathrm{S}}
=
(r-c)\frac{p(p+1)}{2}
-(c-1).
\end{equation*}
In both expressions, the first term represents the net saving associated with using $c$ rather than $r$ covariance matrices, whereas the second term represents the additional mixing-probability parameters required by the proposed framework.
Accordingly, the U formulation is more parsimonious than $r$-GM if and only if
\[
(r-c)\frac{p(p+1)}{2}>r(c-1),
\]
whereas the formulation under separability is more parsimonious if and only if
\[
(r-c)\frac{p(p+1)}{2}>c-1.
\]
Thus, unlike the comparison with $rc$-GM, the proposed formulations are not
necessarily more parsimonious than the benchmark for every configuration of
$(p,r,c)$.

\begin{figure}[!ht]
\centering

\begin{subfigure}[t]{0.48\textwidth}
\centering
\includegraphics[width=\linewidth]{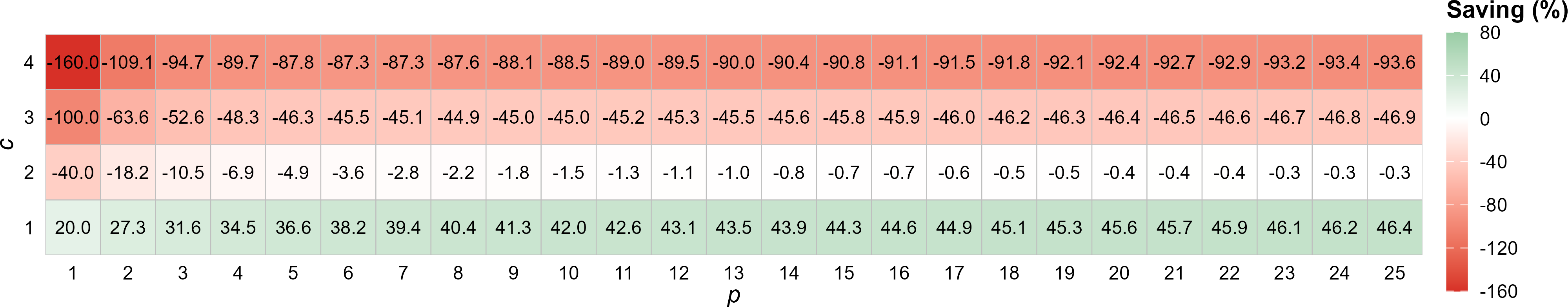}
\caption{$r=2$}
\end{subfigure}
\hfill
\begin{subfigure}[t]{0.48\textwidth}
\centering
\includegraphics[width=\linewidth]{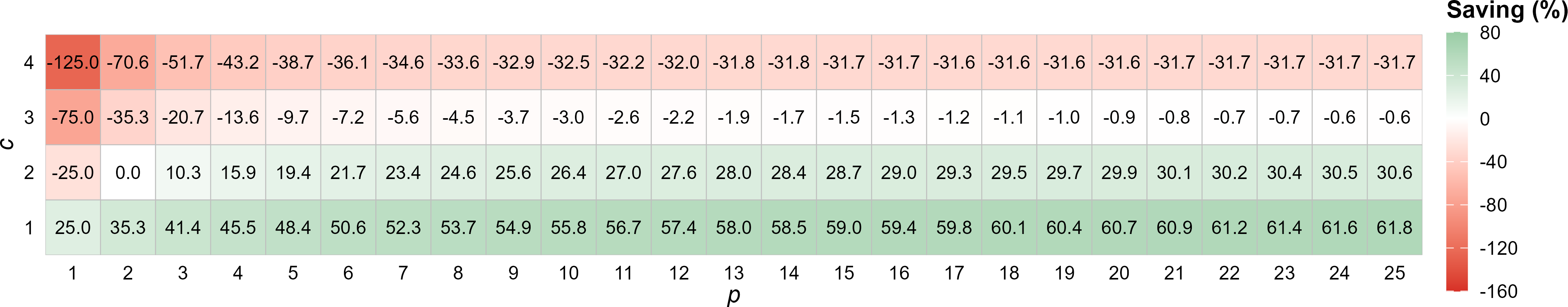}
\caption{$r=3$}
\end{subfigure}

\medskip

\begin{subfigure}[t]{0.48\textwidth}
\centering
\includegraphics[width=\linewidth]{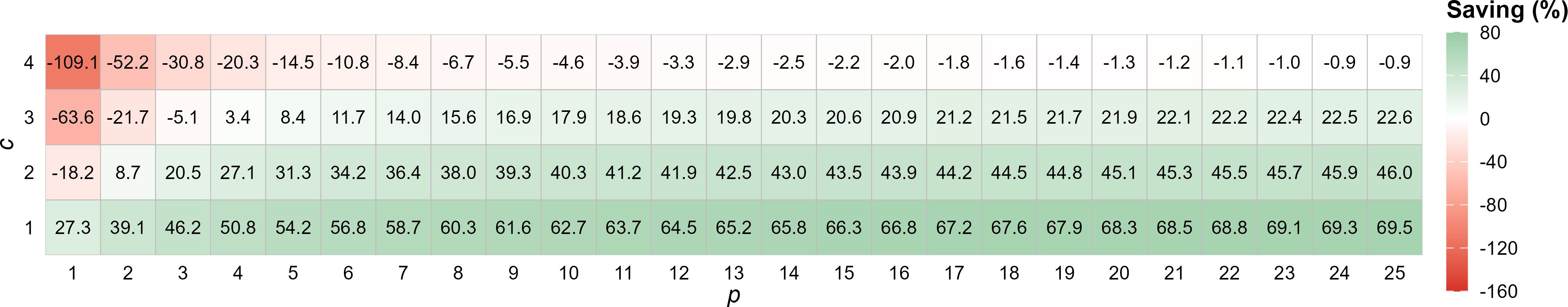}
\caption{$r=4$}
\end{subfigure}
\hfill
\begin{subfigure}[t]{0.48\textwidth}
\centering
\includegraphics[width=\linewidth]{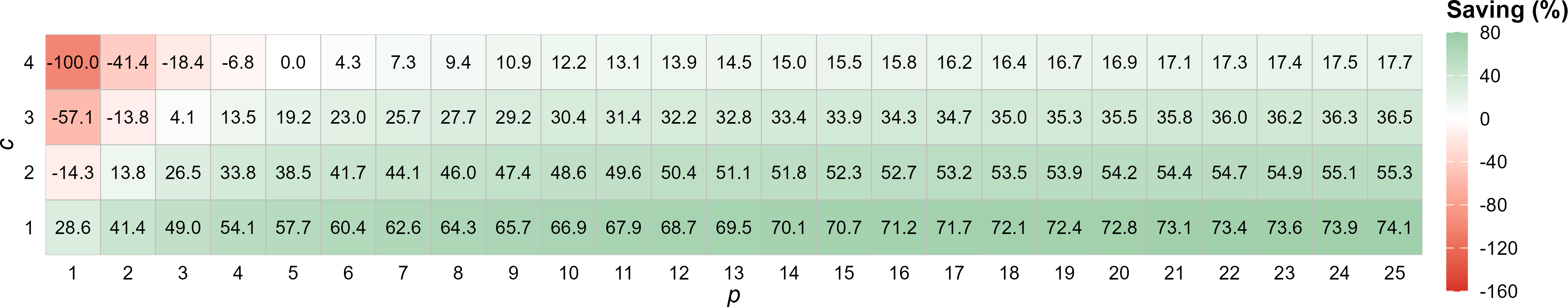}
\caption{$r=5$}
\end{subfigure}

\caption{Percentage parameter savings (\%\_Saving) of the U formulation
relative to a conventional Gaussian mixture with $r$ components.
Panels correspond to $r\in\{2,3,4,5\}$, with $p=1,\ldots,25$ on the
horizontal axis and $c=1,\ldots,4$ on the vertical axis.}
\label{fig:parsimony_r_unconstrained}
\end{figure}

\begin{figure}[!ht]
\centering

\begin{subfigure}[t]{0.48\textwidth}
\centering
\includegraphics[width=\linewidth]{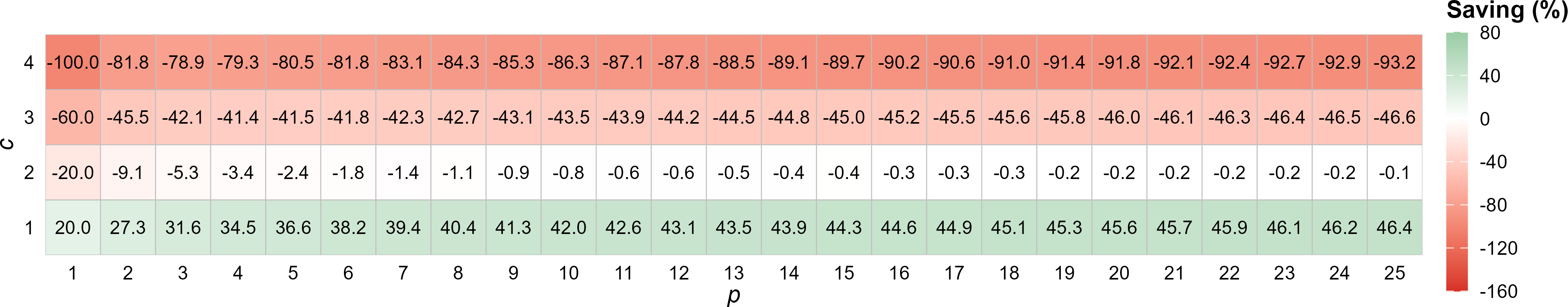}
\caption{$r=2$}
\end{subfigure}
\hfill
\begin{subfigure}[t]{0.48\textwidth}
\centering
\includegraphics[width=\linewidth]{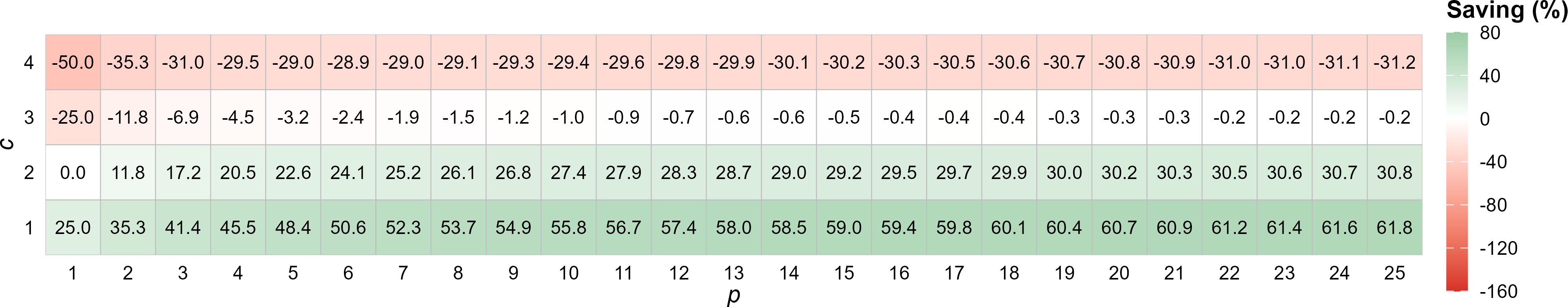}
\caption{$r=3$}
\end{subfigure}

\medskip

\begin{subfigure}[t]{0.48\textwidth}
\centering
\includegraphics[width=\linewidth]{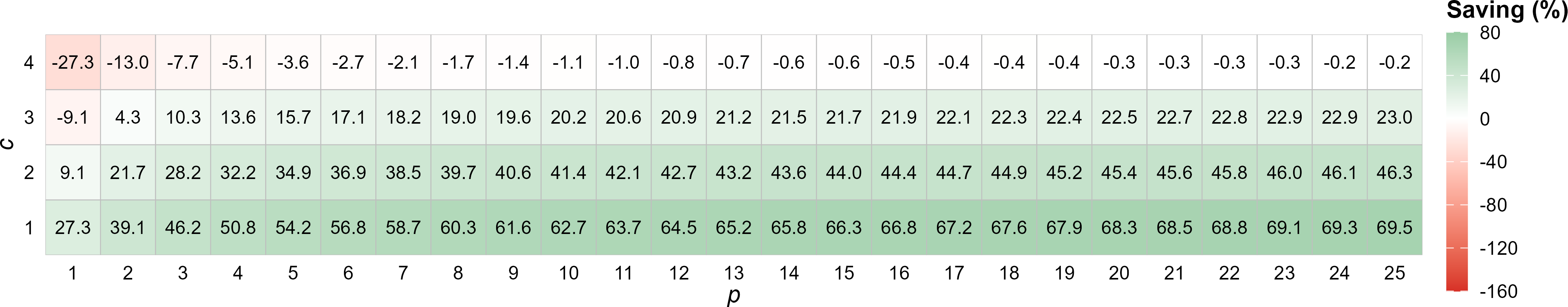}
\caption{$r=4$}
\end{subfigure}
\hfill
\begin{subfigure}[t]{0.48\textwidth}
\centering
\includegraphics[width=\linewidth]{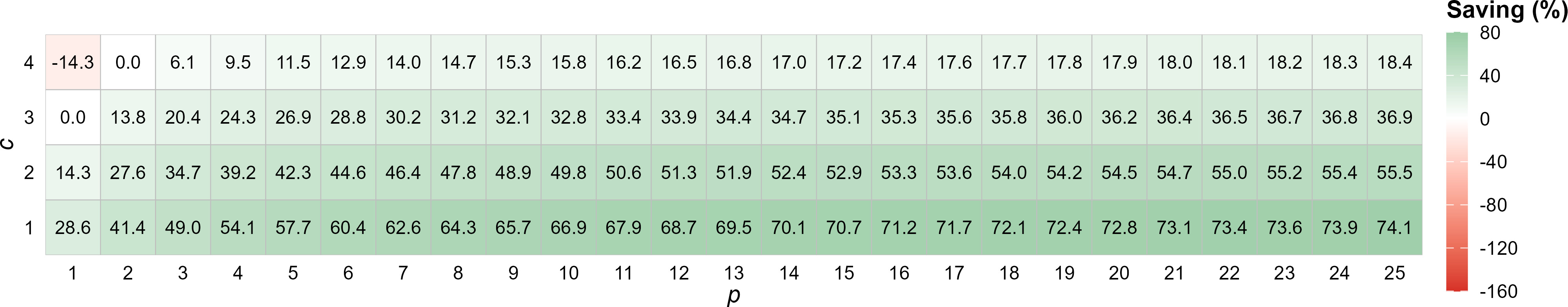}
\caption{$r=5$}
\end{subfigure}

\caption{Percentage parameter savings (\%\_Saving) of the S formulation
relative to a conventional Gaussian mixture with $r$ components.
Panels correspond to $r\in\{2,3,4,5\}$, with $p=1,\ldots,25$ on the
horizontal axis and $c=1,\ldots,4$ on the vertical axis.}
\label{fig:parsimony_r_separable}
\end{figure}

The percentage savings relative to $r$-GM are displayed in
\figurename~\ref{fig:parsimony_r_unconstrained} for the U formulation and in
\figurename~\ref{fig:parsimony_r_separable} for the S formulation.
Each panel fixes $r\in\{2,3,4,5\}$, with $p\in\{1,\ldots,25\}$ on the
horizontal axis and $c\in\{1,\ldots,4\}$ on the vertical axis.
All panels use the same colour scale for \%\_Saving.
Green indicates that the proposed formulation uses fewer parameters, red
indicates that $r$-GM uses fewer parameters, and white indicates equal
parameter counts.

The heatmaps show that the comparison depends strongly on the relative values
of $r$, $c$, and $p$.
When $c<r$, increasing $p$ generally favours the proposed formulations,
because the savings from sharing covariance matrices grow quadratically with
the dimension.
When $c\geq r$, the covariance-sharing advantage disappears or is reversed,
and the additional mixing-probability parameters may make the proposed
formulations less parsimonious than $r$-GM.
This explains the transition from red to green observed as $p$ increases in
the regions where $c<r$.
For $c=1$, both formulations use a single covariance prototype shared across
the $r$ location prototypes, and are therefore more parsimonious than $r$-GM
when $r>1$.
The S formulation provides additional savings relative to the U formulation
whenever $r>1$ and $c>1$, because separability reduces the number of free
mixing-probability parameters by $(r-1)(c-1)$.


\subsection{A two-dimensional view of latent heterogeneity}
\label{subsec:Two-dimensional heterogeneity}

A final consequence of the proposed formulation is that latent heterogeneity can be studied along two distinct dimensions. 
The row marginal probabilities in $\bpi_{\text{R}}$ describe the prevalence of the location clusters, whereas the column marginal probabilities in $\bpi_{\text{C}}$ describe the prevalence of the covariance prototypes. 
In the unconstrained formulation, the joint probabilities $\pi_{jk}$ additionally describe the association between these two latent dimensions.
This interpretation differs from that of a conventional finite mixture, where a single set of component probabilities summarizes all sources of latent heterogeneity simultaneously. 
Here, location and covariance can be examined separately, while their association is retained through the joint probability table in \eqref{eq:priors unconstrained}. 

The same two-dimensional interpretation will extend naturally to posterior membership probabilities. 
Consequently, after observing $\bx$, uncertainty about location membership can be distinguished from uncertainty about the covariance structure associated with the observation. 
This posterior interpretation will be developed in Section~\ref{sec:ML estimation}, in connection with maximum likelihood estimation and the latent-variable formulation of the model.

\renewcommand{\thesection}{C}
\renewcommand{\theequation}{C\arabic{equation}}
\renewcommand{\thetable}{C\arabic{table}}
\renewcommand{\thefigure}{C\arabic{figure}}

\section{Connections with existing mixture and latent-structure models}
\label{sec:Relation with existing literature}

The proposed framework is related to several strands of the mixture-modeling literature. 
These connections, together with the main differences from existing approaches, are discussed in the following subsections.

\subsection{Mixture components versus clusters}
\label{subsec:components versus clusters}

A first connection concerns the distinction between the number of mixture components required to represent a density and the number of clusters that are substantively meaningful. 
In conventional model-based clustering based on Gaussian mixtures, a one-to-one correspondence between mixture components and clusters is typically assumed. 
This correspondence can be restrictive when the distribution of a cluster is not adequately represented by a single Gaussian component.
This issue is explicitly addressed by \citet{baudry2010}, who observe that a non-Gaussian cluster may require two or more Gaussian components to achieve an adequate density approximation. 
They consequently propose fitting a Gaussian mixture and subsequently merging some of its components according to an entropy-based criterion.
The resulting number of clusters may therefore be smaller than the number of Gaussian components used to model the overall density.

The proposed framework shares the fundamental distinction between Gaussian components and substantive clusters, but incorporates it directly into the probabilistic model rather than relying on post-estimation component merging.
For a given location prototype $\bmu_j$, the $c$ Gaussian terms
$
f_{\mathrm{N}}\left(\bx;\bmu_j,\bSigma_1\right),
\ldots,
f_{\mathrm{N}}\left(\bx;\bmu_j,\bSigma_c\right)
$
jointly describe a single location cluster.
Thus, the $rc$ Gaussian components in \eqref{eq:unconstrained version} need not be interpreted as $rc$ clusters. 
Instead, the model explicitly distinguishes the $r$ location clusters from the Gaussian components used to represent their within-cluster distributions.
The distinction between components and clusters is therefore part of the model itself.

\subsection{Multi-layer and mixture-of-mixtures representations}
\label{subsec:mixture of mixtures}

A more direct connection arises with models in which a cluster is itself represented by a mixture of distributions. 
\citet{li2005}, for example, proposes a multi-layer mixture model in which each top-level cluster is represented by a mixture of Gaussian components. 
If $j$ indexes the top-level cluster, its density is therefore obtained by combining several Gaussian densities at a secondary level. 
This construction substantially increases the flexibility of the within-cluster distributions and, importantly, separates the notion of cluster from that of Gaussian component.
The conditional representation in \eqref{eq:cond dens} has a related two-level interpretation. 
There is, however, an important structural difference. 
In the multi-layer model of \citet{li2005}, the Gaussian components within a cluster may have their own mean vectors and covariance matrices, and components are assigned to specific clusters. 
In our model, all Gaussian components associated with location cluster $j$ share the same mean $\bmu_j$, whereas $\bSigma_1,\ldots,\bSigma_c$ are common covariance prototypes rather than cluster-specific matrices and can be reused across location clusters.
The proposed construction is consequently more structured and exploits parameter sharing across both levels of the model.

A particularly close mathematical connection is provided by the mixture-of-mixtures model of \citet{dizio2007}.
In their application to the classification of unity-measure errors, first-level groups are themselves represented by Gaussian mixtures.
The resulting density is a double mixture whose mixing proportions factorize into first- and second-level probabilities, analogously to the factorization imposed by the model under separability; see
\eqref{eq:separability} and \eqref{eq:constrained version}.
The second-level mixture is shared across first-level groups, up to the location shifts induced by the corresponding error patterns.
Of particular relevance here, \citet[p.~2577]{dizio2007} note that a symmetric but non-normal distribution may be represented by a mixture of Gaussian distributions sharing a common location and having different covariance matrices.
The similarity with the present framework is nevertheless limited.
In \citet{dizio2007}, the first-level structure is dictated by a specific classification problem, with group locations related through known translation vectors corresponding to predetermined error patterns.
In the present framework, instead, both the location prototypes $\bmu_j$ and the covariance prototypes $\bSigma_k$ are unknown and estimated from the data.
Moreover, the unconstrained formulation allows the conditional weights $\pi_{k\mid j}$ to vary across location clusters, whereas the multiplicative structure in \citet{dizio2007} is more closely related to the model under separability.

\subsection{Multidimensional latent structures and parameter sharing}
\label{subsec:multidimensional latent structures}

A related strand of the literature considers multidimensional finite-mixture for modeling random effects, in which the profile-specific latent structures govern heterogeneity and dependence.
For example, \citet{alfo2013} introduce a two-dimensional latent-variable approach for bivariate observations in which each observed variable is associated with its own discrete latent variable, thereby relaxing the assumption of a common clustering structure across observed variables imposed by
standard one-dimensional latent-variable models. 
The joint distribution of the two latent variables is characterized by joint probabilities $\pi_{jk}$, with $j=1,\ldots,r$ and $k=1,\ldots,c$, as we did in Section~\ref{subsec:Unconstrained version}. 
The resulting model contains $rc$ joint configurations, while allowing the heterogeneity patterns to differ across observed variables and the two latent structures to exhibit a flexible dependence. 
The authors also consider the special case in which the two latent structures are independent, corresponding to the formulation under separability in Section~\ref{subsec:Constrained version}.

Another example is provided by \citet{maruotti2023}, who develop a
two-dimensional latent-variable approach for bivariate observations in which
all model parameters may depend on covariates. 
In their formulation, however, the mixture component affects only the location
parameter. 
A related architecture is proposed by \citet{maruotti2025}, who develop a bivariate finite-mixture regression model for health-expenditure outcomes with endogenous selection. 
Although these models employ mean--variance regression specifications, their two-dimensional latent structure is defined across distinct observed variables, rather than across the mean and covariance parameters of a single multivariate distribution.

The proposed framework shares with these contributions the use of multiple latent dimensions and joint probability structures to represent distinct sources of heterogeneity.
The interpretation and role of the latent dimensions, however, are different.
In the present model, both latent variables concern the same multivariate observation: one selects a location prototype and the other selects a covariance prototype.
Each pair of latent states therefore generates a Gaussian component $f_{\mathrm{N}}(\bx;\bmu_j,\bSigma_k)$.
The resulting $rc$ terms are generated from a smaller collection of reusable mean and covariance prototypes.
This distinction is important.
The multidimensional models discussed above primarily separate heterogeneity across observed variables.
By contrast, the proposed framework decomposes distributional heterogeneity within a single multivariate Gaussian law into location and covariance mechanisms.

\subsection{Prototype-based parameter sharing}
\label{subsec:prototype sharing literature}

Another related perspective is provided by the chimeral clustering framework of \citet{houliu2022}. 
Their model is motivated by settings in which some groups exhibit characteristics intermediate between those of other prototype groups. 
Parameters are constructed as convex combinations of prototype-specific values, thereby exploiting inter-group structure to achieve parsimony without imposing the covariance-matrix constraints discussed in Section~\ref{sec:Introduction}.

The present model shares with chimeral clustering the general idea that distributional parameters can act as reusable building blocks rather than being estimated independently for every cluster. 
The mechanism, however, is fundamentally different. 
In chimeral clustering, entire cluster parameters are generated through convex combinations of prototype parameters. 
In our model, the covariance matrices $\bSigma_1,\ldots,\bSigma_c$ are themselves shared across location clusters, and each location cluster is represented by a mixture over these common covariance prototypes.

The convex-combination interpretation arises here at the level of second-order moments as a consequence of the mixture construction, as shown in Corollary~\ref{cor:conditional covariance}, Eq.~\eqref{eq:conditional covariance cluster}, for the formulation under separability, and in Eq.~\eqref{eq:conditional covariance separable}, for the unrestricted model.
Thus, the covariance matrix of a location cluster lies in the convex hull generated by the covariance prototypes. 
Unlike chimeral clustering, however, this weighted average does not itself define the cluster distribution. 
As emphasized in Remark~\ref{rem:covariance versus dependence}, the full distribution is the Gaussian mixture in \eqref{eq:cond dens}, and therefore contains distributional information beyond the convex combination of its covariance matrices.
The two approaches consequently exploit different forms of inter-cluster redundancy. 
Chimeral clustering constructs some cluster parameters from other cluster parameters, whereas the present model constructs cluster distributions by reusing a common dictionary of distributional features across clusters.

\subsection{Connections with mixtures of centrally symmetric distributions}
\label{subsec:central symmetry literature}

A relevant strand of the model-based clustering literature seeks to replace
Gaussian or elliptically contoured components with more flexible distributions
while preserving central symmetry within each cluster. 
A common strategy replaces the scalar mixing variable of a conventional
Gaussian scale mixture with a vector
$\bw=(w_1,\ldots,w_p)^\top$, $w_h>0$, whose entries are often assumed to be independent mixing variables, and
defines
$
\bDelta_{\bw}=\operatorname{diag}(w_1,\ldots,w_p)
$.
Conditional on $\bw$, the distribution remains Gaussian, with the entries of $\bw$ determining separate variance scales along different directions or coordinates. 
The main approaches differ in the coordinate system in which these scales are applied.

\citet{forbeswraith2014} introduce multiple-scaled normal mixtures (MSNMs) through the eigendecomposition
$
\bSigma=\bGamma\bLambda\bGamma^\top
$,
where $\bGamma$ is an orthogonal matrix of eigenvectors and $\bLambda=\operatorname{diag}(\lambda_1,\ldots,\lambda_p)$ contains the
corresponding eigenvalues. 
The conditional covariance matrix is then
\[
\bGamma\bDelta_{\bw}^{1/2}\bLambda
\bDelta_{\bw}^{1/2}\bGamma^\top.
\]
Thus, the scale variables act on the principal-component directions. 
The authors also consider finite mixtures of MSNM distributions. 
Alternatively, \citet{PUNZO2022105020} propose dimension-wise scaled normal mixtures (DSNMs), in which the same scaling matrix acts directly on the original covariance matrix:
\[
\bDelta_{\bw}^{1/2}\bSigma\bDelta_{\bw}^{1/2}.
\]
Finite-mixture extensions of DSNM models for model-based clustering are considered by \citet{tomarchio2026}.

The proposed framework is related to these constructions but differs in the
object being mixed. 
In MSNM and DSNM models, the mixing variables are scale factors associated
with specific directions or coordinates. 
In the proposed model, the latent index $k$ selects a full covariance
prototype $\bSigma_k$, which can simultaneously modify several marginal
variances and cross-variable dependence relationships. 
These covariance prototypes form a shared dictionary across location clusters:
their conditional weights $\pi_{k\mid j}$ may vary across clusters in the
unconstrained formulation, whereas they are common across clusters under
separability.
Like the models described above, the proposed construction preserves central
symmetry while allowing departures from Gaussianity and elliptical
contouredness. 
However, its flexibility is interpreted as latent heterogeneity in complete covariance structures rather than as direction-specific tail scaling. 
As established in Propositions~\ref{prop:central symmetry} and \ref{prop:multivariate kurtosis}, the resulting within-cluster distributions are centrally symmetric and are either mesokurtic or leptokurtic.


\renewcommand{\thesection}{D}
\renewcommand{\theequation}{D\arabic{equation}}
\renewcommand{\thetable}{D\arabic{table}}
\renewcommand{\thefigure}{D\arabic{figure}}

\section{Further details on the ECM algorithm}
\label{sec:ECM details}

\subsection{ECM algorithm for the model under separability}
\label{subsec:ML constrained}

Under separability, i.e., $\pi_{jk}=\pi_{j\bullet}\pi_{\bullet k}$, the parameter vector is $
\btheta
=
\left\{
\pi_{j\bullet},
\pi_{\bullet k},
\bmu_j,
\bSigma_k:
j=1,\ldots,r,\;
k=1,\ldots,c
\right\}
$.
The observed-data log-likelihood is
\begin{equation}
\ell\left(\btheta\right)
=
\sum_{i=1}^{n}
\log
\left\{
\sum_{j=1}^{r}
\sum_{k=1}^{c}
\pi_{j\bullet}\pi_{\bullet k}
f_{\mathrm{N}}
\left(
\bx_i;\bmu_j,\bSigma_k
\right)
\right\}.
\label{eq:observed loglik constrained}
\end{equation}
Unlike the unconstrained formulation, the latent structure is now represented directly through two independent multinomial allocation mechanisms. 
For each observation $\bx_i$, define
$
\bZ_{i\mathrm{R}}
=
\left(
Z_{i1\bullet},\ldots,Z_{ir\bullet}
\right)^\top
$
and
$
\bZ_{i\mathrm{C}}
=
\left(
Z_{i\bullet 1},\ldots,Z_{i\bullet c}
\right)^\top
$, representing, respectively, the latent allocation to the location and covariance prototypes. 
The hierarchical representation is
\begin{equation}
\begin{aligned}
\bZ_{i\mathrm{R}}
&\stackrel{\mathrm{iid}}{\sim}
\mathcal{M}_{r}\left(\bpi_{\mathrm{R}}\right),
\qquad
\bZ_{i\mathrm{C}}
\stackrel{\mathrm{iid}}{\sim}
\mathcal{M}_{c}\left(\bpi_{\mathrm{C}}\right),
\qquad
\bZ_{i\mathrm{R}}\perp\bZ_{i\mathrm{C}},\\
\bX_i
\mid
\left(
Z_{ij\bullet}=1,
Z_{i\bullet k}=1
\right)
&\stackrel{\mathrm{ind}}{\sim}
\mathcal{N}_p\left(\bmu_j,\bSigma_k\right),
\qquad
j=1,\ldots,r,\quad k=1,\ldots,c.
\end{aligned}
\label{eq:hierarchical representation constrained}
\end{equation}

Since both latent allocation vectors contain exactly one nonzero entry,
the corresponding joint indicator satisfies
\begin{equation}
Z_{ijk}
=
Z_{ij\bullet}Z_{i\bullet k}.
\label{eq:joint indicator product}
\end{equation}
Hence, the joint latent allocation used for the unconstrained model is recovered as the intersection of two independent marginal allocations.
This representation gives a direct latent-variable interpretation of the separability assumption.
Using $\log\left(\pi_{j\bullet}\pi_{\bullet k}\right)=\log\pi_{j\bullet}+\log\pi_{\bullet k}$,
the complete-data log-likelihood can be written, up to an additive constant, as
\begin{equation}
\begin{aligned}
\ell_c\left(\btheta\right)
={}&
\sum_{i=1}^{n}
\sum_{j=1}^{r}
z_{ij\bullet}\log\pi_{j\bullet}
+
\sum_{i=1}^{n}
\sum_{k=1}^{c}
z_{i\bullet k}\log\pi_{\bullet k}
-
\frac{1}{2}
\sum_{i=1}^{n}
\sum_{j=1}^{r}
\sum_{k=1}^{c}
z_{ijk}\log\left|\bSigma_k\right|\\
&-
\frac{1}{2}
\sum_{i=1}^{n}
\sum_{j=1}^{r}
\sum_{k=1}^{c}
z_{ijk}
\left(\bx_i-\bmu_j\right)^\top
\bSigma_k^{-1}
\left(\bx_i-\bmu_j\right),
\end{aligned}
\label{eq:complete loglik constrained}
\end{equation}
where, consistently with \eqref{eq:joint indicator product}, $z_{ijk}=z_{ij\bullet}z_{i\bullet k}$.

\subsubsection*{E-step}

Given $\dot{\btheta}$, the joint posterior probability is
\begin{equation}
\ddot z_{ijk}
=
\frac{
\dot{\pi}_{j\bullet}
\dot{\pi}_{\bullet k}
f_{\mathrm{N}}
\left(
\bx_i;
\dot{\bmu}_j,
\dot{\bSigma}_k
\right)
}{
\displaystyle
\sum_{h=1}^{r}
\sum_{l=1}^{c}
\dot{\pi}_{h\bullet}
\dot{\pi}_{\bullet l}
f_{\mathrm{N}}
\left(
\bx_i;
\dot{\bmu}_h,
\dot{\bSigma}_l
\right)
}.
\label{eq:posterior joint constrained}
\end{equation}
The corresponding posterior marginal probabilities are
\begin{equation}
\ddot z_{ij\bullet}
=
\sum_{k=1}^{c}\ddot z_{ijk}
=
\frac{
\dot{\pi}_{j\bullet}
\displaystyle\sum_{k=1}^{c}
\dot{\pi}_{\bullet k}
f_{\mathrm{N}}
\left(
\bx_i;
\dot{\bmu}_j,
\dot{\bSigma}_k
\right)
}{
\displaystyle
\sum_{h=1}^{r}
\sum_{l=1}^{c}
\dot{\pi}_{h\bullet}
\dot{\pi}_{\bullet l}
f_{\mathrm{N}}
\left(
\bx_i;
\dot{\bmu}_h,
\dot{\bSigma}_l
\right)
},
\label{eq:posterior row constrained}
\end{equation}
and
\begin{equation}
\ddot z_{i\bullet k}
=
\sum_{j=1}^{r}\ddot z_{ijk}
=
\frac{
\dot{\pi}_{\bullet k}
\displaystyle\sum_{j=1}^{r}
\dot{\pi}_{j\bullet}
f_{\mathrm{N}}
\left(
\bx_i;
\dot{\bmu}_j,
\dot{\bSigma}_k
\right)
}{
\displaystyle
\sum_{h=1}^{r}
\sum_{l=1}^{c}
\dot{\pi}_{h\bullet}
\dot{\pi}_{\bullet l}
f_{\mathrm{N}}
\left(
\bx_i;
\dot{\bmu}_h,
\dot{\bSigma}_l
\right)
}.
\label{eq:posterior column constrained}
\end{equation}
Equations~\eqref{eq:posterior row constrained} and
\eqref{eq:posterior column constrained} make explicit the two posterior
classification mechanisms induced by the separable model: the former refers
to the location layer, whereas the latter refers to the covariance layer.

\subsubsection*{CM-step 1: marginal mixing probabilities and location prototypes}

A distinctive feature of the separable formulation is that the update of the mixing probabilities can be carried out entirely in terms of the posterior marginal allocations. 
Maximization with respect to $\pi_{j\bullet}$ and $\pi_{\bullet k}$ yields
\begin{equation*}
\ddot{\pi}_{j\bullet}
=
\frac{1}{n}
\sum_{i=1}^{n}
\ddot z_{ij\bullet},
\quad
j=1,\ldots,r,
\qquad\text{and}\qquad
\ddot{\pi}_{\bullet k}
=
\frac{1}{n}
\sum_{i=1}^{n}
\ddot z_{i\bullet k},
\quad
k=1,\ldots,c.
\end{equation*}
Thus, in contrast with the unconstrained model, where the $rc$ joint probabilities $\pi_{jk}$ are updated directly, under separability the two sets of marginal probabilities are updated independently from the corresponding posterior margins.

The update of the location prototypes still requires the joint posterior information, because a given observation can contribute differently to the same location prototype according to the covariance prototype with which it is associated. 
Specifically,
\begin{equation}
\ddot{\bmu}_j
=
\left(
\sum_{i=1}^{n}
\sum_{k=1}^{c}
\ddot z_{ijk}
\dot{\bSigma}_k^{-1}
\right)^{-1}
\left(
\sum_{i=1}^{n}
\sum_{k=1}^{c}
\ddot z_{ijk}
\dot{\bSigma}_k^{-1}
\bx_i
\right),
\qquad
j=1,\ldots,r.
\label{eq:update mu constrained}
\end{equation}
To make explicit the role of the marginal location posterior probabilities,
define $\ddot z_{ik\mid j}
=
\ddot z_{ijk}/\ddot z_{ij\bullet}$.
Then \eqref{eq:update mu constrained} can equivalently be written as
\begin{equation}
\ddot{\bmu}_j
=
\left[
\sum_{i=1}^{n}
\ddot z_{ij\bullet}
\left(
\sum_{k=1}^{c}
\ddot z_{ik\mid j}
\dot{\bSigma}_k^{-1}
\right)
\right]^{-1}
\left[
\sum_{i=1}^{n}
\ddot z_{ij\bullet}
\left(
\sum_{k=1}^{c}
\ddot z_{ik\mid j}
\dot{\bSigma}_k^{-1}
\right)
\bx_i
\right].
\label{eq:update mu constrained marginal}
\end{equation}
This representation shows that $\ddot z_{ij\bullet}$ determines the overall
posterior contribution of observation $\bx_i$ to location cluster $j$, while
the conditional probabilities $\ddot z_{ik\mid j}$ determine how this
contribution is weighted according to the different covariance prototypes.

\subsubsection*{CM-step 2: covariance prototypes}

Similarly, the covariance prototypes are updated as
\begin{equation}
\ddot{\bSigma}_k
=
\frac{
\displaystyle
\sum_{i=1}^{n}
\sum_{j=1}^{r}
\ddot z_{ijk}
\left(\bx_i-\ddot{\bmu}_j\right)
\left(\bx_i-\ddot{\bmu}_j\right)^\top
}{
\displaystyle
\sum_{i=1}^{n}
\ddot z_{i\bullet k}
},
\qquad
k=1,\ldots,c.
\label{eq:update Sigma constrained}
\end{equation}
Defining the posterior conditional probability $\ddot z_{ij\mid k}
=
\ddot z_{ijk}/\ddot z_{i\bullet k}$
the same update can be expressed as
\begin{equation}
\ddot{\bSigma}_k
=
\frac{
\displaystyle
\sum_{i=1}^{n}
\ddot z_{i\bullet k}
\sum_{j=1}^{r}
\ddot z_{ij\mid k}
\left(\bx_i-\ddot{\bmu}_j\right)
\left(\bx_i-\ddot{\bmu}_j\right)^\top
}{
\displaystyle
\sum_{i=1}^{n}
\ddot z_{i\bullet k}
}.
\label{eq:update Sigma constrained marginal}
\end{equation}
Hence, $\ddot z_{i\bullet k}$ measures the overall posterior contribution of
observation $\bx_i$ to covariance prototype $k$, whereas
$\ddot z_{ij\mid k}$ allocates that contribution across the possible
location prototypes.

It is important to note that, under separability, although the prior allocation probabilities factorize as $\pi_{jk}=\pi_{j\bullet}\pi_{\bullet k}$, so that the two latent allocation mechanisms are independent a priori, this does not generally imply posterior independence. 
Indeed, for a given observation $\bx_i$, $\ddot z_{ijk} \neq
\ddot z_{ij\bullet}\ddot z_{i\bullet k}$ in general, because the Gaussian likelihood provides simultaneous information
about the location and covariance mechanisms. 
Consequently, the ECM updates require the joint posterior responsibilities
$\ddot z_{ijk}$, or equivalently the corresponding marginal and conditional
posterior probabilities, rather than only
$\ddot z_{ij\bullet}$ and $\ddot z_{i\bullet k}$.

\subsection{Initialization and stopping rule}
\label{subsec:ECM convergence}

Under standard regularity conditions and provided that each conditional maximization step does not decrease the objective function, the ECM algorithm
has the monotone-ascent property of the EM algorithm \citep{mengrubin1993,McLa:Kris:TheE:2007}. 
However, as in conventional Gaussian mixture models, the likelihood surface may contain multiple local maxima and may be unbounded when one or more
covariance matrices approach singularity. 
Consequently, monotone ascent may lead either to a suboptimal local maximum or to a degenerate solution. 
Initialization is therefore important in practice \citep{melnykov2012}.

We adopt a multi-start short-EM initialization strategy in the spirit of \citet{Bier:Cele:Gova:Choo:2003}. 
For each initialization round, the ECM algorithm is run for $t_1$ iterations from $t_2$ different admissible random starting points.
The parameter vector yielding the largest observed-data log-likelihood after these short runs is then used to initialize a full ECM run. 
In our implementation, we set $t_1=1$ and $t_2=100$. 
To further reduce the risk of selecting a suboptimal solution, this procedure is repeated ten times, and the final estimate is taken to be the solution with the largest observed-data log-likelihood among the ten resulting fits.

Let $\dot{\btheta}$ and $\ddot{\btheta}$ denote, respectively, the parameter vectors before and after a complete ECM iteration. 
The iterations are stopped when the increase in the observed-data log-likelihood satisfies $\ell\left(\ddot{\btheta}\right)-\ell\left(\dot{\btheta}\right)<\varepsilon$,
where $\varepsilon>0$ is a prescribed tolerance.
In our implementation, we set $\varepsilon=10^{-3}$. 
After each iteration, the updated vector $\ddot{\btheta}$ becomes the current vector $\dot{\btheta}$ for the next iteration.

\renewcommand{\thesection}{E}
\renewcommand{\theequation}{E\arabic{equation}}
\renewcommand{\thetable}{E\arabic{table}}
\renewcommand{\thefigure}{E\arabic{figure}}

\section{Simulation study}
\label{sec: sim}

In this section, we assess the performance of the proposed formulations through a simulation study, conducted in \textsf{R} \citep{R:2025}, covering several data-generating scenarios.

\subsection{Simulation design}
\label{subsec:overview}

Data of dimension $p=3$ are generated under both the unconstrained and the under separability formulations, using a two-factor design.
The first factor is the sample size, with levels $n=200$ and $n=500$.
The second factor is the degree of separation among the location prototypes, with levels corresponding to well-separated and weakly separated location clusters.
This yields four scenarios for each data-generating formulation.
For each scenario, 500 independent datasets are generated.
Both formulations are fitted to every dataset.

Regardless of the data-generating formulation, the simulation study uses $r=3$ location prototypes, and $c=2$ covariance prototypes.
We set $\bmu_1=(0.00,0.00,0.00)^\top$,
\[
\bSigma_1=
\begin{bmatrix*}[r]
1.69 & -0.52 & 0.37 \\
-0.52 & 0.57 & -0.26 \\
0.37 & -0.26 & 0.19
\end{bmatrix*}
\quad\text{and}\quad
\bSigma_2=
\begin{bmatrix*}[r]
0.69 & 0.60 & -0.18 \\
0.60 & 1.50 & -0.54 \\
-0.18 & -0.54 & 0.25
\end{bmatrix*}.
\]
The covariance prototypes are fixed across scenarios and are positive definite and nonproportional, thereby inducing distinct patterns of variability and dependence.
The values of $\bmu_2$ and $\bmu_3$ depend on the degree of separation among the location prototypes.
Under the well-separated scenario, we set $\bmu_2=\bmu_1+4.00\,\mathbf{1}_3$ and
$\bmu_3=\bmu_1-4.00\,\mathbf{1}_3$, where $\mathbf{1}_3$ denotes the $3\times1$ vector of ones.
Under the weakly separated scenario, we instead set
$\bmu_2=(-3.00,-0.80,-0.25)^\top$ and
$\bmu_3=(3.00,1.00,0.40)^\top$.
For the unconstrained formulation, we use
\[
\bPi=
\begin{bmatrix}
0.28 & 0.07 \\
0.07 & 0.28 \\
0.25 & 0.05
\end{bmatrix}.
\]
For the formulation under separability, we set
$\bpi_{\mathrm{R}}=(0.65,0.20,0.15)^\top$ and
$\bpi_{\mathrm{C}}=(0.70,0.30)^\top$.

\begin{figure}[!ht]
    \centering
    \begin{subfigure}[b]{0.49\textwidth}
        \centering
        \includegraphics[width=\textwidth]{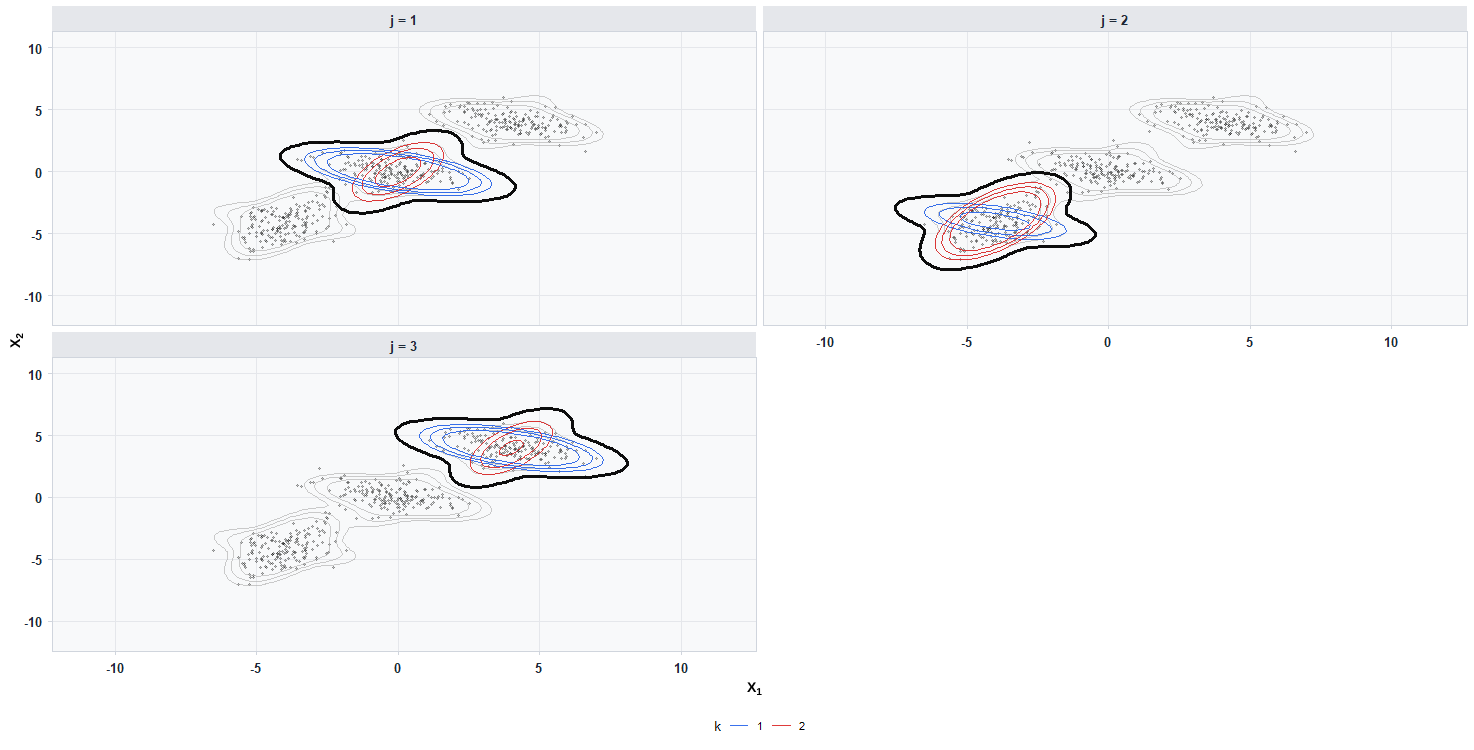}
        \caption{Well-separated location clusters.}
        \label{fig:sub1}
    \end{subfigure}
    \hfill
    \begin{subfigure}[b]{0.49\textwidth}
        \centering
        \includegraphics[width=\textwidth]{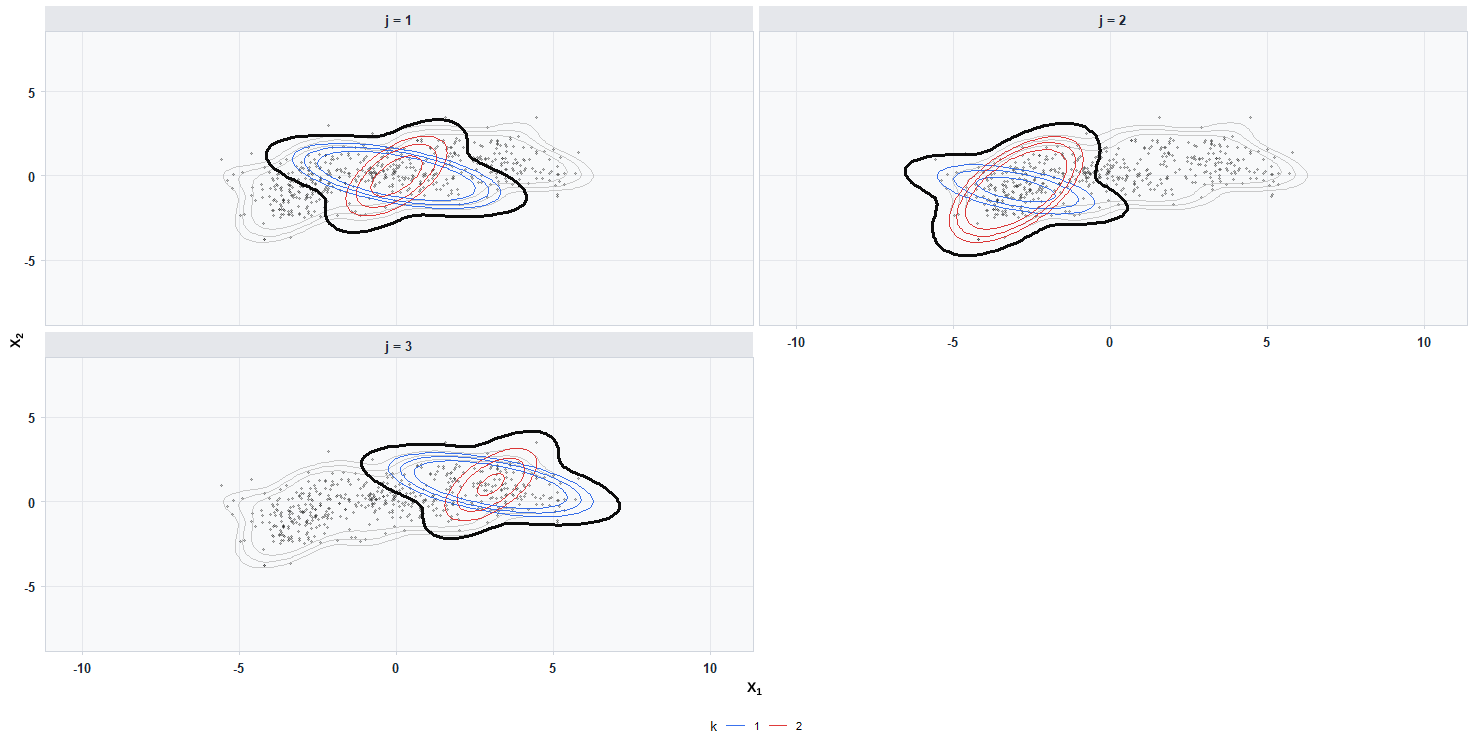}
        \caption{Weakly separated location clusters.}
        \label{fig:sub2}
    \end{subfigure}
    \caption{Examples of datasets with $n=500$ observations generated under the
    unconstrained formulation with $r=3$ location prototypes and $c=2$
    covariance prototypes.
    Only the first two variables are displayed.}
    \label{fig:unconstrained_data}
\end{figure}

\figurename~\ref{fig:unconstrained_data} displays two datasets generated under the unconstrained formulation, corresponding to well-separated and weakly separated location clusters.
Only the first two variables are displayed.
Combined with a common location prototype within each cluster, these nonproportional covariance structures generate centrally symmetric, non-elliptical within-cluster distributions, illustrating the flexibility of the proposed representation (cf.~Section~\ref{subsec:Flexible within-cluster distributions}).

\subsection{Performance assessment}
\label{subsec:Evaluated aspects}

We assess four aspects of the proposed method: parameter-estimation accuracy, location-cluster recovery, model selection, and computational efficiency.

Starting with estimation accuracy, we use the mean squared error (MSE) to quantify the discrepancy between estimated and true parameters.
Because finite-mixture likelihoods are invariant to permutations of the component labels, label switching must be addressed before comparing component-specific estimates \citep{Stephens2000,Yao2015}.
In each replication, we therefore applied a deterministic relabelling separately to the location and covariance prototypes.
For the location prototypes, we computed the sum of the coordinates of each estimated mean vector and used these sums to reproduce the ordering of the generating mean vectors (cf.~Section~\ref{subsec:overview}).
The corresponding rows of the joint mixing-probability matrix, or the entries of $\bpi_{\mathrm{R}}$ under separability, were permuted accordingly.
The covariance prototypes were relabelled independently by ordering their estimated $(1,1)$ entries according to the ordering of the corresponding generating covariance matrices.
The corresponding columns of $\bPi$, or the entries of $\bpi_{\mathrm{C}}$, were permuted in parallel.
The MSEs were then computed from the relabelled estimates.

Although the proposed model specifies a joint space of $r\times c$ Gaussian components, the substantive partition is induced by the $r$ location prototypes, whereas the covariance prototypes determine the within-cluster distributional structure.
As discussed in Sections~\ref{subsec:Location clusters dependence prototypes} and~\ref{subsec:Flexible within-cluster distributions}, classification recovery is therefore evaluated with respect to the partition induced by the location prototypes.
As usual in model-based clustering, we use the Adjusted Rand Index (ARI; \citealp{Hube:Arab:Comp:1985}), which measures agreement between two partitions while correcting for chance agreement.
The ARI equals $1$ for identical partitions, has expected value $0$ under chance-level agreement, and may be negative for agreement below chance.

Model selection between the unconstrained and the under separability formulations is based on the Bayesian Information Criterion (BIC; \citealp{Schw:Esti:1978}), defined as
\begin{equation}
\mathrm{BIC}
=
-2\ell\left(\widehat{\btheta}\right)
+
d\log(n),
\label{eq:BIC}
\end{equation}
where $\ell(\widehat{\btheta})$ is the maximized observed-data log-likelihood, $d$ is the number of free parameters, and $n$ is the sample size.
Smaller BIC values indicate a better-fitting model.
For each simulated dataset, we record whether the formulation with the smaller BIC coincides with the data-generating formulation.
The number of correct selections is reported for each scenario over the 500 replications.

Finally, to assess computational efficiency, we record the execution time, in seconds, for each simulated dataset and examine its dependence on the sample size $n$ and the degree of cluster separation.
Computations are performed on a PC equipped with an AMD Ryzen 7 3700X processor and 16~GB of RAM, running Windows 10.
All analyses are conducted in \texttt{R} \citep{R:2025}.

\subsection{Results}
\label{subsec:results}

The simulation results indicate that the proposed methodology performs well in terms of parameter estimation, clustering recovery, and model selection.
As shown in \tablename~\ref{tab:mse_unc} and \tablename~\ref{tab:mse_const}, the MSEs decrease consistently for all
parameter blocks as the sample size increases from $n=200$ to $n=500$, in agreement with the expected large-sample behaviour of the estimators.
Estimation is generally more accurate for well-separated than for weakly separated location clusters, with the latter producing somewhat larger errors, particularly for the covariance prototypes and mixing probabilities.
Nevertheless, the MSEs remain relatively small even in the weakly separated scenarios, indicating stable estimation performance.
\begin{table}[!ht]
\centering
\caption{MSEs of the parameter estimates for the unconstrained model, averaged over 500 replications.}
\label{tab:mse_unc}
\resizebox{\textwidth}{!}{\begin{tabular}{l c c c c}
\toprule
& \multicolumn{2}{c}{Well-separated} & \multicolumn{2}{c}{Weakly separated} \\
\cmidrule(lr){2-3} \cmidrule(lr){4-5}
 & $n = 200$ & $n = 500$ & $n = 200$ & $n = 500$ \\
\midrule
$\bmu_1$ & $(0.017, 0.010, 0.003)^\top$ & $(0.008, 0.004, 0.001)^\top$ & $(0.053, 0.024, 0.029)^\top$ & $(0.015, 0.005, 0.002)^\top$ \\ \addlinespace
$\bmu_2$ & $(0.011, 0.019, 0.003)^\top$ & $(0.004, 0.007, 0.004)^\top$ & $(0.013, 0.029, 0.013)^\top$ & $(0.007, 0.010, 0.001)^\top$ \\ \addlinespace
$\bmu_3$ & $(0.023, 0.011, 0.003)^\top$ & $(0.001, 0.001, 0.001)^\top$ & $(0.005, 0.005, 0.003)^\top$ & $(0.002, 0.002, 0.001)^\top$ \\ \addlinespace
$\bSigma_1$ & $\begin{bmatrix}
0.092 & 0.024 & 0.008 \\
0.024 & 0.010 & 0.003 \\
0.008 & 0.003 & 0.001
\end{bmatrix}$ & $\begin{bmatrix}
0.026 & 0.006 & 0.002 \\
0.006 & 0.003 & 0.001 \\
0.002 & 0.001 & 0.000
\end{bmatrix}$ & $\begin{bmatrix}
0.145 & 0.085 & 0.019 \\
0.085 & 0.039 & 0.004 \\
0.019 & 0.004 & 0.001
\end{bmatrix}$ & $\begin{bmatrix}
0.040 & 0.008 & 0.003 \\
0.008 & 0.003 & 0.001 \\
0.003 & 0.001 & 0.000
\end{bmatrix}$ \\ \addlinespace
$\bSigma_2$ & $\begin{bmatrix}
0.023 & 0.039 & 0.007 \\
0.039 & 0.101 & 0.013 \\
0.007 & 0.013 & 0.002
\end{bmatrix}$ & $\begin{bmatrix}
0.007 & 0.011 & 0.002 \\
0.011 & 0.031 & 0.005 \\
0.002 & 0.005 & 0.001
\end{bmatrix}$ & $\begin{bmatrix}
0.038 & 0.075 & 0.012 \\
0.075 & 0.159 & 0.021 \\
0.012 & 0.021 & 0.003
\end{bmatrix}$ & $\begin{bmatrix}
0.011 & 0.016 & 0.002 \\
0.016 & 0.040 & 0.006 \\
0.002 & 0.006 & 0.001
\end{bmatrix}$ \\ \addlinespace
$\bPi$ & $\begin{bmatrix}
0.003 & 0.003 \\
0.002 & 0.003 \\
0.003 & 0.002 
\end{bmatrix}$ & $\begin{bmatrix}
0.001 & 0.001 \\
0.001 & 0.001 \\
0.001 & 0.001
\end{bmatrix}$ & $\begin{bmatrix}
0.005 & 0.003 \\
0.004 & 0.005 \\
0.003 & 0.002
\end{bmatrix}$ & $\begin{bmatrix}
0.001 & 0.001 \\
0.001 & 0.001 \\
0.001 & 0.001
\end{bmatrix}$ \\ 
\bottomrule
\end{tabular}}
\end{table}
\begin{table}[!ht]
\centering
\caption{MSEs of the parameter estimates for the model under separability, averaged over 500 replications.}
\label{tab:mse_const}
\resizebox{\textwidth}{!}{\begin{tabular}{l c c c c}
\toprule
& \multicolumn{2}{c}{Well-separated} & \multicolumn{2}{c}{Weakly separated} \\
\cmidrule(lr){2-3} \cmidrule(lr){4-5}
 & $n = 200$ & $n = 500$ & $n = 200$ & $n = 500$ \\
\midrule
$\bmu_1$ & $(0.010, 0.005, 0.001)^\top$ & $(0.004, 0.002, 0.001)^\top$ & $(0.022, 0.009, 0.002)^\top$ & $(0.005, 0.002, 0.001)^\top$ \\ \addlinespace
$\bmu_2$ & $(0.036, 0.020, 0.005)^\top$ & $(0.011, 0.007, 0.002)^\top$ & $(0.121, 0.049, 0.012)^\top$ & $(0.021, 0.010, 0.003)^\top$ \\ \addlinespace
$\bmu_3$ & $(0.044, 0.025, 0.007)^\top$ & $(0.016, 0.009, 0.002)^\top$ & $(0.090, 0.068, 0.012)^\top$ & $(0.024, 0.012, 0.003)^\top$ \\ \addlinespace
$\bSigma_1$ & $\begin{bmatrix}
0.148 & 0.049 & 0.015 \\
0.049 & 0.100 & 0.016 \\
0.015 & 0.016 & 0.004
\end{bmatrix}$ & $\begin{bmatrix}
0.029 & 0.008 & 0.002 \\
0.008 & 0.009 & 0.002 \\
0.002 & 0.002 & 0.001
\end{bmatrix}$ & $\begin{bmatrix}
0.258 & 0.236 & 0.045 \\
0.236 & 0.199 & 0.037 \\
0.045 & 0.037 & 0.014
\end{bmatrix}$ & $\begin{bmatrix}
0.041 & 0.010 & 0.004 \\
0.010 & 0.005 & 0.001 \\
0.004 & 0.001 & 0.001
\end{bmatrix}$ \\ \addlinespace
$\bSigma_2$ & $\begin{bmatrix}
0.055 & 0.117 & 0.023 \\
0.117 & 0.258 & 0.032 \\
0.023 & 0.032 & 0.005
\end{bmatrix}$ & $\begin{bmatrix}
0.016 & 0.027 & 0.005 \\
0.027 & 0.072 & 0.010 \\
0.005 & 0.010 & 0.002
\end{bmatrix}$ & $\begin{bmatrix}
0.131 & 0.293 & 0.061 \\
0.293 & 0.406 & 0.055 \\
0.061 & 0.055 & 0.011
\end{bmatrix}$ & $\begin{bmatrix}
0.026 & 0.051 & 0.010 \\
0.051 & 0.115 & 0.015 \\
0.010 & 0.015 & 0.003
\end{bmatrix}$ \\ \addlinespace
$\bpi_{\mathrm{R}}$ & $(0.001, 0.001, 0.001)^\top$ & $(0.001, 0.001, 0.001)^\top$ & $(0.002, 0.002, 0.001)^\top$ & $(0.001, 0.001, 0.001)^\top$ \\ 
$\bpi_{\mathrm{C}}$ & $(0.027, 0.027)^\top$ & $(0.006, 0.006)^\top$ & $(0.059, 0.059)^\top$ & $(0.009, 0.009)^\top$ \\ 
\bottomrule
\end{tabular}}
\end{table}

Regarding clustering performance, \tablename~\ref{tab:aris} shows that both the U and S formulations achieve perfect recovery, with $\text{ARI}=1.00$, when the location clusters are well separated, for both sample sizes.
Under weakly separated location clusters, the models still achieve good performance, with average ARI values ranging from $0.75$ to $0.82$.
As expected, increasing the sample size from $n=200$ to $n=500$ improves partition recovery, providing further evidence that the proposed models can recover the underlying location-based clustering structure.
\begin{table}[!ht]
\centering
\caption{ARI values for the unconstrained (U) formulation and the formulation under separability (S), averaged over 500 replications.}
\label{tab:aris}
\begin{tabular}{l c c c c}
\toprule
& \multicolumn{2}{c}{Well-Separated} & \multicolumn{2}{c}{Weakly separated} \\
\cmidrule(lr){2-3} \cmidrule(lr){4-5}
 & $n = 200$ & $n = 500$ & $n = 200$ & $n = 500$ \\
\midrule
U & 1.00 & 1.00 & 0.80 & 0.82 \\ 
S & 1.00 & 1.00 & 0.75 & 0.81 \\
\bottomrule
\end{tabular}
\end{table}

The BIC-based model-selection results, summarized in \tablename~\ref{tab:bics}, indicate that the criterion can effectively
distinguish between the unconstrained formulation and the formulation under separability.
For $n=500$, the BIC identifies the data-generating formulation in almost all 500 replications, particularly for data generated under the unconstrained formulation.
Even for $n=200$ and weakly separated location clusters, the number of correct selections remains high, ranging from 442 to 493 out of 500.
These results suggest that the BIC provides an effective balance between model fit and parameter complexity in the considered scenarios.
\begin{table}[htbp]
\centering
\caption{Number of replications, out of 500, in which the BIC correctly selects the data-generating formulation for data generated under the unconstrained (U) formulation and the formulation under separability (S).}
\label{tab:bics}
\begin{tabular}{l c c c c}
\toprule
& \multicolumn{2}{c}{Well-separated} & \multicolumn{2}{c}{Weakly separated} \\
\cmidrule(lr){2-3} \cmidrule(lr){4-5}
 & $n = 200$ & $n = 500$ & $n = 200$ & $n = 500$ \\
\midrule
U & 480 & 500 & 442 & 500 \\ 
S & 493 & 498 & 466 & 494 \\
\bottomrule
\end{tabular}
\end{table}

\begin{figure}[!ht]
    \centering
    \includegraphics[width=0.85\textwidth]{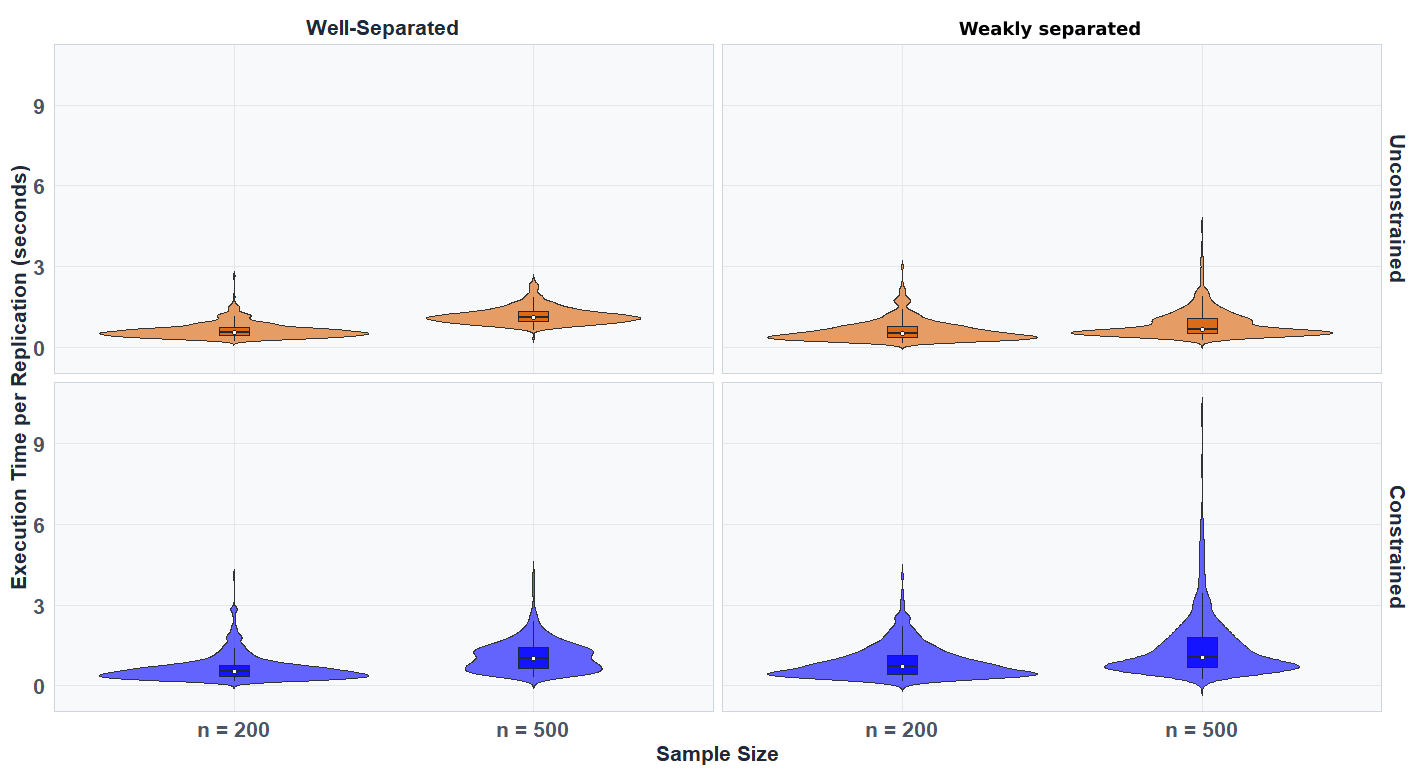}
    \caption{Violin plots of execution times, in seconds, across the 500 replications for each combination of sample size, degree of location-cluster separation, and data-generating formulation.}
    \label{fig:computational_times}
\end{figure}

Finally, \figurename~\ref{fig:computational_times} summarizes the execution times across the 500 datasets generated under each experimental configuration.
The violin plots show a moderate increase in computational cost as the sample size increases from $n=200$ to $n=500$.
Weakly separated location clusters are associated with greater dispersion and longer right tails in the execution times, consistent with the greater difficulty of estimating the latent allocations and with the possible need for
additional ECM iterations.
Nevertheless, the overall computational cost remains modest in all considered settings.


\clearpage

\bibliography{References.bib}


\end{document}